\pdfoutput=1
\documentclass[a4paper]{article}
\usepackage[utf8]{inputenc}
\usepackage{float}
\usepackage{hyperref}
\hypersetup{hidelinks}
\usepackage{amsmath,amsfonts,amssymb}
\usepackage{lmodern}
\usepackage{booktabs,tabularx}
\usepackage{float}
\usepackage{bbm}
\usepackage{amsthm}
\usepackage{color}
\usepackage{comment}
\usepackage{graphicx}
\usepackage{tikz-cd}
\usepackage{tikz-3dplot}
\usetikzlibrary {decorations.pathmorphing,shadows,fadings}
\usepackage{pgfplots}
\pgfplotsset{compat=1.18}
\usepackage{cite}
\usepackage{float}
\usetikzlibrary{arrows.meta,backgrounds}
\definecolor{boundaryblue}{RGB}{0,110,200}
\definecolor{circleGreen}{RGB}{0,175,85}
\definecolor{curveYellow}{RGB}{220,210,0}
\definecolor{curveDark}{RGB}{160,150,0}
\definecolor{sepRed}{RGB}{245,25,20}

\definecolor{topblue}{HTML}{0072B2}
\definecolor{topgreen}{HTML}{009E73}
\definecolor{midyellow}{HTML}{D6C800}
\definecolor{bottomred}{HTML}{D62728}
\definecolor{edgegray}{HTML}{555555}

\definecolor{colorA}{RGB}{20,143,137}
\definecolor{colorB}{RGB}{218,143,42}
\definecolor{colorC}{RGB}{103,82,157}

\tikzset{
  vertex/.style={
    circle,
    minimum size=18mm,
    inner sep=0pt,
    line width=2.3pt,
    fill=white,
    font=\sffamily\bfseries\large
  },
  blue vertex/.style={
    vertex,
    draw=topblue
  },
  green vertex/.style={
    vertex,
    draw=topgreen
  },
  yellow vertex/.style={
    vertex,
    draw=midyellow
  },
  red vertex/.style={
    vertex,
    draw=bottomred
  },
  edge/.style={
    draw=edgegray,
    line width=1.35pt,
    line cap=round,
    -{Stealth[length=3.2mm,width=2.2mm]},
    shorten <=1.5pt,
    shorten >=2pt,
    preaction={
      draw=white,
      line width=4.4pt,
      -
    }
  }
}

\usepackage{braket}
\usepackage{indentfirst}
\usepackage[utf8]{inputenc}
\usepackage[english]{babel}
\usepackage{graphicx}   
\usepackage{subcaption}
\usepackage{tikz}
\usetikzlibrary{calc}
\usepackage{booktabs}

\def\ds{\displaystyle}
\def\bea{\begin{array}{c}}
\def\ea{\end{array}}
\def\be{\begin{equation}\bea\ds}
\def\ee{\ea\end{equation}}
\def\bee{\begin{equation}\begin{array}{rcl}\ds}
\def\eee{\end{array}\end{equation}}
\definecolor{boundaryblue}{RGB}{0,110,200}
\definecolor{circleGreen}{RGB}{0,175,85}
\definecolor{curveYellow}{RGB}{220,210,0}
\definecolor{curveDark}{RGB}{160,150,0}
\definecolor{sepRed}{RGB}{245,25,20}

\usepackage[table]{xcolor}
\definecolor{lightgray}{rgb}{0.9,0.9,0.9}

\def\Mc{{\cal M}}
\def\Hc{{\cal H}}

\newtheorem{theorem}{Theorem}[section]

\newtheorem{prop}[theorem]{Proposition}
\let\oldthebibliography\thebibliography
\renewcommand{\thebibliography}[1]{%
  \oldthebibliography{#1}%
  \setlength{\itemsep}{-2pt}%
  \setlength{\parsep}{0pt}%
}

\title{Topology-inspired signals of multipartite entanglement}
\author{
Dmitry Melnikov\textsuperscript{1,2}, \thanks{\texttt{dmitry.melnikov@ufrn.br}} \;
Jefferson Oliveira\textsuperscript{1,2}, \thanks{\texttt{jeffersontoliv@gmail.com}}\;
Hisham Sati\textsuperscript{3,4}, \thanks{\texttt{hsati@nyu.edu}}\;
Vivek Kumar Singh\textsuperscript{5} \thanks{\texttt{vks2024@nyu.edu}}
}

\begin{document}

\maketitle

\begin{center}
\small\itshape

\textsuperscript{1} International Institute of Physics,
Federal University of Rio Grande do Norte,\\
Campus Universit\'ario, Lagoa Nova, Natal-RN 59078-970, Brazil

\smallskip

\textsuperscript{2} Department of Theoretical and Experimental Physics,
Federal University of Rio Grande do Norte,\\
Campus Universit\'ario, Lagoa Nova, Natal-RN 59078-970, Brazil

\smallskip

\textsuperscript{3} Mathematics, Division of Science;
and Center for Quantum and Topological Systems,\\
NYUAD Research Institute, New York University Abu Dhabi, UAE

\smallskip

\textsuperscript{4} Courant Institute of Mathematical Sciences,
New York University, New York, USA

\textsuperscript{5} Center for Quantum and Topological Systems,\\
NYUAD Research Institute, New York University Abu Dhabi, UAE

\end{center}

\vspace{2cm}
\vspace{-2cm}

\begin{abstract}

Multipartite entanglement contains correlations not fully captured by bipartite entropies or individual polynomial invariants. We introduce
topology-inspired ladder signals from the singular-value spectra of six-tensor contractions of tripartite pure states, and employ a multi-quantifier analysis to enhance the resolution of correlation diagnostics. Our signals are invariant under local unitaries and vanish on layerwise-separable states. For pure three-qubit states, we prove the converse: the ladder entropy is positive exactly for genuinely tripartite-entangled states. Combined with the three-tangle, it thus distinguishes the GHZ and W SLOCC classes from states belonging to the union of the biseparable classes. Similarly, for three qutrits, multi-quantifier maps identify distinguished configurations and reveal complementary information to that contained in the degree-36 hyperdeterminant. For Abelian ${\rm U}(1)_k$ Chern--Simons link states, which provide a subclass of stabilizer states, the ladder entropy obtains an exact flat nonzero spectrum determined by
linking numbers. It also places non-Abelian ${\rm SU}(2)_k$ torus link states at distinguished positions on the multi-quantifier maps. The ladder signals are monotones under deterministic pure-state local operations, but need not be monotones on average under selective local measurements.

\end{abstract}

\newpage 

\tableofcontents

%%%%%%%%%%%%%%%%%%%%%%%%%
\section{Introduction}
%%%%%%%%%%%%%%%%%%%%%%%%

Entanglement is a fundamental resource in quantum information and an organizing principle in quantum field theory and quantum gravity. For a bipartite pure state, the Schmidt decomposition reduces its characterization to the spectrum of a reduced density matrix, from which von Neumann and R\'enyi entropies follow. Multipartite entanglement is qualitatively richer: correlations may be shared among several parties in inequivalent ways, with no generally preferred scalar quantifier or canonical extension of the Schmidt decomposition \cite{horodecki_entan_2009,Dur,ES14}.

\smallskip
The three-qubit system already illustrates the difficulty. Under invertible stochastic local operations and classical communication (SLOCC), genuinely tripartite pure states fall into two inequivalent families represented by the Greenberger--Horne--Zeilinger (GHZ) and $W$ states \cite{Dur}. Their distinction is not fully captured by bipartite reductions, while a tripartite measure like the three-tangle only detects GHZ-type entanglement but vanishes on the $W$ class, despite its genuine tripartite correlations \cite{CKW00}. In higher local dimensions, the algebraic structure becomes more intricate. Hyperdeterminants and other polynomial invariants capture important loci of SLOCC degeneracy, but their vanishing does not characterize the absence of multipartite entanglement \cite{GKZ,Miyake,Brem}. For three qutrits, in particular, the degree-$36$ hyperdeterminant provides a useful point of comparison with distinguished real states studied in \cite{Jaffali_2024}.

\smallskip
A complementary line of research constructs multipartite quantities from contraction patterns involving several copies of a state tensor and its complex conjugate. The multi-entropy introduced by Gadde, Krishna, and Sharma generalizes aspects of bipartite entropy and admits a proposed holographic interpretation in terms of minimal bulk networks \cite{GaddeKrishnaSharma2022}. Subsequent investigations of multi-invariants, replica symmetries, and random tensor networks have further developed this connection between tensor contractions and multipartite correlation structure \cite{GaddeHarperKrishna2025,HuLinNechita2026}. At the same time, entanglement signals have been studied as diagnostics of genuinely multipartite correlations, including in holographic states \cite{BalasubramanianKangMurdiaRoss2025}. An important distinction is that detecting a particular correlation structure does not in itself establish monotonicity under local operations: recent work has clarified the role of layerwise-separable states and the limitations of interpreting general signals as operational entanglement measures \cite{Gadde2026}. These developments motivate the search for explicit, tractable spectral constructions with precisely stated invariance and vanishing properties.

\smallskip
Topology provides a second motivation. A topological quantum field theory associates Hilbert spaces to closed boundaries and linear maps or states to cobordisms, with disconnected boundaries naturally supplying several quantum subsystems \cite{Atiyah:1989vu,Witten:1988hf}. In Chern--Simons theory, the complement of a link in a three-manifold prepares a state on the tensor product of the Hilbert spaces associated with its boundary tori. Its amplitudes are encoded in link invariants, giving a concrete setting in which topological data and quantum correlations can be compared \cite{balasubramanian2017multi,SaltonSwingleWalter2017,DSDRZJ2017,Balasubramanian2018Jones}. Earlier studies identified GHZ-like structures for the complements of torus links, while hyperbolic links were proposed to encode other types of entanglement; the relation to monodromy for fibered links has also been developed \cite{Balasubramanian2018Jones,BalasubramanianCummings2025,Cummings:2025zfe}. More recently, multi-entropies of Abelian and non-Abelian Chern--Simons link states have been investigated directly \cite{YuanLiZhou2026}. Further exact and numerical results for genuine multi-entropy in Abelian link states, including higher-component key-ring links, were obtained in \cite{ChangGoswamiIizukaMiyata2026}. The topology of a link complement does not, by itself, fix every property of the prepared state: the TQFT, level, representations, and choice of state construction remain essential.

\smallskip
States arising from Wilson line configurations connecting two-spheres with punctures provide another setup to investigate the relation of entanglement and topology \cite{Melnikov:2018zfn,Dwivedi:2019bzh}. Such configurations were shown to reproduce the SLOCC classification of bipartite entanglement in \cite{Melnikov:2022qyt}. Although their potential in describing classes of multipartite entanglement beyond the GHZ type, such as the W-type entanglement of three qubits, remains unclear, the sphere-based constructions developed the intuition that lead to the constructions used in this work.

\smallskip
Our starting point is the idea that the connectivity of a tensor contraction can be designed to test correlations involving all three parties, extending earlier topology-inspired constructions \cite{Melnikov:2022qyt,Melnikov:2023nzn}. We define a six-vertex ladder operator $L_6$ from a tripartite state tensor and its conjugate, and form a normalized positive operator from $L_6^\dagger L_6$. Its von Neumann, linear, and R\'enyi entropies are spectral signals, distinct in general from entropies of reduced density matrices. We establish local-unitary invariance and prove vanishing on all layerwise-separable pure states.\footnote{In this work, we call biseparable any state admitting tensor product structure for at least one of four bipartitions of a fixed tripartion $ABC$. We call a state layerwise-separable if it admits tensor product structure for any bipartion.} For pure three-qubit states, we further prove the converse: $\operatorname{rank}L_6=1$ if and only if the state is biseparable, so the ladder signals are faithful detectors of genuine tripartite entanglement in that setting. Tensor-product multiplicativity also implies monotonicity under deterministic pure-state local operations in the restricted sense considered in the colored-graph literature. By contrast, a selective local measurement can increase the ladder entropy on average, so it is not a general LOCC entanglement monotone.

\smallskip
Recently, a family of closely related spectral multipartite signals have been independently investigated by Carrozza, Chevrier, and Lionni using colored-graph trace invariants, including constructions with genuine-entanglement detection properties and multipartite entanglement spreads \cite{CarrozzaChevrierLionni2026,CarrozzaChevrierLionniSpreads2026}.
Their particular open-graph operators differ from the six-tensor operator $L_6$ considered here and provide a generalization of a different eight-tensor ladder considered in the topological context~\cite{Melnikov:2023nzn}; the corresponding closed contractions nevertheless belong to the broader class of colored-graph tensor invariants~\cite{Linden:1997qd,CarrozzaChevrierLionniTensor2026}. Their work also distinguishes monotonicity under deterministic pure-state local operations from monotonicity on average under selective LOCC, a distinction that is essential for interpreting our ladder signals.

\smallskip
In this work, ladder signals are studied jointly with established invariants through multi-quantifier maps. For three-qubit pure states, our analytical faithfulness theorem, together with the three-tangle, gives an exact coarse SLOCC distinction: $\tau_3>0$ identifies the GHZ class, $\tau_3=0$ with $\tau_L>0$ identifies the W class, and $\tau_L=0$ characterizes the biseparable locus. This result does not resolve the individual biseparable SLOCC orbits. Beyond this exact distinction, numerical multi-quantifier maps reveal distinguished boundary configurations and the complementary spectral information encoded by von Neumann and linear ladder signals.

\smallskip
For three qutrits, we compare the ladder signals with the degree-$36$ hyperdeterminant on normalized real semisimple states and extend the numerical exploration to larger families. The resulting maps locate distinguished boundary configurations, including states identified in earlier work by maximizing the hyperdeterminant within the relevant family \cite{Jaffali_2024}. These observations characterize the sampled state families; they do not amount to a complete classification of three-qutrit SLOCC orbits.

\smallskip
We then evaluate the construction on states prepared by three-dimensional Chern--Simons theories. In the Abelian $U(1)_k$ theory, we obtain an exact flat-spectrum result for the normalized ladder operator, with rank determined arithmetically by the linking numbers modulo the level $k$. In particular, the ladder von Neumann signal is a logarithm of the corresponding rank. A useful comparison is provided by the genuine tri-entropy of \cite{YuanLiZhou2026}: its proposed general-index formula contains the same linking-number factor, and at R\'enyi index $n=1$ agrees with half our ladder von Neumann signal. The new result here is the exact flat singular-value spectrum of a specified six-tensor ladder, not a new independent entropy value on this Abelian family. The replica-based genuine multi-entropy and the ladder signals remain distinct constructions, especially away from these states and at other R\'enyi indices. In non-Abelian ${\rm SU}(2)_k$ theory, we study torus-link and Borromean-link states numerically, comparing their positions with those of generic multipartite states. Together, the analytical and numerical results connect tensor-contraction spectra with topological link data without asserting a universal topological classification of entanglement.

\smallskip
The paper is organized as follows. Section~\ref{Sec-Multipartite} reviews multipartite invariants and entanglement signals. Section~\ref{sec:ladder-construction} defines the ladder and analyzes its mathematical properties. Section~\ref{sec:maps} investigates the three-qubit and three-qutrit maps. Section~\ref{sec:topentanglement} studies Chern--Simons link states and explains the topological motivation behind the ladder signals. We conclude with open questions, while the appendix contains proofs of the ladder's invariance and separability properties and the Abelian spectral formula.

%%%%%%%%%%%%%%%%%%%%%%%%%%%%%%%%%%%%%%%%%%%%%%%%%%%%%%%%%%%
\section{Multipartite entanglement: invariants and signals}
\label{Sec-Multipartite}
%%%%%%%%%%%%%%%%%%%%%%%%%%%%%%%%%%%%%%%%%%%%%%%%%%%%%%%%%%%

%%%%%%%%%%%%%%%%%%%%%%%%%%%%
\subsection{Entanglement measures and signals}
\label{sec:signals}
%%%%%%%%%%%%%%%%%%%%%%%%%%%%%
Before introducing our quantifier, it is useful to distinguish between an \emph{entanglement measure} and an \emph{entanglement signal}. An
entanglement measure aims to assign a quantitative amount of entanglement to a state and is therefore expected to satisfy suitable operational requirements.
By contrast, an entanglement signal is generally designed to detect or certify a particular entanglement structure, without necessarily quantifying its magnitude.

%%%%%%%%%%%%%%%%%%%%%%%%%%
\subsubsection{Entanglement measures}
%%%%%%%%%%%%%%%%%%%%%%%%%

An \emph{entanglement measure} assigns a nonnegative quantity to a quantum state relative to a specified partition, typically as a function 
$E:\mathcal S(\mathcal H)\to\mathbb R_{\geq0}$ \cite{BDSW,VPRK,Vidal00,Ben,ES14,BZ17}. 
The basic requirements are invariance under local changes of basis, vanishing on the relevant class of separable states, and suitable
monotonicity under local operations and classical communication (LOCC).
For local unitaries $U=U_A\otimes U_B\otimes U_C$, the first condition reads
\begin{equation}
 E(U\varrho U^\dagger)=E(\varrho).
 \label{eq:measure-lu}
\end{equation}
A standard form of deterministic LOCC monotonicity is
\begin{equation}
 E\bigl(\Lambda(\varrho)\bigr)\leq E(\varrho),
 \qquad \Lambda\in\mathrm{LOCC}.
 \label{eq:measure-locc}
\end{equation}
The stronger requirement of monotonicity on average under selective local measurements is $\sum_i p_i E(\varrho_i)\leq E(\varrho)$,
where $p_i$ and $\varrho_i$ are the measurement probabilities and conditional output states.  Faithfulness, convexity, additivity,
and continuity may be desirable in particular settings, but they are not universal requirements for every entanglement measure.

\smallskip
For bipartite pure states, the reduced von Neumann entropy $S(\varrho_A)=-\operatorname{Tr}(\varrho_A\log\varrho_A)$ gives the
standard entanglement entropy.  Other familiar quantifiers include entanglement of formation, concurrence for two qubits, and
negativity-based measures; in multipartite systems, the three-tangle provides an important but class-selective example
\cite{CKW00,ES14}.  These constructions answer questions about the amount or operational usefulness of entanglement; our aim below is
instead to probe its finer multipartite structure.

\subsubsection{Multipartite entanglement signals}
\label{sec:multipartite-signals}

An \emph{entanglement signal} is intended to detect a structural feature of multipartite correlations rather than to assign a unique
operational amount of entanglement.  This distinction is particularly useful because bipartite entropies and polynomial invariants may leave
different multipartite configurations indistinguishable.  A signal can therefore be informative even when it is not a monotone under
LOCC, provided its transformation and vanishing properties are specified precisely.

\smallskip
A basic distinction is between \emph{biseparable} and more generally \emph{layerwise-separable} pure states.  For example, let party $B$
contain subsystems $B_1$ and $B_2$, and consider
\begin{equation}
 |\psi\rangle=|\phi\rangle_{AB_1}\otimes|\chi\rangle_{B_2C},
 \label{eq:layerwise-example}
\end{equation}
where both factors are entangled.  This state can be entangled across each of the three global bipartitions, although its correlations arise 
from two independent entangled pairs rather than from a single irreducible tripartite resource.

\smallskip
More generally, a pure state is called layerwise-separable if there are local decompositions
\begin{equation}
 \mathcal H_X=\bigotimes_{r}\mathcal H_X^{(r)},
 \quad X\in\{A,B,C\},\qquad
 |\psi\rangle=\bigotimes_r|\psi^{(r)}\rangle,
 \label{eq:layerwise-factorization}
\end{equation}
with each layer $|\psi^{(r)}\rangle$ separable across at least one bipartition; the chosen bipartition may differ between layers.
Every biseparable pure state is included in this class, but the converse need not hold when the local spaces admit nontrivial
tensor factorizations.

\smallskip
A stringent notion proposed in \cite{Gadde2026} calls a locally unitary invariant function $f$ a genuine multipartite entanglement signal if
\begin{equation}
 f(|\psi\rangle)=0
 \quad\text{for every layerwise-separable }|\psi\rangle.
 \label{eq:strong-signal-condition}
\end{equation}
A nonzero value then rules out all such decompositions; a zero value, however, does not prove that a layerwise decomposition exists.
This is a detection criterion, not an assertion that a signal quantifies an entanglement resource.  In particular, demanding
additional faithfulness and monotonicity properties can be incompatible with this stronger vanishing condition
\cite{Gadde2026}.

\smallskip 
In the present work, we construct ladder signals as
entropy-like functions of an auxiliary tensor contraction.
We establish local-unitary invariance
(Proposition~\ref{prop:ladder-lu}) and prove that these
signals vanish on all layerwise-separable pure states
(Proposition~\ref{prop:ladder-layerwise}).
The latter result follows from the multiplicativity of
the ladder operator under tensor products of independent
layers. Neither the converse implication nor monotonicity
under local operations is asserted.

%%%%%%%%%%%%%%%%%%%%%%%%%%%%%%%%%%%%%%%%%%%%
\subsection{Hyperdeterminants and three-tangle}
\label{sec:hyperdet}
%%%%%%%%%%%%%%%%%%%%%%%%%%%%%%%%%%%%%%%%%%%%%%

A pure $n$-partite state is specified, upon choosing local bases, by a tensor of coefficients $c=(c_{i_1\cdots i_n})$:
\begin{equation}
\label{eq:multipartite-coefficients}
  |\psi\rangle
   =\sum_{i_1=0}^{k_1}\cdots\sum_{i_n=0}^{k_n}
      c_{i_1\cdots i_n}
      |i_1\rangle\otimes\cdots\otimes|i_n\rangle.
\end{equation}
Local invertible transformations act on these tensors through ${\rm GL}(k_1+1,\mathbb C)\times\cdots\times {\rm GL}(k_n+1,\mathbb C)$.
The corresponding orbits give the stochastic local operations and classical communication (SLOCC) equivalence classes of nonzero 
pure states, understood projectively. Polynomial invariants of the subgroup ${\rm SL}(k_1+1,\mathbb C)\times\cdots\times {\rm SL}(k_n+1,\mathbb C)$
provide algebraic information about these classes \cite{Linden:1997qd,Linden:2001fkw,Miyake}.
In particular, their vanishing loci are preserved by invertible local transformations, even though their numerical values 
may change under the full SLOCC group.

\smallskip
An important family of such polynomials is formed by \emph{hyperdeterminants}, which generalize the matrix determinant to certain
formats of higher-order tensors \cite{GKZ}. Geometrically, let
\begin{equation}
  F_c(x^{(1)},\ldots,x^{(n)})
    =\sum_{i_1,\ldots,i_n}
      c_{i_1\cdots i_n}
      x^{(1)}_{i_1}\cdots x^{(n)}_{i_n}
\end{equation}
be the multilinear form associated with $c$.
When the projective dual of the corresponding Segre variety is a hypersurface, its defining equation is the hyperdeterminant $\Delta(c)$.
Thus $\Delta(c)=0$ precisely when $F_c$ is degenerate: there exist nonzero projective vectors $x^{(1)},\ldots,x^{(n)}$ at which all first
partial derivatives of $F_c$ vanish. This discriminant interpretation explains why the vanishing of a hyperdeterminant is an algebraically
meaningful condition on a multipartite state.

\smallskip
For two qubits, the relevant invariant is the ordinary determinant of the $2\times2$ coefficient matrix, related to the pure-state concurrence
\cite{Hill:1997pfa,Wooters} by
\begin{equation}
  C(|\psi\rangle)=2\bigl|\det(c_{ij})\bigr|.
\end{equation}
For three qubits, Cayley's hyperdeterminant $\Delta_{222}$ is a homogeneous polynomial of degree four. In the conventional normalization, the
three-tangle is
\begin{equation}
\label{eq:three-tangle-hyperdet}
  \tau_3(|\psi\rangle)=4\bigl|\Delta_{222}(c)\bigr|.
\end{equation}
Equivalently, using the antisymmetric ${\rm SL}(2,\mathbb C)$-invariant tensor $\epsilon_{ij}$, it admits the contraction appearing in the
Coffman--Kundu--Wootters construction \cite{CKW00,OS05}:
\begin{equation}
\label{3tangle}
  \tau_3
   =2\left|\sum_{\mathrm{all}}
      c_{ijk}\,c_{i'j'm'}\,c_{npm}\,c_{n'p'k'}\,
      \epsilon_{ii'}\epsilon_{jj'}\epsilon_{kk'}
      \epsilon_{mm'}\epsilon_{nn'}\epsilon_{pp'}\right|.
\end{equation}

\smallskip
The polynomial $\Delta_{222}$ is invariant under ${\rm SL}(2,\mathbb C)^3$; its absolute value, and therefore $\tau_3$, is invariant under local
unitaries. Unlike the polynomial itself, $\tau_3$ is a nonnegative entanglement monotone for normalized pure three-qubit states. We can illustrate $\tau_3$ by a closed diagram formed by four state tensors:
\begin{equation}\label{threeT}
    \tau = 2 \, \left|\,
    \begin{tikzpicture}[
        baseline={([yshift=-.5ex]current bounding box.center)}, 
        scale=1.15, 
        tensor/.style={circle, draw, thick, minimum size=8mm, inner sep=0pt, outer sep=0pt, font=\small},
        epsilon/.style={circle, draw, fill=black, text=white, minimum size=3.2mm, inner sep=0.5pt, font=\tiny}
    ]
        \node[tensor] (C1) at (0, 1.5) {$C$};
        \node[tensor] (C2) at (1.5, 1.5) {$C$};
        \node[tensor] (C3) at (0, 0) {$C$};
        \node[tensor] (C4) at (1.5, 0) {$C$};

        \draw[thick] (C1.28)  -- (C2.152) node[midway, epsilon] {$\epsilon$};
        \draw[thick] (C1.332) -- (C2.208) node[midway, epsilon] {$\epsilon$};

        \draw[thick] (C3.28)  -- (C4.152) node[midway, epsilon] {$\epsilon$};
        \draw[thick] (C3.332) -- (C4.208) node[midway, epsilon] {$\epsilon$};

        \draw[thick] (C1.south) -- (C3.north) node[midway, epsilon] {$\epsilon$};
        \draw[thick] (C2.south) -- (C4.north) node[midway, epsilon] {$\epsilon$};
    \end{tikzpicture}
    \,\right|
\end{equation}

\smallskip
This invariant distinguishes GHZ-type entanglement from the other three-qubit SLOCC classes. For the standard representatives,
\begin{equation}
  \tau_3(|\mathrm{GHZ}\rangle)=1,
  \qquad \tau_3(|W\rangle)=0.
\end{equation}
The three-tangle also vanishes on biseparable states. Hence a nonzero value certifies membership in the GHZ SLOCC class, but a zero value does
\emph{not} imply the absence of genuine tripartite entanglement: the $W$ class is a counterexample. It is therefore important to distinguish
an invariant that detects a particular algebraic stratum from a quantifier that detects every form of genuine multipartite entanglement.

\smallskip
The GKZ hyperdeterminant does not exist as a nontrivial hypersurface equation for every tensor format. Writing the local dimensions as
$d_i=k_i+1$, its existence criterion is \cite{GKZ}
\begin{equation}
\label{eq:hyperdet-format}
  k_i\leq\sum_{j\neq i}k_j
  \qquad\text{for every }i.
\end{equation}
This criterion concerns the dual Segre variety and must not be confused with the existence of states having maximally mixed one-party reduced
density matrices. Moreover, whenever a hyperdeterminant exists, its polynomial degree and number of terms typically grow rapidly with the
local dimensions.

\smallskip
The three-qutrit case is particularly interesting. The hyperdeterminant $\Delta_{333}$ has degree $36$ in the $27$ coefficients of a tensor in
$(\mathbb C^3)^{\otimes3}$. Although expanding it directly in these coefficients is unwieldy, a closed expression is known in terms of the
fundamental ${\rm SL}(3,\mathbb C)^3$-invariants $I_6$, $I_9$, and $I_{12}$, of degrees $6$, $9$, and $12$ \cite{Brem}:
\begin{equation} 
\label{eq:hyperdet-fundamental-invariants}
\Delta_{333}= I_6^3I_9^2-I_6^2I_{12}^2
  +36I_6I_9^2I_{12}
 +108I_9^4-32I_{12}^3.
\end{equation}
Here the invariant generators are normalized as in \cite{Brem}. For explicit calculations, it is useful to restrict this invariant to
semisimple normal forms.

\smallskip
The ${\rm SL}(3,\mathbb C)^3$-orbits on $(\mathbb C^3)^{\otimes3}$ were studied by Nurmiev \cite{Nur00}, using the theory of graded semisimple Lie
algebras developed by Vinberg \cite{vinberg,vinberg79} and related methods \cite{kora}. Through the relevant $\mathbb Z_3$-grading of the
Lie algebra of type $E_6$, a tensor admits a Jordan decomposition
\begin{equation}
\label{eq:qutrit-jordan}
  c=s+e,\qquad [s,e]=0,
\end{equation}
where $s$ is semisimple and $e$ is nilpotent. The ${\rm SL}(3,\mathbb C)^3$ orbit of a semisimple element is closed in the Zariski topology,
whereas the orbit closure of a nilpotent element contains the origin. Polynomial invariants have the same value on $c$ and its semisimple
part $s$; in particular,
$\Delta_{333}(c)=\Delta_{333}(s)$.

\smallskip
Every semisimple tensor is ${\rm SL}(3,\mathbb C)^3$-equivalent to a tensor in the three-parameter family
\begin{equation}
\label{semisimpleState}
  |\psi_S\rangle=a|v_1\rangle+b|v_2\rangle+c|v_3\rangle,
\end{equation}
where the mutually orthonormal vectors are
\begin{align}
  |v_1\rangle&= \tfrac{1}{\sqrt3} \big(|000\rangle+|111\rangle+|222\rangle\big), 
  \\
  |v_2\rangle&=\tfrac{1}{\sqrt3} \big( |012\rangle+|120\rangle+|201\rangle \big),
  \\
  |v_3\rangle&=\tfrac{1}{\sqrt3} \big( |021\rangle+|102\rangle+|210\rangle \big).
\end{align}
When this representative is normalized, the parameters obey $|a|^2+|b|^2+|c|^2=1$. This normalization is a restriction on the
representatives considered here: general nonunitary SLOCC transformations do not preserve the Hilbert-space norm. Therefore,
results obtained by optimizing $|\Delta_{333}|$ over normalized semisimple representatives need not establish global extrema over all
normalized three-qutrit pure states.

\smallskip
On the semisimple family, the degree-$36$ hyperdeterminant takes the factorized form \cite{Brem}:
\begin{align}
\label{333hiperdet}
\Delta_{333}(|\psi_S\rangle)
={}&-\tfrac{4}{3^{18}}\,a^3b^3c^3(a+b+c)^3\nonumber\\
&\times(a^2+2ab-ac+b^2-bc+c^2)^3
\times(a^2-ab+2ac+b^2-bc+c^2)^3\nonumber\\
&\times(a^2-ab-ac+b^2+2bc+c^2)^3 
\times(a^2-ab-ac+b^2-bc+c^2)^3.
\end{align}
In particular, the three-qutrit GHZ state $|v_1\rangle$ has $\Delta_{333}(|v_1\rangle)=0$, even though each of its one-party
reduced states is maximally mixed. Thus the zero locus of the hyperdeterminant is not a criterion for the absence of genuine
tripartite entanglement.

\smallskip
These examples show both the strength and the limitations of hyperdeterminants: they characterize important algebraic degeneracy
loci and SLOCC strata, but need not separate different genuinely multipartite entangled configurations. This motivates the
complementary ladder construction in Section~\ref{sec:ladder-construction}, where entropy-like quantities associated with tensor contractions
probe additional spectral information.

%%%%%%%%%%%%%%%%%%%%%%%%%%%%%%%%%%%%%%%%%%%%%%%%%%%%%%%%%%%
\subsection{Multi-quantifier analysis of entanglement}
%%%%%%%%%%%%%%%%%%%%%%%%%%%%%%%%%%%%%%%%%%%%%%%%%%%%%%%%%%%%

\smallskip
No single scalar function of a quantum state is expected to capture all the features of quantum correlations present in it. Different entanglement quantifiers, or measures, can highlight different features of quantum entanglement. Let us illustrate how combinations of several quantifiers can provide some insight into the existence of different entanglement classes.

\begin{figure}[t]
    \centering
    \begin{subfigure}[t]{0.48\textwidth}
            \centering
            \includegraphics[width=\textwidth]{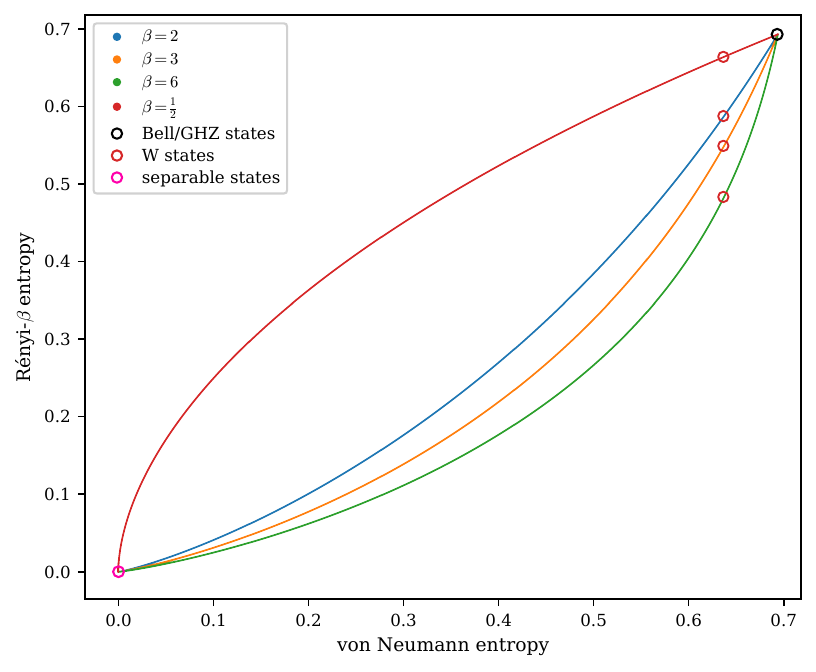}
            \caption{}
            \label{fig:Renyi_entropies_qubits}
    \end{subfigure}
    \hfill
    \begin{subfigure}[t]{0.48\textwidth}
            \centering
            \includegraphics[width=\textwidth]{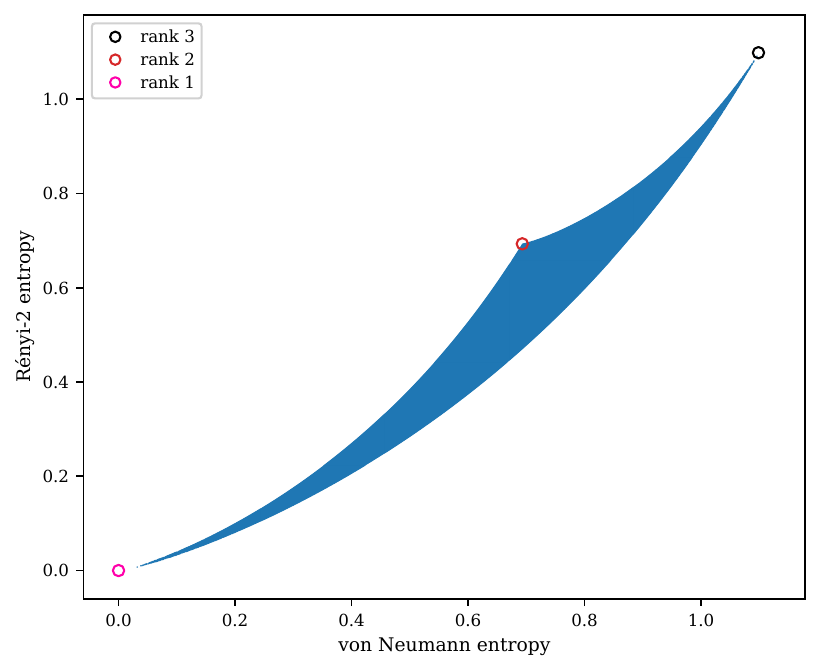}
            \caption{}
            \label{fig:Renyi_entropies_qutrits}
    \end{subfigure}
      \vspace{-3mm} 
    \caption{\footnotesize (a) Correlations between the Rényi entropy $R_{\beta}$ and the von Neumann entropy $R_1$ for random two-qubit quantum states with real coefficients. In 
    this plot we also indicate the 
    positions of single-qubit reduced density matrices of GHZ and W states. (b) Similar correlations of the entropies of random two-qutrit states. Cusps in the plot correspond to states with maximal entropy for
     the given rank of the reduced density matrix.}
    \label{fig:Renyi-entropies-1}
\end{figure}

\smallskip
Let us start with qubits in a pure state and use some very common measures, such as Rényi entropies $R_\beta$. A comparison of $R_\beta$ with several different $\beta$ is shown in figure~\ref{fig:Renyi_entropies_qubits} for random states of two qubits. The basic fact that can be inferred from the comparison is that all $R_\beta$ contain essentially the same data: they are minimal for the separable states, maximal for the states in the Bell class, and are 
monotonous functions of the von Neumann entropy. 

\smallskip
If one extends the analysis to three-qubit states, parameterizing them by single-qubit reduced density matrices, no new information is obtained, since such density matrices do not distinguish the two-qubit 
and three-qubit situations. For the latter, the GHZ state will appear among the states maximizing the entropies, together with some biseparable states, while the W state will not be distinguishable from other, 
more generic states, as shown in figure~\ref{fig:Renyi_entropies_qubits}. To distinguish different multipartite classes, we will need some truly multipartite measures.

\begin{figure}
    \centering
\includegraphics[width=0.5\linewidth]{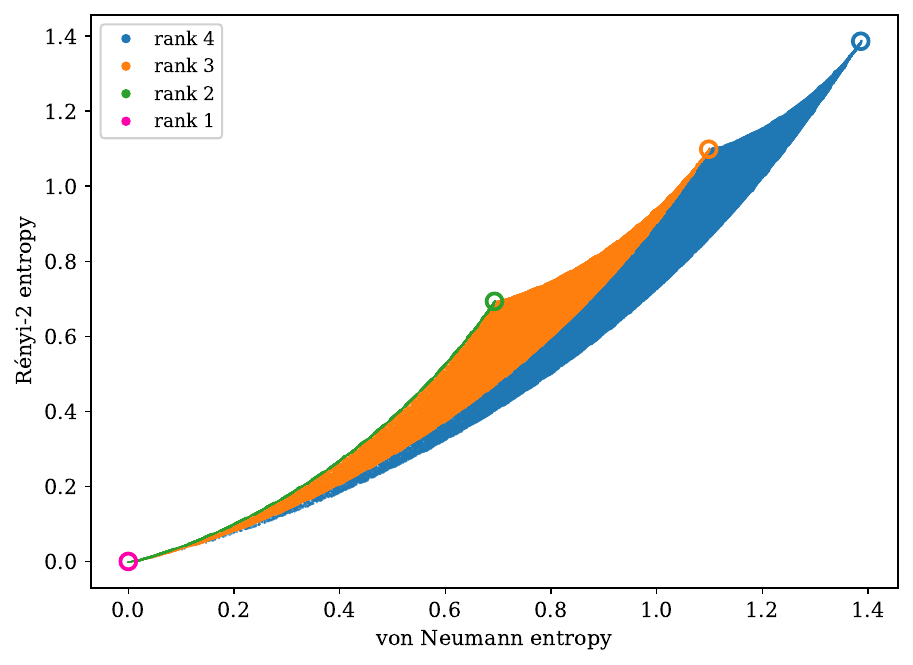}
\vspace{-4mm} 
    \caption{\footnotesize Superposition of $d=4$, $d=3$ and $d=2$ density matrices, each with a different color. The colored regions have a nested structure corresponding to three different SLOCC classes 
    (and the fourth being the point at the origin).}
    \label{fig:Renyis-superposition}
\end{figure}

\smallskip
Let us now look at qutrits. We will focus on the comparison of the von Neumann entropy $S$ and the second Rényi entropy $S_2$. The map of different two-qutrit states is shown in Figure~\ref{fig:Renyi_entropies_qutrits}. 
The qutrit case shows some new features: First, the map between $S$ and $S_2$ is not one-to-one -- the states fill a two-dimensional region. Second, apart from the maximum and the minimum, there is 
another special point -- a cusp corresponding to states with rank-two reduced density matrices, such as
\be
\tfrac{1}{2}\big(
|0\rangle\langle 0| + |2\rangle\langle 2| \big)
\ee
and to all locally unitary equivalent qutrit density matrices, with both entropies equal to $\log2$.
In other words, we see that measure maps highlight the special states of the SLOCC classification: One can extend the game to arbitrary qudit density matrices and find that for bipartite 
systems of dimension $d\times d$ there will be $d$ cusps, including the maximally entangled and completely separable cases. It is also instructive to check how the classes themselves 
appear in the maps. This can be achieved by superposing the plots for qubits, qutrits, etc. This is done in figure~\ref{fig:Renyis-superposition}, where we show different classes of the $d=4$ case.

\smallskip
In the main part of this work, we will discuss similar maps for tripartite systems. We will use some known quantifiers of multipartite entanglement and introduce some new ones. When analyzed together, they will allow us to distinguish multipartite states with known special properties, such as the states of the W class in the three-qubit system. We will use the new quantifiers to extend the analysis to the three-qutrit 
systems and rediscover the states known to maximize the hyperdeterminant $\Delta_{333}$, as well as a few other states that we propose as possible markers of the entanglement classes.

%%%%%%%%%%%%%%%%%%%%%%%%%%%
\section{Topology-inspired ladder construction}
\label{sec:ladder-construction}
\label{sec:vonNeumann}
%%%%%%%%%%%%%%%%%%%%%%%%%%%%%%%%%

\smallskip
The TQFT paradigm tells us that the topology of a tensor-network contraction contains information about the organization of multipartite correlations. In a bipartite pure state, separability is equivalent to the rank-one property of the matrix of state coefficients, and the entropy of a reduced density matrix measures the departure from that situation. For three parties, a single bipartite reduction does not capture the full range of multipartite entanglement structures. We therefore seek operators constructed directly from a tripartite state tensor whose spectral properties reflect contractions involving all three parties \cite{GaddeKrishnaSharma2022,Melnikov:2022qyt}.

\smallskip
The motivating diagram is a six-vertex ladder.  We first present the contraction for real amplitudes and then its extension to complex states.  We subsequently associate a
 positive normalized operator to the contraction and investigate the resulting quantities under local transformations and on separable states.  We use the term \emph{signal} 
 rather than \emph{entanglement measure}, since the standard operational monotonicity requirements need not hold.

\subsection{Tensor-network construction of the ladder operator}
\label{subsec:ladder-operator}

\begin{figure}[ht]
  \centering
  \includegraphics[width=0.7\linewidth]{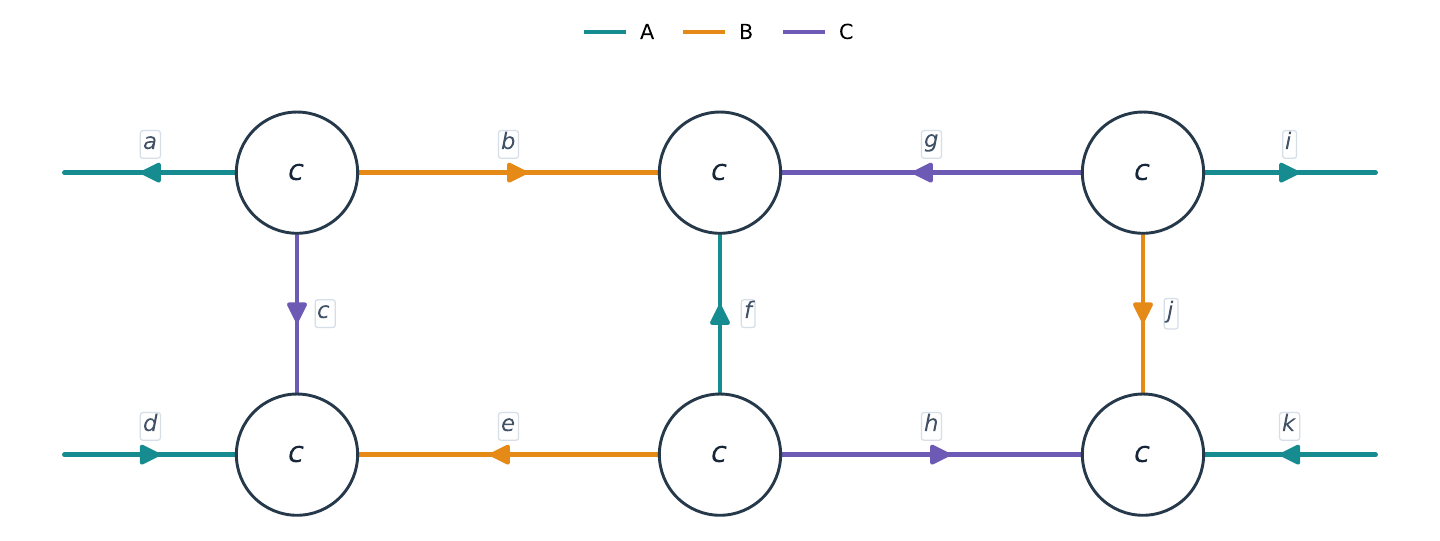}
  \vspace{-4mm} 
  \caption{ \footnotesize The six-vertex ladder underlying the tensor contraction.
  Edge colors identify the subsystem labels $A$, $B$, and $C$;
  the four open indices belong to subsystem $A$.
  For complex amplitudes, the placement of conjugations is encoded by the edge orientation, in accordance with the algebraic specification in Eq.~\eqref{l6}.}
  \label{l6_fig}
\end{figure}

Let
\begin{equation}
 |\psi\rangle = \sum_{a,b,c}c_{abc}\,|a\rangle_A\otimes
 |b\rangle_B\otimes|c\rangle_C\,,
 \qquad \sum_{a,b,c}|c_{abc}|^2=1\,,
 \label{eq:ladder-state}
\end{equation}
be a normalized pure state on
$\mathcal H_A\otimes\mathcal H_B\otimes\mathcal H_C$, where $\dim\mathcal H_X=d_X$. The state coefficients may be complex.
We define a six-tensor ladder by contracting the indices of six copies of the state tensor in a pattern illustrated in Figure~\ref{l6_fig}. The resulting tensor has four free indices in subsystem $A$, while all the remaining indices are contracted.

\smallskip
For complex amplitudes, three of the state tensors will be complex conjugated in accordance with the direction of the arrows in Figure~\ref{l6_fig}: The three arrows on each unconjugated tensor $c_{abc}$ point outward, while those on each conjugated tensor $\bar{c}_{abc}$ point inward. Thus, every contracted line is oriented from an unconjugated tensor to a conjugated one. Overbars are omitted from the tensor labels in the diagram; their conjugation status is indicated by the arrows as follows:
\begin{figure}[ht]
    \centering
    \includegraphics[width=0.45\linewidth]{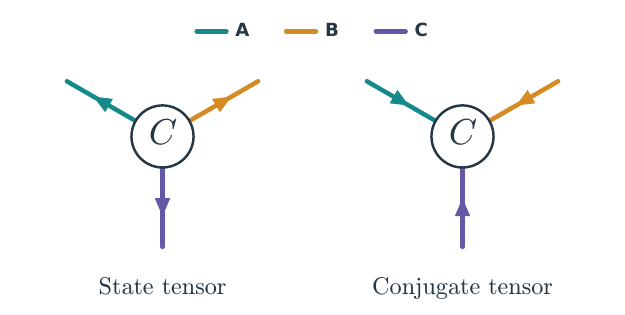}
    \label{fig:state_conj_state_arrows}
\end{figure}

Algebraically, we define the complex ladder $L_6=L_6(\psi)$ by
\begin{equation}
 (L_6)_{(a,d),(i,k)}
 =\sum_{b,c,e,f,g,h,j}
 c_{abc}\,\overline{c_{dec}}\,
 \overline{c_{fbg}}\,c_{feh}\,
 c_{ijg}\,\overline{c_{kjh}}.
 \label{l6}
\end{equation}
The paired indices $(a,d)$ and $(i,k)$ are treated as composite matrix indices, so $L_6$ is a complex $d_A^2\times d_A^2$ matrix. 
Each internally summed index occurs once in a coefficient and once in a conjugate coefficient, giving the covariance needed for
local-unitary invariance (Proposition~\ref{prop:ladder-lu}).  When $c_{abc}\in\mathbb R$, Eq.~\eqref{l6} specializes to a real version $(L_6^{\mathbb R})_{(a,d),(i,k)}$,
which has the same formula, except removing the conjugation. 

\smallskip
A fully contracted version of the same tensor appears in \cite{Linden:1997qd}, for example, among other tensor invariants. In this work, we will use $L_6$ to define an entanglement signal vanishing on all biseparable $c_{abd}$. Note that the horizontal links of the ladder in Figure~\ref{l6_fig} are formed by double chains corresponding to subsystems $A$, $B$ and $C$. If any of the subsystems is separable, the corresponding double link will be broken, and the ladder will split into disconnected pieces. Such a situation implies that $L_6$ is a rank-one matrix. Consequently, the von Neumann formula on any such $L_6$ must give zero result. 

\smallskip

There is no reason for $L_6$ itself to be Hermitian or positive. In the diagrammatic language that can be seen by flipping the orientation of all the edges, which produces an inequivalent ladder. Accordingly, directly substituting $L_6/\operatorname{Tr}L_6$ into a von Neumann entropy does not, in general, yield a well-defined real-valued entropy. Instead, we will use the singular-value data of $L_6$, as described next.

\subsection{Entropy-like ladder signals}
\label{sec:purities}

Whenever $L_6(\psi)\neq 0$, define the normalized positive operator
\begin{equation}
  \rho_L(\psi)=\frac{L_6(\psi)^\dagger L_6(\psi)}
 {\operatorname{Tr}\bigl(L_6(\psi)^\dagger L_6(\psi)\bigr)}.
 \label{eq:ladder-rho}
\end{equation}
Although $\rho_L$ acts on a doubled local index space, it is an \emph{auxiliary operator} associated with the state tensor, not in general a reduced density matrix of the original quantum state. It is positive semidefinite and has unit trace, and its eigenvalues are the normalized squared singular values of $L_6$.

The scalar contraction $\operatorname{Tr}(L_6^\dagger L_6)$, which provides the normalization of the ladder operator, is represented diagrammatically in the figure bellow,

\begin{figure}[ht]
    \centering
    \includegraphics[width=0.35\linewidth]{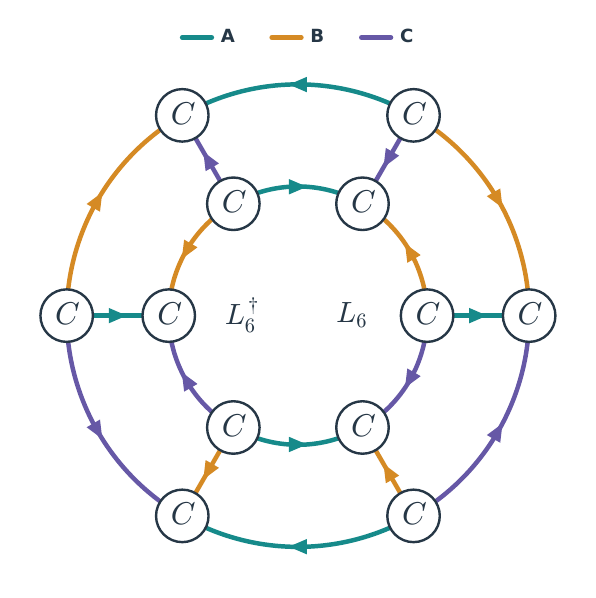}

\label{trace_l6_dagger_l6}
\end{figure}

\smallskip
We define the \emph{ladder von Neumann signal} as
\begin{equation}
  \tau_L(\psi)=-\operatorname{Tr}\bigl(\rho_L(\psi)
 \log\rho_L(\psi)\bigr),
 \label{vNmeasure}
\end{equation}
with the convention $0\log0=0$.  Similarly, we define the \emph{ladder linear-entropy signal} as
\begin{equation}
  S_L(\psi)=1-\operatorname{Tr}\bigl(\rho_L(\psi)^2\bigr)
 =1-\frac{\operatorname{Tr}\bigl[(L_6^\dagger L_6)^2\bigr]}
 {\bigl(\operatorname{Tr}[L_6^\dagger L_6]\bigr)^2}.
 \label{impurity}
\end{equation}
More generally, for $\alpha>0$ and $\alpha\neq 1$, the \emph{ladder R\'enyi signals} is defined as
\begin{equation}
 R_{L,\alpha}(\psi)
 =\frac{1}{1-\alpha}\log
 \operatorname{Tr}\bigl(\rho_L(\psi)^\alpha\bigr).
 \label{eq:ladder-renyi}
\end{equation}
The unnormalized traces $\operatorname{Tr}[(L_6^\dagger L_6)^m]$ are polynomial functions of the state coefficients and their complex conjugates
for positive integers $m$; after normalization, the corresponding purities and moments are generally rational functions.

\smallskip
Writing the nonzero eigenvalues of $\rho_L$ as $\lambda_r$, one has
\begin{equation}
 \tau_L=-\sum_r\lambda_r\log\lambda_r,
 \qquad S_L=1-\sum_r\lambda_r^2,
 \label{eq:ladder-spectral}
\end{equation}
with\footnote{Despite $\rho_L$ being a $d_A^2\times d_A^2$ matrix, the actual bounds for the signals are $\log d_A$ and $1-1/d_A$, respectively.}
\begin{equation}
 0\leq\tau_L\leq 2\log d_A,
 \qquad 0\leq S_L\leq 1-\frac{1}{d_A^2}.
 \label{eq:ladder-bounds}
\end{equation}
The signals vanish exactly when $\rho_L$ has rank one (equivalently, when $L_6$ has rank one).  These statements concern normalized
positive operators and do not, on their own, establish entanglement monotonicity.  If $L_6=0$ for an exceptional input state, the normalization in 
Eq.~\eqref{eq:ladder-rho} is undefined; that case must be treated separately rather than assigning an entropy without justification.

\smallskip
\paragraph{Example: generalized GHZ states.}
For
\begin{equation}
 |\mathrm{GHZ}_{\boldsymbol\alpha}\rangle
 =\sum_{r=0}^{d-1}\alpha_r|r,r,r\rangle,
 \qquad \sum_r|\alpha_r|^2=1,
 \label{eq:generalized-ghz}
\end{equation}
Eq.~\eqref{l6} gives a diagonal $L_6$ supported on composite indices $(r,r)$, with entries $|\alpha_r|^6$. Hence the nonzero eigenvalues of $\rho_L$ are
\begin{equation}
 \lambda_r=\frac{|\alpha_r|^{12}}
 {\sum_s|\alpha_s|^{12}}.
 \label{eq:ghz-ladder-spectrum}
\end{equation}
In particular, the equally weighted $d$-level GHZ state has $\tau_L=\log d$ and $S_L=1-1/d$, as is the case for the von Neumann entropy and linear entropy of the conventional one-party entanglement density matrix. However, away from equal weights, these data are not equivalent even within this simple state family.

%%%%%%%%%%%%%%%%%%%%%%%%%%%%%%%%%
\subsection{ Properties of ladder signals}
\label{subsec:ladder-properties}
%%%%%%%%%%%%%%%%%%%%%%%%%%%%%%%%%

%%%%%%%%%%%%%%%%%%%%%%%%%%%%%%%%%
\subsubsection{Local-unitary invariance and permutation symmetry}
\label{subsubsec:lu-permutation}
%%%%%%%%%%%%%%%%%%%%%%%%%%%%%%%%%

The spectral quantities associated with $L_6$ are independent of the choice of local basis. Under the local unitary transformation $|\psi'\rangle=(U_A\otimes U_B\otimes U_C)|\psi\rangle$, the operator in Eq.~\eqref{l6} obeys
\begin{equation}
L_6(\psi')=K_A L_6(\psi)K_A^{\mathsf T},\qquad K_A=U_A\otimes\overline{U_A}.\label{eq}\end{equation}
As shown in Proposition~\ref{prop:ladder-lu}, this transformation preserves the spectrum of $\rho_L$. Thus, wherever defined, $\tau_L$, $S_L$, and $R_{L,\alpha}$ depend only on the local-unitary equivalence class of $|\psi\rangle$.

\smallskip
The ladder orientation singles out subsystem $A$ as the subsystem carrying the open indices. There is nevertheless an \emph{exact}
reflection symmetry between the other two parties.  If
$c^{BC}_{abc}=c_{acb}$ denotes the tensor obtained by interchanging
$B$ and $C$, direct relabelling of the summed indices in
Eq.~\eqref{l6} gives
\begin{equation}
 L_6(c^{BC})=L_6(c)^{\mathsf T}.
 \label{eq:ladder-BC-transpose}
\end{equation}
Since transposition preserves singular values, all ladder spectral
signals are invariant under exchange of $B$ and $C$ while $A$ is
kept as the open-index party.  In contrast, changing the open-index
party from $A$ to $B$ or $C$ need not preserve the spectrum.

\smallskip 
For example, the normalized real three-qubit state
\begin{equation}
 |\omega\rangle=\tfrac{1}{\sqrt{14}}\big(
 {|001\rangle+2|010\rangle+3|100\rangle}
\big)
 \label{eq:permutation-example}
\end{equation}
has, via Eq.~\eqref{l6}, 
$\tau_L^{(A)}\simeq 0.026850$,
$\tau_L^{(B)}\simeq 0.026048$, and
$\tau_L^{(C)}\simeq 0.027118$, 
where the superscript indicates which party carries the open indices.  The differences are small in this example, but not identically zero.

\begin{figure}[ht]
    \centering
    \begin{subfigure}[t]{0.48\textwidth}
        \centering
\includegraphics[width=\textwidth]{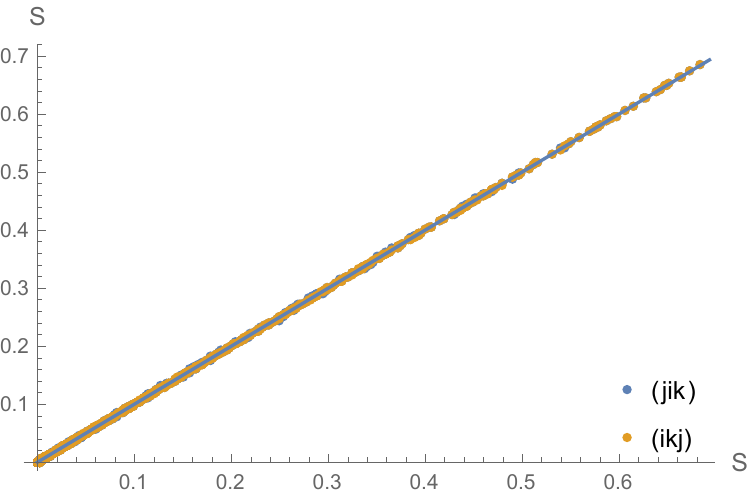}
\caption{}
    \end{subfigure}
    \hfill
    \begin{subfigure}[t]{0.48\textwidth}
        \centering
        \includegraphics[width=\textwidth]{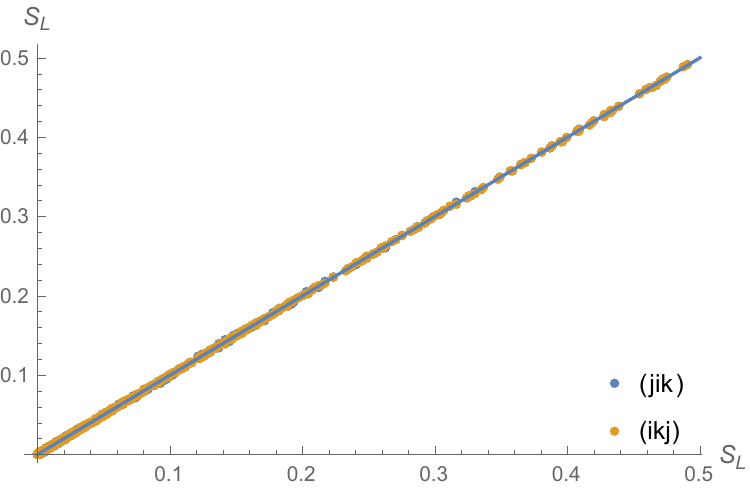}
    \caption{}
    \end{subfigure}
    \vspace{-3mm} 
    \caption{\footnotesize (a) Comparison of the 3-qubit ladder von Neumann signals computed for $c_{ijk}$ (horizontal) and $c_{jik}$ and $c_{ikj}$ (vertical). (b) Comparison of the 3-qubit ladder linear-entropy signals computed for $c_{ijk}$ (horizontal) and $c_{jik}$ and $c_{ikj}$ (vertical).}
    \label{fig:ladder-symmetry}
\end{figure}

\smallskip 
Note that despite not being equal, the values of the signal are quite similar. For three qubits, the ladder signals possess approximate permutation symmetry, as illustrated by Figure~\ref{fig:ladder-symmetry}.

Larger differences are possible in higher local dimensions.  For instance, the real
three-qutrit state
\begin{equation}
 |\eta\rangle=\tfrac12\bigl(|000\rangle+|021\rangle
                          +|201\rangle-|211\rangle\bigr)
 \label{eq:qutrit-permutation-example}
\end{equation}
has $\tau_L^{(A)}\simeq 0.108376$,
$\tau_L^{(B)}\simeq 0.209205$, and
$\tau_L^{(C)}\simeq 0.108376$.  Thus there is no general near-symmetry statement 
independent of the family of states.

\smallskip
For the semisimple three-qutrit family
$|\psi_S\rangle=a|v_1\rangle+b|v_2\rangle+c|v_3\rangle$
of Eq.~\eqref{semisimpleState}, a stronger conclusion holds.
Each of the basis tensors $|v_1\rangle,|v_2\rangle,|v_3\rangle$
is individually fixed by the cyclic permutation
$A\mapsto B\mapsto C\mapsto A$.  Hence
\begin{equation}
 \tau_L^{(A)}(\psi_S)=\tau_L^{(B)}(\psi_S)
 =\tau_L^{(C)}(\psi_S),
 \label{eq:semisimple-permutation-symmetry}
\end{equation}
with analogous identities for $S_L$ and all R\'enyi ladder signals. Combined with
Eq.~\eqref{eq:ladder-BC-transpose}, this gives full permutation invariance of the spectral 
signals \emph{within this family}.  The result holds for complex as well as real parameters
$a,b,c$; it is an exact consequence of the semisimple normal form, not a numerical approximation 
and not a generic property of all tripartite states.

\smallskip
The reflection symmetry also simplifies permutation averaging.
A manifestly symmetric signal is
\begin{equation}
 \tau_L^{\mathrm{sym}}(\psi)
 =\tfrac13\Big(\tau_L^{(A)}(\psi)+\tau_L^{(B)}(\psi)
                 +\tau_L^{(C)}(\psi)\Big),
 \qquad
 S_L^{\mathrm{sym}}(\psi)
 =\tfrac13\Big(S_L^{(A)}(\psi)+S_L^{(B)}(\psi)
                 +S_L^{(C)}(\psi)\Big).
 \label{eq:sym-ladder}
\end{equation}
This agrees with averaging over all six permutations, since the
two orderings with the same open-index party have identical singular
spectra.  The unsymmetrized and symmetrized signals are distinct for
generic states, and should be identified accordingly in numerical
comparisons.\footnote{Genuine multipartite entanglement need not possess permutation symmetry, as also demonstrated in Ref.~\cite{Gadde2026}.}

%%%%%%%%%%%%%%%%%%%%%%%%%%%%%%%%%
\subsubsection{Separability and vanishing properties}
\label{subsubsec:separability}
%%%%%%%%%%%%%%%%%%%%%%%%%%%%%%%%%
As mentioned earlier, $L_6$ operator is constructed in such a way that the corresponding ladder breaks into separable pieces whenever the state tensor is biseparable. The rank of $L_6(\psi)$ provides a direct link to biseparability. Proposition~\ref{prop:ladder-biseparable} gives a formal proof that this operator has rank one for every normalized biseparable pure state, that is, for a state separable across at least one of the bipartitions $A|BC$, $B|AC$, or $C|AB$. The rank-one property of $L_6(\psi)$ in Eq.~\eqref{l6} then implies
\begin{equation}\tau_L(\psi)=S_L(\psi)=R_{L,\alpha}(\psi)=0\qquad(\alpha>0,\ \alpha\neq 1).
\end{equation}
Thus, all three signals and their symmetrized counterparts vanish on every biseparable pure state.

\smallskip
Note that the converse to Proposition~\ref{prop:ladder-biseparable} is not established: a zero ladder signal is not asserted to imply biseparability. Moreover, the proposition concerns ordinary biseparable \emph{pure states}.

\smallskip 
Proposition \ref{prop:ladder-layerwise} establishes this for the more general class of layerwise-separable states involving local tensor factorizations into independent entangled layers, 
as considered in the literature on genuine multipartite entanglement signals. 
 Note that the vanishing on layerwise-separable configurations of the form (\ref{eq:layerwise-example}) can also be deduced diagrammatically. $L_6$ for the latter example, cf. Figure~\ref{l6_fig}, has the structure
\be
\begin{tikzpicture}[
    vertex/.style={
        circle,
        draw=black!25,
        dashed,
        line width=1pt,
        fill=white,
        minimum size=0.75cm,
        font=\large\itshape
    },
    edge/.style={line width=1.5pt},
    label/.style={
        fill=white,
        inner sep=1pt,
        font=\small\itshape
    }
]

\newcommand{\x}{0.1}
\coordinate (v1) at (0,0);
\coordinate (v11) at (0,0);
\coordinate (v12) at (0,0-2*\x);
\coordinate (v2) at (2,0);
\coordinate (v21) at (2,0);
\coordinate (v22) at (2,0-2*\x);
\coordinate (v3) at (4,0);
\coordinate (v31) at (4-2*\x,0);
\coordinate (v32) at (4+2*\x,0);
\coordinate (v4) at (0,-2.);
\coordinate (v41) at (0,-2);
\coordinate (v42) at (0,-2+2*\x);
\coordinate (v5) at (2,-2.);
\coordinate (v51) at (2,-2);
\coordinate (v52) at (2,-2+2*\x);
\coordinate (v6) at (4,-2.);
\coordinate (v61) at (4-2*\x,-2);
\coordinate (v62) at (4+2*\x,-2);

\node[vertex] at (v1) {$ $};
\node[vertex] at (v2) {$ $};
\node[vertex] at (v3) {$ $};
\node[vertex] at (v4) {$ $};
\node[vertex] at (v5) {$ $};
\node[vertex] at (v6) {$ $};

\draw[edge,colorA] (-1.2,0) -- (v1);
\draw[edge,colorB] (v11) -- (v22);
\draw[edge,colorB] (v12) -- (v21);
\draw[edge,colorC] (v2) -- (v31);
\draw[edge,colorA] (v32) -- (5.2,0);

\draw[edge,colorA] (-1.2,-2.0) -- (v4);
\draw[edge,colorB] (v41) -- (v52);
\draw[edge,colorB] (v42) -- (v51);
\draw[edge,colorC] (v5) -- (v61);
\draw[edge,colorA] (v62) -- (5.2,-2.);

\draw[edge,colorC] (v12) -- (v42);
\draw[edge,colorA] (v22) -- (v52);
\draw[edge,colorB] (v31) -- (v61);
\draw[edge,colorB] (v32) -- (v62);

\begin{scope}[shift={(0.35,0.6)}]
    \draw[edge,colorA] (0,0) -- (0.35,0);
    \node[right] at (0.4,0) {A};

    \draw[edge,colorB] (1.3,0.05) -- (1.65,0.05);
    \draw[edge,colorB] (1.3,-0.05) -- (1.65,-0.05);
    \node[right] at (1.7,0) {B};

    \draw[edge,colorC] (2.6,0) -- (2.95,0);
    \node[right] at (3.0,0) {C};
\end{scope}

\end{tikzpicture}
\ee
which corresponds to a rank-one case.

\smallskip 
In Proposition \ref{prop:ladder-layerwise}, we show 
that for every normalized layerwise-separable pure state in the sense of
Eq.~\eqref{eq:layerwise-factorization}, the complex ladder
$L_6(\psi)$ of Eq.~\eqref{l6} is nonzero and has rank one.
In particular, this holds for every pure state separable across
$A|BC$, $B|AC$, or $C|AB$.  This implies 
\begin{equation}
 \tau_L(\psi)=S_L(\psi)=R_{L,\alpha}(\psi)=0
 \qquad(\alpha>0,\ \alpha\neq1).
 \label{eq:ladder-biseparable-vanishing}
\end{equation}
as well as the vanishing of the corresponding symmetrized signals.

\smallskip
More generally, whenever the ladder operators are nonzero, Eq.~\eqref{eq:ladder-tensor-multiplicativity} from appendix~\ref{MPLS} implies
\begin{equation}
 \rho_L(\phi\otimes\chi)
=P\bigl(\rho_L(\phi)\otimes\rho_L(\chi)\bigr)P^{\mathsf T},
 \label{eq:ladder-rho-multiplicativity}
\end{equation}
with some appropriate subspace permutation matrix $P$. Consequently, the von Neumann and R\'enyi ladder signals are
additive under independent layers, while the linear-entropy signal
obeys
\begin{equation}
 S_L(\phi\otimes\chi)=S_L(\phi)+S_L(\chi) -S_L(\phi)S_L(\chi).
 \label{eq:ladder-linear-composition}
\end{equation}
By Proposition~\ref{prop:ladder-layerwise}, a nonzero ladder
signal rules out layerwise separability of a pure state.

For pure three-qubit states, the converse is also true: Proposition~\ref{prop:ladder-qubit-faithful} proves that the
six-tensor ladder has rank one if and only if the state is biseparable. Thus $\tau_L>0$, $S_L>0$, and all ladder
R\'enyi signals are faithful detectors of genuine tripartite entanglement on pure three-qubit states. This does not extend
automatically to higher local dimensions.

\subsubsection{Monotonicity under local operations}
\label{sec:monotonicity}

Local-unitary invariance and vanishing on biseparable pure states do not guarantee monotonicity under local operations.  In fact, the
unsymmetrized ladder von Neumann signal need not be non-increasing \emph{on average} under a selective local measurement.  The
following concrete numerical counterexample illustrates this limitation.

\smallskip
\paragraph{Example: increase under a local two-outcome measurement.}
Consider the normalized three-qubit state
\begin{equation}
 |\chi\rangle=\tfrac{1}{\sqrt6} 
 \big( 2 |010\rangle + |100\rangle - |101 \rangle \big)\,,
 \label{eq:ladder-locc-state}
\end{equation}
and apply the two-outcome measurement on subsystem $C$ with Kraus operators
\begin{equation}
 M_0=\begin{pmatrix}\tfrac12&0\\0&\tfrac{\sqrt3}{2}\end{pmatrix},
 \qquad
 M_1=\begin{pmatrix}\tfrac{\sqrt3}{2}&0\\0&\tfrac12\end{pmatrix}.
 \label{eq:ladder-locc-kraus}
\end{equation}
They satisfy $M_0^\dagger M_0+M_1^\dagger M_1=I$. 
Writing
\begin{equation}
 p_r=\big\langle\chi|I_{AB}\otimes M_r^\dagger M_r|\chi\big\rangle,
 \qquad
 |\chi_r\rangle=\frac{1}{\sqrt{p_r}} \big(I_{AB}\otimes M_r)|\chi\rangle,
 \label{eq:ladder-locc-outcomes}
\end{equation}
one finds $p_0=1/3$ and $p_1=2/3$.  Direct evaluation of the six-tensor construction gives, to the indicated numerical precision,
\begin{equation}
\begin{tabular}{ll}
 $\tau_L(\chi) \simeq 0.043687$,  & $ \tau_L(\chi_0)\simeq 0.577922$,
 \\
$ \tau_L(\chi_1) \simeq 0.002149$, &
 $p_0\tau_L(\chi_0)+p_1\tau_L(\chi_1)\simeq 0.194073
 >\tau_L(\chi)$\,.
\end{tabular}
 \label{eq:ladder-locc-failure}
\end{equation} 
Thus the ladder entropy is not a selective-LOCC entanglement monotone in the usual sense.  This does not diminish its use as an
LU-invariant structural diagnostic, but it prevents identifying it with an entanglement monotone without additional restrictions or a
modified construction.  Monotonicity of other ladder functionals, including appropriately symmetrized variants, is a separate question.

\smallskip 
\paragraph{Relation to colored-graph invariants and deterministic local operations.}
Related multipartite entanglement signals have recently been constructed using colored-graph
trace-invariants and entanglement spreads in \cite{CarrozzaChevrierLionni2026,CarrozzaChevrierLionniSpreads2026}.
The particular open-graph construction of those works differs from the six-tensor ladder considered here, although both constructions admit normalized spectral quantifiers with useful separability properties.

Our ladder signals are nonincreasing under deterministic pure-state local operations in the sense of these references. 
Indeed, such a transformation admits, up to local isometries, a factorization $\psi\simeq_{\mathrm{LU}}\phi\otimes\eta$.
Local-unitary invariance, tensor-product multiplicativity, and nonnegativity give
\[
  \tau_L(\psi)
  =\tau_L(\phi)+\tau_L(\eta)
  \geq\tau_L(\phi).
\]
Monotonicity on average under selective local measurements for other ladder functionals,
including appropriately symmetrized variants, remains a separate question.

\smallskip
\paragraph{Monotonicity for the topological presentation.} It is also interesting to discuss the monotonicity from the topological perspective. In the TQFT paradigm, entanglement corresponds to the connectivity of spaces associated 
with quantum states.\footnote{We will further elaborate on this relation in Section~\ref{sec:spaceemergence}}. Entanglement between two subsystems can be quantified by the 
strength of the link connecting them. For those familiar with the holographic description of entanglement, the strength of the link is characterized by the minimal cross-section 
area of the space connecting the subsystems \cite{Ryu:2006bv}. LOCC action on the ladder shown in Figure~\ref{l6_fig} will in general weaken the links corresponding to the 
respective subsystems. Since entanglement is expected to be defined by the weakest link, the design of the ladder is such that the ladder signals are, naively, nonincreasing 
under LOCC. This intuition appears to be in tension with the example discussed above. Note that, by its discrete nature, topology can only encode countably many quantum 
states, while many quantum states lack topological presentation. We therefore conjecture that the ladder signals are monotonous for those states and local operators 
that have a topological presentation. Consequently, operators (\ref{eq:ladder-locc-kraus}) do not have such a presentation. 

\smallskip
The properties of the ladder signals discussed above delimit the scope of the construction. The operators $L_6$ and $\rho_L$ produce locally unitary invariant spectral data, 
their entropies vanish on biseparable pure states, and the associated maps can distinguish states not separated by a single conventional invariant. In the next section we study
 these maps for three-qubit and three-qutrit states, and we subsequently apply the ladder construction to states prepared in Chern--Simons topological quantum field theories.

%%%%%%%%%%%%%%%%%%%%%%%%%%%%%%%%%
\section{Entanglement maps for qubits and qutrits}
\label{sec:maps}
%%%%%%%%%%%%%%%%%%%%%%%%%%%%%%%%%%%%%%%%%%%%%%%%%%%%%%%%%%
 
In this section, we use low-dimensional multipartite systems as controlled benchmarks for the entanglement signals introduced in
Section~\ref{sec:vonNeumann}. Our aim is not to provide a complete classification of multipartite entanglement classes but rather to investigate which additional information is revealed when different entanglement quantifiers are considered simultaneously.

\smallskip
The basic strategy is to associate to each quantum state a point in a multi-quantifier space. States that are indistinguishable according to a single quantifier may become distinguishable once an additional independent coordinate is introduced. In this sense, the correlation plots considered below should be understood as maps of multipartite entanglement structure as opposed to a complete parametrization of SLOCC orbits.

\smallskip
We begin with pure three-qubit states in
Section~\ref{sec:qubits}. This system provides a controlled setting in which to test the ladder signal construction, since the canonical GHZ and W states represent qualitatively distinct forms of genuine tripartite entanglement. We first compare the ladder von Neumann signal with the three-tangle, which provides a standard reference quantifier for three-qubit systems. We then compare two quantities constructed entirely from the ladder operator, namely the von Neumann and linear-entropy signals, in order to determine how much structure is already encoded in the spectrum of the ladder itself.

\smallskip
In Section~\ref{sec:qutrits}, we extend the same multi-quantifier analysis to three-qutrit states. The larger local Hilbert space provides a more stringent test of the ladder construction and allows us to compare it with the three-qutrit hyperdeterminant.

%%%%%%%%%%%%%%%%%%%%%%%%%%%%%%%%%%%%%%%%%
\subsection{Three-qubit systems}
%{Qubits}
\label{sec:qubits}
%%%%%%%%%%%%%%%%%%%%%%%%%%%%%%%%%%%%%%%%%

\smallskip
We first consider normalized pure three-qubit states,
\begin{equation}
    |\psi\rangle
    =
    \sum_{i,j,k=0}^{1}
    c_{ijk}\,|ijk\rangle,
    \qquad
    \sum_{i,j,k=0}^{1}|c_{ijk}|^2=1.
\end{equation}

\smallskip
For the numerical analysis presented below, we consider random states with real coefficients. Three-qubit systems provide a natural first test 
of the ladder construction because they contain two qualitatively distinct types of genuine tripartite entanglement, represented by the canonical 
GHZ and W states \cite{Dur},

\begin{equation}
    |{\rm GHZ}\rangle
    =
    \tfrac{1}{\sqrt{2}}
    \left(
        |000\rangle + |111\rangle
    \right),
    \qquad
    |W\rangle
    =
    \tfrac{1}{\sqrt{3}}
    \left(
        |001\rangle + |010\rangle + |100\rangle
    \right)
\end{equation}

\smallskip
A standard quantifier for three-qubit entanglement is the three-tangle $\tau_3$. It distinguishes GHZ-type entanglement from W-type entanglement, with the conventional normalization, $\tau_3(|GHZ\rangle)=1$, whereas $\tau_3(|W\rangle)=0$. Consequently, the three-tangle does not distinguish W state and all the states from the same SLOCC class from general biseparable states.

\begin{figure}[ht]
    \centering
    \includegraphics[width=0.6\linewidth]{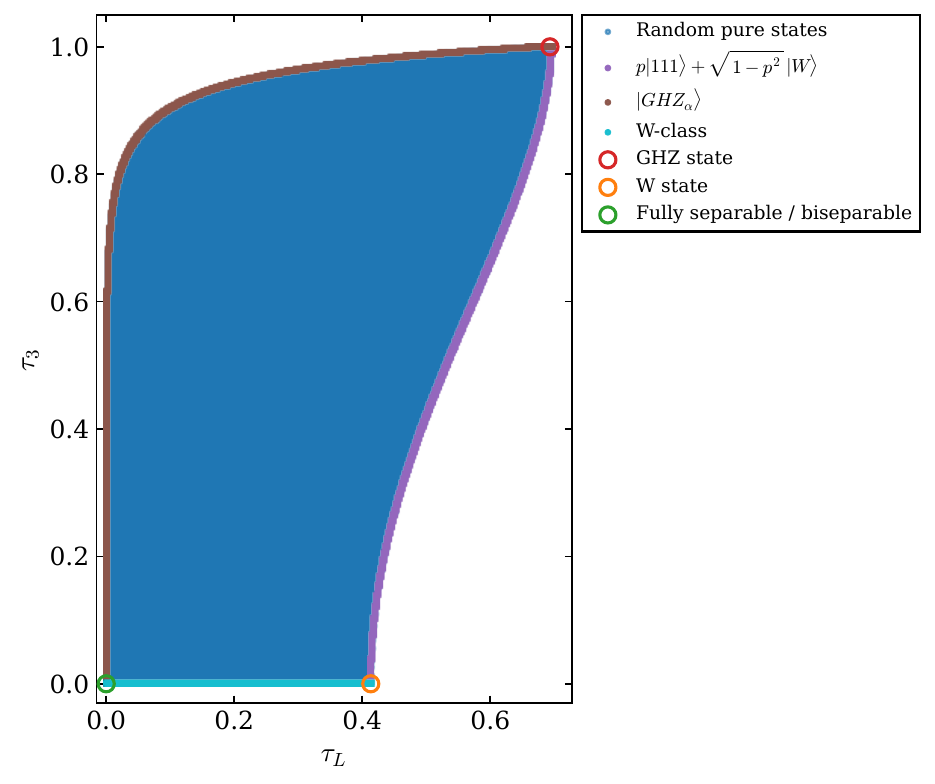}
      \vspace{-4mm} 
    \caption{
   \footnotesize  Correlation between the three-tangle $\tau_3$ and the ladder von Neumann signal $\tau_L$ for random pure three-qubit states. Colored points show the boundary families: the W-class boundary at $\tau_3=0$, the one-parameter family $p|111\rangle+\sqrt{1-p^2}\,|W\rangle$, and the generalized GHZ family $|GHZ_\alpha\rangle$. The canonical GHZ and W states are indicated by markers. The origin, $(\tau_L,\tau_3)=(0,0)$, corresponds to a fully separable reference state, which also belongs to the biseparable set.
    }
    \label{fig:tau_tau3_cusps}
\end{figure}

\smallskip
These properties make the three-tangle a useful reference quantifier for testing whether the ladder signal provides any complementary information. Figure~\ref{fig:tau_tau3_cusps} shows the correlation between the three-tangle and the ladder von Neumann signal $\tau_{L}$ for random three-qubit states.

\smallskip
The comparison shows that the ladder signal does not quite reproduce the information contained in the three-tangle. In particular, states lying on the locus $\tau_3=0$ need not have the same value of $\tau_{L}$. The canonical W state, despite having vanishing three-tangle, is assigned a nonzero ladder signal.  Moreover, we observe, based on the numerical evidence, that the W state maximizes the value of the ladder signal among states of the same SLOCC class. Finally, biseparable states yield a vanishing ladder signal.

\smallskip
The ladder signal therefore provides an additional coordinate with which to resolve part of the degeneracy of the three-tangle. More generally, 
two states satisfying
\begin{equation}
    \tau_3(\psi_1)=\tau_3(\psi_2)
\end{equation}
may nevertheless satisfy
\begin{equation}
    \tau_{L}(\psi_1)
    \neq
    \tau_{L}(\psi_2).
\end{equation}

\smallskip
Thus, the pair
\begin{equation}
    (
    \tau_3,
    \tau_{L}
    )
\end{equation}
contains more information about the multipartite structure of the state than the three-tangle alone.

\smallskip
The classification of the two genuinely tripartite-entangled three-qubit SLOCC classes and the biseparable locus is exact, rather than merely numerical. Combining the faithfulness theorem for the six-tensor ladder (Proposition~\ref{prop:ladder-qubit-faithful}) with the standard
three-tangle criterion gives Table~\ref{tab:qubit-coarse-classes}.

\begin{table}[htbp]
\centering
\begingroup
\vspace{2pt}
\begin{tabular}{@{}ll@{}}
\hline
\rowcolor{lightgray} \textbf{Conditions} & \textbf{Entanglement class}\\
\hline
$\tau_3>0$ & GHZ class\\
\rowcolor{lightgray} $\tau_3=0,\quad \tau_L>0$ & W class\\
$\tau_L=0$ & Biseparable pure states\\
\hline
\end{tabular}
\vspace{-2mm} 
\caption{\footnotesize Exact coarse classification of normalized pure three-qubit states by the three-tangle $\tau_3$ and the ladder von Neumann signal $\tau_L$.
The biseparable locus includes fully separable states.}
\label{tab:qubit-coarse-classes}
\endgroup
\end{table}

\smallskip
The pair $(\tau_3,\tau_L)$ does not separate the three biseparable SLOCC orbits from the fully separable orbit. 

\begin{figure}[ht]
\centering
\resizebox{0.6\linewidth}{!}{%
\subfloat[\centering]{\begin{tikzpicture}[scale=0.8,
    line cap=round,
    line join=round
]

\def\OuterRadius{4.60}
\def\GreenRadius{3.75}
\def\YellowCircleRadius{2.65}
\def\PetalRadius{2.65}
\def\SepRadius{1.05}

\draw[
    boundaryblue,
    line width=2pt
]
(0,0) circle (\OuterRadius);

\draw[
    circleGreen,
    line width=2pt
]
(0,0) circle (\GreenRadius);

\draw[
    curveYellow,
    line width=2pt
]
(0,0) circle (\YellowCircleRadius);

\draw[
    curveDark,
    line width=2pt,
    samples=300,
    smooth,
    variable=\t,
    domain=0:180
]
plot
(
    {\PetalRadius*sin(3*\t)*cos(\t)},
    {\PetalRadius*sin(3*\t)*sin(\t)}
);

\draw[
    curveYellow,
    line width=2pt,
    samples=300,
    smooth,
    variable=\t,
    domain=0:180
]
plot
(
    {\PetalRadius*sin(3*\t)*cos(\t)},
    {\PetalRadius*sin(3*\t)*sin(\t)}
);

\fill[white]
(0,0) circle (\SepRadius);

\draw[
    sepRed,
    line width=2pt
]
(0,0) circle (\SepRadius);

\node[
    text=boundaryblue,
    font=\bfseries\large
]
at (0,4.05)
{$\ket{GHZ}$};

\node[
    text=circleGreen,
    font=\bfseries\large
]
at (0,3.00)
{$\ket{W}$};

\node[
    text=curveDark,
    font=\bfseries
]
at (0,1.80)
{$\ket{B}$};

\node[
    text=curveDark,
    font=\bfseries\large
]
at (-1.45,0.85)
{$\ket{B_1}$};

\node[
    text=curveDark,
    font=\bfseries\large
]
at (1.45,0.85)
{$\ket{B_2}$};

\node[
    text=curveDark,
    font=\bfseries\large
]
at (0,-1.65)
{$\ket{B_3}$};

\node[
    font=\rmfamily\fontsize{15}{28}\selectfont
]
at (0,0)
{$\Ket{{\rm Sep}}$};

\end{tikzpicture}} \label{fig:2.4.1}
  \qquad   \qquad   
\subfloat[\centering]{\begin{tikzpicture}[scale=0.8]

  \node[blue vertex]   (u1) at (-3.2, 3.0) {$\ket{GHZ}$};
  \node[green vertex]  (u2) at ( 3.2, 3.0) {$\ket{W}$};

  \node[yellow vertex] (m1) at (-3.2, 0.0) {$\ket{B_1}$};
  \node[yellow vertex] (m2) at ( 0.0, 0.0) {$\ket{B_2}$};
  \node[yellow vertex] (m3) at ( 3.2, 0.0) {$\ket{B_3}$};

  \node[red vertex]    (v)  at ( 0.0,-3.2) {$\ket{\rm Sep}$};

  \begin{scope}[on background layer]

    \draw[edge]
      (u1.south) -- (m1.north);

    \draw[edge]
      (u1.300)
      to[out=-60,in=120]
      (m2.120);

    \draw[edge]
      (u1.355)
    to[out=-25,in=155,looseness=1.08]
      (m3.135);

    \draw[edge]
      (u2.185)
    to[out=-155,in=25,looseness=1.08]
      (m1.45);
    \draw[edge]
      (u2.240)
      to[out=-120,in=60]
      (m2.60);
    \draw[edge]
      (u2.south) -- (m3.north);
  
    \draw[edge]
      (m1.300)
      to[out=-55,in=145]
      (v.145);
    \draw[edge]
      (m2.270) -- (v.90);
    \draw[edge]
      (m3.240)
      to[out=-125,in=35]
      (v.35);
  \end{scope}
\end{tikzpicture}}
\label{fig:2.4.2}
}
\vspace{-2mm}
\caption[Entanglement classification of pure three-qubit states]{\footnotesize (a) SLOCC orbits of three-qubit entanglement. (b) Hasse diagram of the 
SLOCC classification of three-qubit entanglement. The direction of the arrows indicates noninvertible LOCC transformations between classes that generate the entanglement hierarchy.}
\label{fig:3-qubit}%
\end{figure}
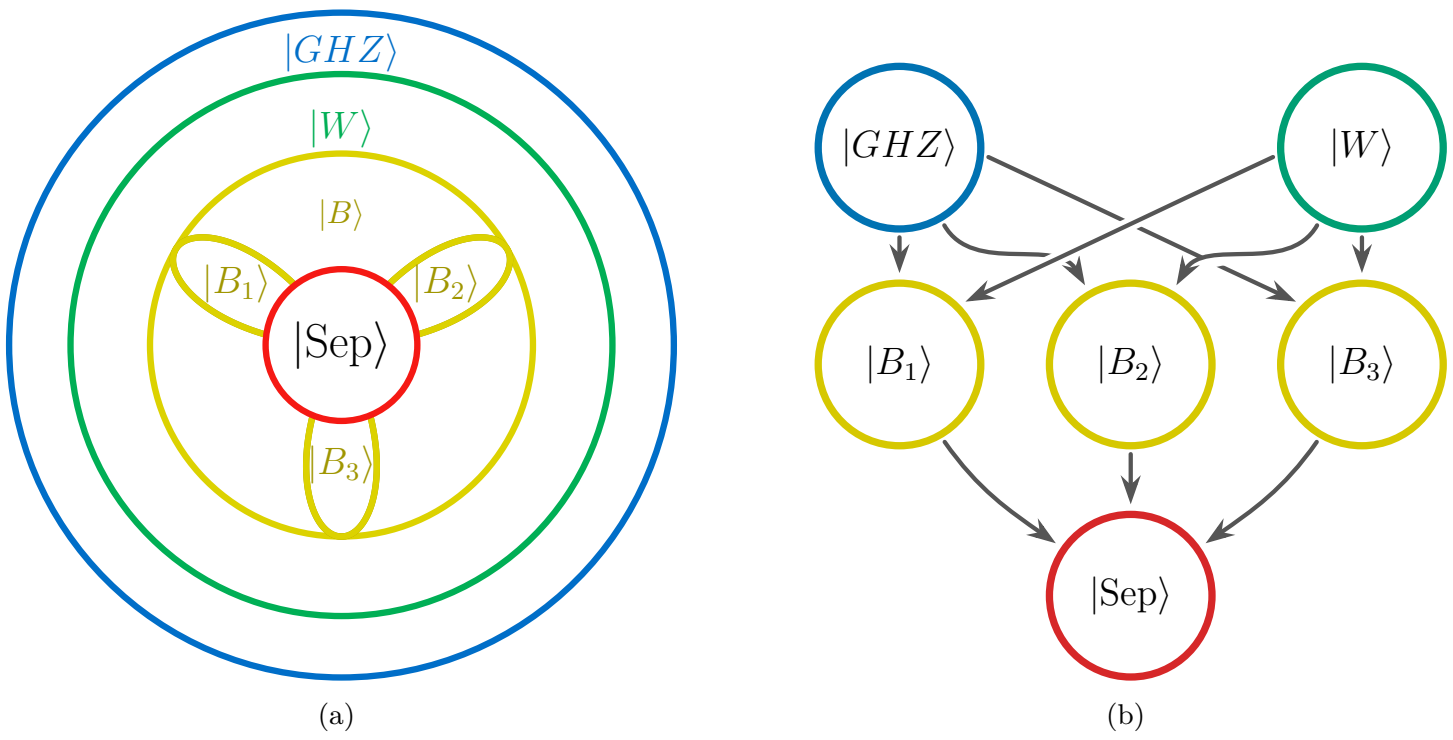

\smallskip
We next ask whether a similar differentiation can be observed without introducing an external multipartite invariant such as the three-tangle. For this purpose, we compare two entropy-like quantities constructed from the same ladder operator: the ladder von Neumann signal $\tau_L$ (\ref{vNmeasure}) and the ladder linear-entropy signal $S_L$ (\ref{impurity}).

\smallskip
Both quantities are functions of the same ladder spectrum, but they weight their eigenvalues differently. Their comparison therefore probes the spectral
information contained in the ladder operator itself.

\begin{figure}[htb]
    \centering
    \includegraphics[width=0.7\linewidth]{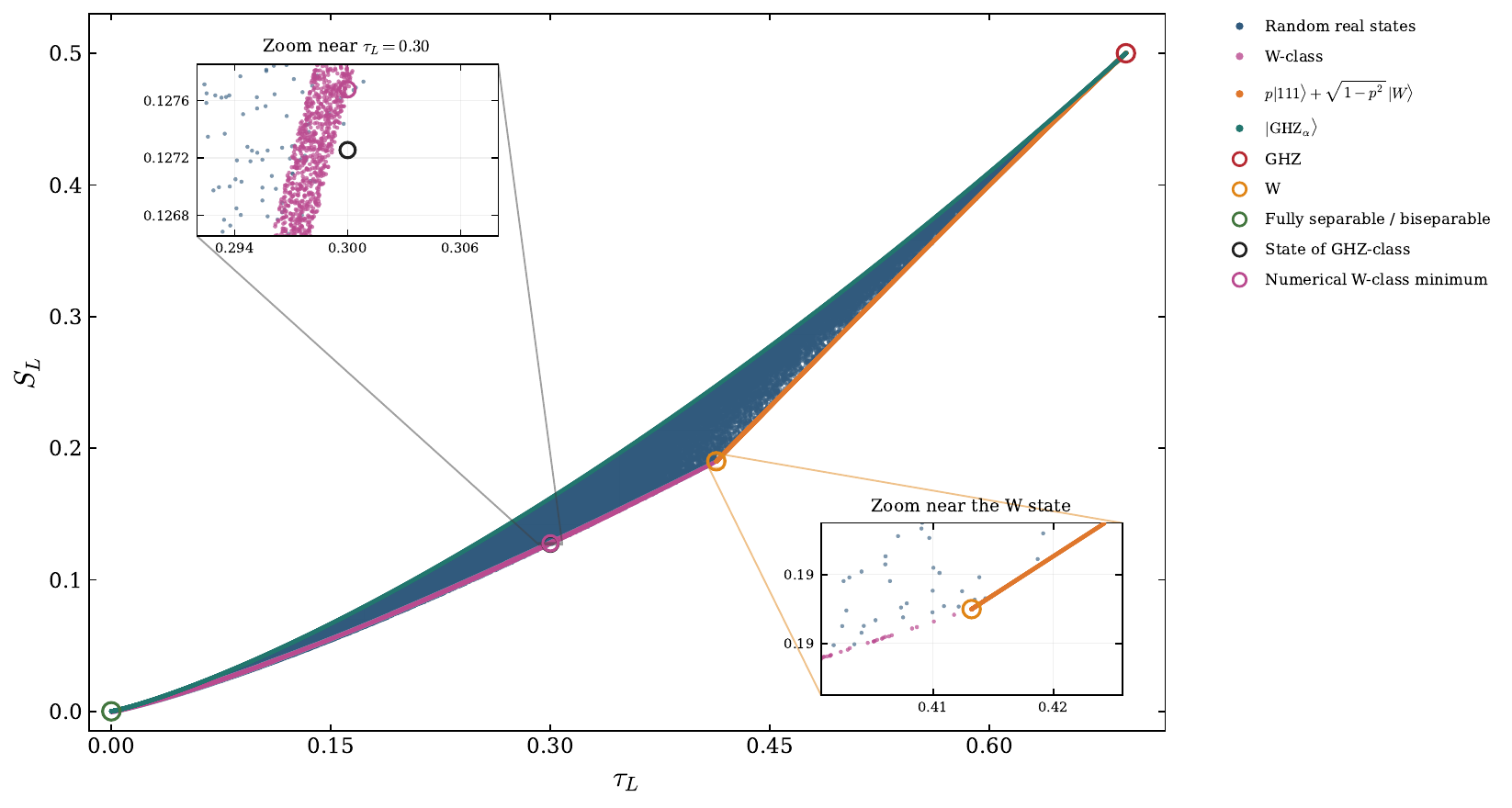}
      \vspace{-4mm} 
    \caption{\footnotesize
 Correlation between the ladder von Neumann signal $\tau_L$ and the ladder linear-entropy signal $S_L$ for random pure three-qubit states with real coefficients. Markers identify the canonical GHZ and W states, as well as the fully separable state at the origin. The generalized GHZ family $|{\rm GHZ}_\alpha\rangle$ numerically traces the upper boundary from the biseparate point to the GHZ cusp, while the one-parameter family $p|111\rangle+\sqrt{1-p^2}\,|W\rangle$, with $0\leq p\leq 1/2$, numerically traces the lower boundary extending from the W cusp to the GHZ cusp. The lower inset shows the position of the W state, numerically consistent with the cusp locus. The upper inset illustrates the two-dimensional structure of the region populated by sampled W-class states. It zooms on the region around $\tau_L=0.30$. A numerical optimization procedure shows that the minimum of $S_L$ for fixed $\tau_L$ is attained on a state with nonzero three-tangle (a GHZ state).}
    \label{fig:linear_tau_correlation_qubits}
\end{figure}

\smallskip
Figure~\ref{fig:linear_tau_correlation_qubits} shows that the two ladder signals are not related by a one-to-one correspondence over the set of
three-qubit states. Generic states populate a two-dimensional correlation region, indicating that the two functions probe different aspects of the
ladder spectrum.

\smallskip
The canonical GHZ and W states, together with any biseparable state, provide a useful reference configurations in this multi-quantifier map. In particular, fully separable states are mapped to vanishing ladder signals, whereas genuinely multipartite entangled configurations appear to occupy nonzero and distinguishable locations in the correlation plane. 

\smallskip
This multi-quantifier map exhibits features similar to the $(\tau_3,\tau_L)$ map. The two-dimensional region is bounded by three curves that pairwise intersect at cusp points. The cusp with vanishing values of both $\tau_L$ and $S_L$ corresponds to biseparable states. Mapping the GHZ and W states shows that they occupy positions at the other two cusps, at least within the numerical precision of the present work. In particular, the GHZ state appears to maximize both ladder signals. The W state does not maximize the signals, but turns out to be a special point of the map.

\smallskip
It is also interesting to understand the boundaries of the mapped regions. Since in both Figure~\ref{fig:tau_tau3_cusps} and Figure~\ref{fig:linear_tau_correlation_qubits} the regions are bounded by three curves, the natural question is whether the boundaries in both are mapping the same states. In Figure~\ref{fig:tau_tau3_cusps}, we know that all W-class states sit at the boundary $\tau_3=0$. Consequently, the two-dimensional region is populated by states from the GHZ class. Numerically, we also observe that the other two boundaries are likely to correspond to states of the following two families: a one-parameter family
\be
\label{qubit_bound1}
p|111\rangle + \sqrt{\frac{1-p^2}{3}}\big(|001\rangle+|010\rangle+|100\rangle\big)\,, \qquad 0\leq p \leq \tfrac12\,, 
\ee
-- this family corresponds to the right boundary in Figure~(\ref{fig:tau_tau3_cusps}) -- and the generalized GHZ family
\be
\label{qubit_bound2}
|{\rm GHZ}_\alpha\rangle = \alpha|000\rangle + \sqrt{1-\alpha^2} |111\rangle\,, \qquad 0\leq \alpha\leq \tfrac{1}{\sqrt{2}}\,,
\ee
corresponding to a single curve bounding the mapped region from the top and from the left. We were not able to find states that would numerically violate the above boundaries. 

For $(\tau_L,S_L)$ map, we find that, within our numerical investigation, families~(\ref{qubit_bound1}) and~(\ref{qubit_bound2}) also map two of the three boundaries in Figure~\ref{fig:linear_tau_correlation_qubits}.\footnote{To numerically assess whether the candidate curves form boundaries, we fixed selected values $t$ of $\tau_L$ and sought the minimum and maximum values of $S_L$ over normalized real pure three-qubit states satisfying $\tau_L=t$. We performed the constrained optimizations using the Sequential Least Squares Programming (SLSQP) algorithm, with multiple randomly chosen initial states.} However, the third boundary does not appear to be a simple image of the one-dimensional family of W-class states from Figure~\ref{fig:tau_tau3_cusps}.\footnote{To generate the W-class sample, we used real nonnegative states of the form (see \cite{Dur}) 
$$
\ket{\psi_W(a,b,c,d)}
=
d\ket{000}+a\ket{001}+b\ket{010}+c\ket{100},
\qquad
a^2+b^2+c^2+d^2=1.
$$
The samples were generated by drawing $(a^2,b^2,c^2,d^2)$ from a uniform distribution over the probability simplex and taking the square roots of the resulting components.} Our numerical analysis indicates that states from the W class occupy a two-dimensional, rather than a one-dimensional region on the map, as shown by an inset in Figure~\ref{fig:linear_tau_correlation_qubits}. Moreover, in this region, the W-class states mix with states of the GHZ class. So, ladder signals alone do not seem to be able to distinguish states from the two classes.

\smallskip
The two comparisons presented in this section therefore illustrate two complementary aspects of the ladder construction. The
$(\tau_3,\tau_{L})$ map shows that the ladder can distinguish states that are degenerate with respect to the three-tangle, while the $(\tau_{L},S_{L})$ map demonstrates that a nontrivial multi-quantifier structure is already present within the ladder construction itself, pointing to the existence of different classes even though not completely separating them.

\smallskip
These observations motivate the extension to three-qutrit systems, where the larger local Hilbert space and the more intricate SLOCC structure provide a stronger test of the discriminatory power of the ladder signals.

%%%%%%%%%%%%%%%%%%%%%%%%%%%%%%%%%%%%%%%%%
\subsection{Three-qutrit systems}
\label{sec:qutrits}
%%%%%%%%%%%%%%%%%%%%%%%%%%%%%%%%%%%%%%%%%

\smallskip
In Section~\ref{sec:qubits}, we compared the ladder von Neumann signal with both the three-tangle and the ladder linear-entropy signal. We now extend this multi-quantifier analysis to three qutrits. First, we compare the ladder von Neumann signal with the three-qutrit hyperdeterminant and, afterwards, compare two entropy-like signals.

\smallskip
For three qutrits, the hyperdeterminant $\Delta_{333}$ is a degree-36 polynomial invariant~\cite{GKZ}. We use it as an algebraic
comparator, but do not identify it with a direct, normalized qutrit analogue of the three-qubit three-tangle. It is straightforward to evaluate $\Delta_{333}$ on the real semisimple family:
\begin{align}
    \ket{\psi_S}
    &=
    a\ket{v_1}+b\ket{v_2}+c\ket{v_3},
    \qquad
    a,b,c\in\mathbb{R},
    \qquad
    a^2+b^2+c^2=1,
    \label{eq:qutrit_semisimple_family}
\end{align}
where basis states $\ket{v_i}$ are as defined in Section~\ref{sec:hyperdet}. On the other hand, the ladder signals can be evaluated for general three-qutrit states. Consequently, purely entropy-like signal sampling allows to map arbitrary three-qutrit states.

\smallskip
A relevant study of the semisimple family of qutrit states was performed by Jaffali, Holweck, and Oeding \cite{Jaffali_2024}. Their study mentions several special semisimple states of qutrits, namely the Dicke state, the Aharonov state $\ket{A}$, and the $\ket{M_{333,I}}$ state. In particular, the Aharonov state has the property of maximization of all three fundamental invariants $I_6$, $I_9$, and $I_{12}$ \cite{GKZ}. The three states have the following expansion in the semisimple basis:
\begin{align}
    \ket{D[3,(1,1,1)]}
    &=
    \tfrac{1}{\sqrt{2}}
    \left(\ket{v_2}+\ket{v_3}\right),
    \label{eq:jaffali_semisimple_states1}
    \\
    \ket{A}
    &=
    \tfrac{1}{\sqrt{2}}
    \left(\ket{v_2}-\ket{v_3}\right),
    \label{eq:jaffali_semisimple_states2}
    \\
    \ket{M_{333,I}}
    &=
    \tfrac{1}{\sqrt{2}}
    \left(\ket{v_1}-\ket{v_2}\right).
    \label{eq:jaffali_semisimple_states3}
\end{align}
All these states have vanishing values of the hyperdeterminant. It turns out that the same is true about the GHZ state of three qutrits:
\be
|{\rm GHZ}_{333}\rangle = \tfrac{1}{\sqrt{3}}\left(\ket{000} + \ket{111} + \ket{222}\right) \equiv \ket{v_1}\,.
\label{eq:ghz333}
\ee
It has zero hyperdeterminant.

\smallskip
Jaffali et al. also discussed real states that maximize the absolute value of the three-qutrit hyperdeterminant. These can be defined as
\begin{align}
    \ket{\psi_{1,2}}
    &=
    rs\ket{v_1}+s\ket{v_2}+s\ket{v_3},
    \quad
    r=1\pm\sqrt{3},
    \quad
    s=\pm\frac{1}{\sqrt{r^2+2}},
    \label{eq:qutrit_hyperdet_max_states}
\end{align}
together with their permutations. For normalized real states in the family considered here, they attain
\begin{align}
    \max |\Delta_{333}|
    &=
    \tfrac{\sqrt{3}}{2^{19}3^{14}}
    \simeq 6.90706\times10^{-13}.
    \label{eq:qutrit_hyperdet_max}
\end{align}

\begin{figure}[htb]
    \centering
    \includegraphics[width=0.74\linewidth]{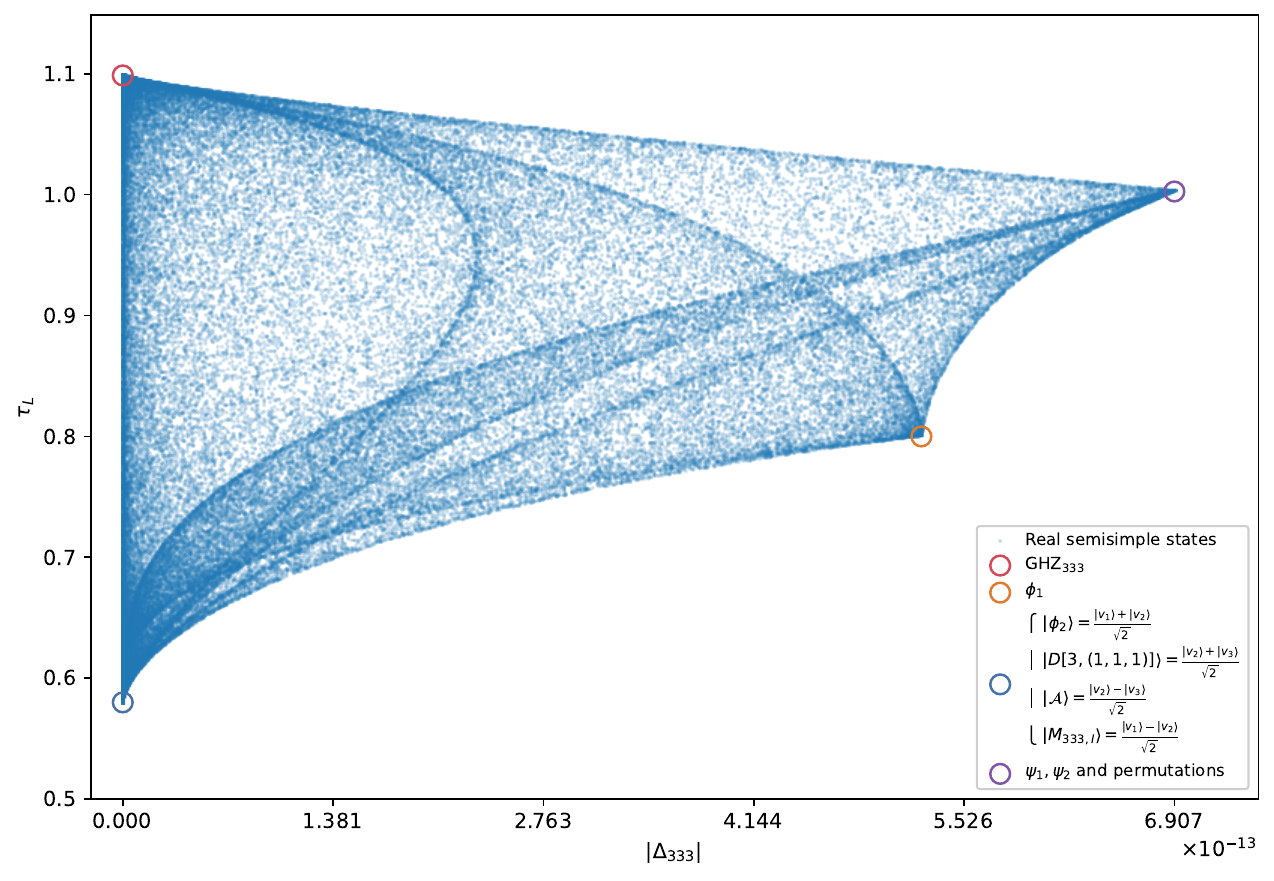}
    \vspace{-3mm}
    \caption{\footnotesize
    Correlation map of the qutrit hyperdeterminant $|\Delta_{333}|$ and the ladder von Neumann signal $\tau_{L}$ for normalized real states in the semisimple family of Eq.~(\ref{eq:qutrit_semisimple_family}). The markers indicate the qutrit GHZ state, the numerically identified cusp points $\ket{\phi_1}$ and $\ket{\phi_2}$, the real hyperdeterminant-maximizing states $\ket{\psi_1}$ and $\ket{\psi_2}$, and selected states discussed in \cite{Jaffali_2024}. Certain states have degenerate values of the quantifiers and appear at the same position on the map.
    }
    \label{fig:qutrit_tau_hyperdet}
\end{figure}

\smallskip
In Figure~\ref{fig:qutrit_tau_hyperdet} we examine the correlation map between $|\Delta_{333}|$ and the ladder von Neumann signal $\tau_{L}$. As in the case of qubits, the map covers a two-dimensional region with a number of singular points. Let us identify those points.

\smallskip
Although the qutrit GHZ state \eqref{eq:ghz333} lies on the zero locus of the hyperdeterminant, its ladder signal is nonzero:
\begin{align}
    \Delta_{333}(\ket{\mathrm{GHZ}_{333}})&=0,
    \quad
    \tau_{L}(\ket{\mathrm{GHZ}_{333}})=\log 3.
    \label{eq:ghz333_signals}
\end{align}
It turns out to be the state that maximizes the von Neumann ladder signal. Its position correspond to a cusp on the correlation map, which we label as ${\rm GHZ}_{333}$. As in the case of the three-tangle, a vanishing hyperdeterminant does not imply a vanishing ladder signal.

\smallskip
Meanwhile, states (\ref{eq:jaffali_semisimple_states1})--(\ref{eq:jaffali_semisimple_states3}) have the same value of $\tau_L$ and appear at the same position in the $(|\Delta_{333}|,\tau_{L})$ map. They minimize the value of $\tau_L$, appearing as the lowest cusp of the two-dimensional map, which we label
\be
\ket{\phi_2}
        = \tfrac{1}{\sqrt{2}}
        \left(\ket{v_1}+\ket{v_2}\right).
\ee
For this state,
\begin{align}
    \Delta_{333}(\ket{\phi_2})&=0,
    \quad
    \tau_{L}(\ket{\phi_2})
    \simeq 0.579881.
    \label{eq:phi2_qutrit_values}
\end{align} 
In other words, all these states are equivalent from the point of view of either quantifier. However, the ladder invariant distinguishes them from the GHZ state.

States~(\ref{eq:qutrit_hyperdet_max_states}) also appear at a cusp. This cusp corresponds to the maximum value of the hyperdeterminant. Their ladder signal is approximately equal to
\begin{align}
    \tau_{L}(\ket{\psi_1})
    &=
    \tau_{L}(\ket{\psi_2})
    \simeq 1.002590
    < \log 3.
    \label{eq:qutrit_psi_tau}
\end{align}
In other words, $|\Delta_{333}|$ and the ladder signal are not maximized on the same states within the sampled family. We also note that the ladder signal can be calculated for semisimple states with complex coefficients. We find that such states populate the same region and, in particular, do not violate the maximum bound of the hyperdeterminant, at least numerically.

\smallskip
The correlation plot in Figure~\ref{fig:qutrit_tau_hyperdet}) has one more cusp, corresponding to a state not discussed in~\cite{Jaffali_2024}. We label this state $\ket{\phi_1}$. Numerically we find the following semisimple decomposition of this state:
\begin{align}
    & \ket{\phi_1}
    \simeq
    0.84402\ket{v_1}
    -0.29312\ket{v_2}
    +0.44910\ket{v_3},
    \label{eq:phi1_qutrit}
    \\
    & \tau_{L}(\ket{\phi_1})
    \simeq 0.79991; \quad |\Delta_{333}(\ket{\phi_1})|\simeq 5.2\times 10^{-13}.
    \label{eq:phi1_qutrit_values}
\end{align}
In particular, $|\Delta_{333}(\ket{\phi_1})|$ is numerically nonzero, so $\ket{\phi_1}$ does not lie on the $\Delta_{333}=0$ locus. It would be interesting to understand whether this state has other special properties.

\begin{figure}[htb]
    \centering
    \includegraphics[width=0.74\linewidth]{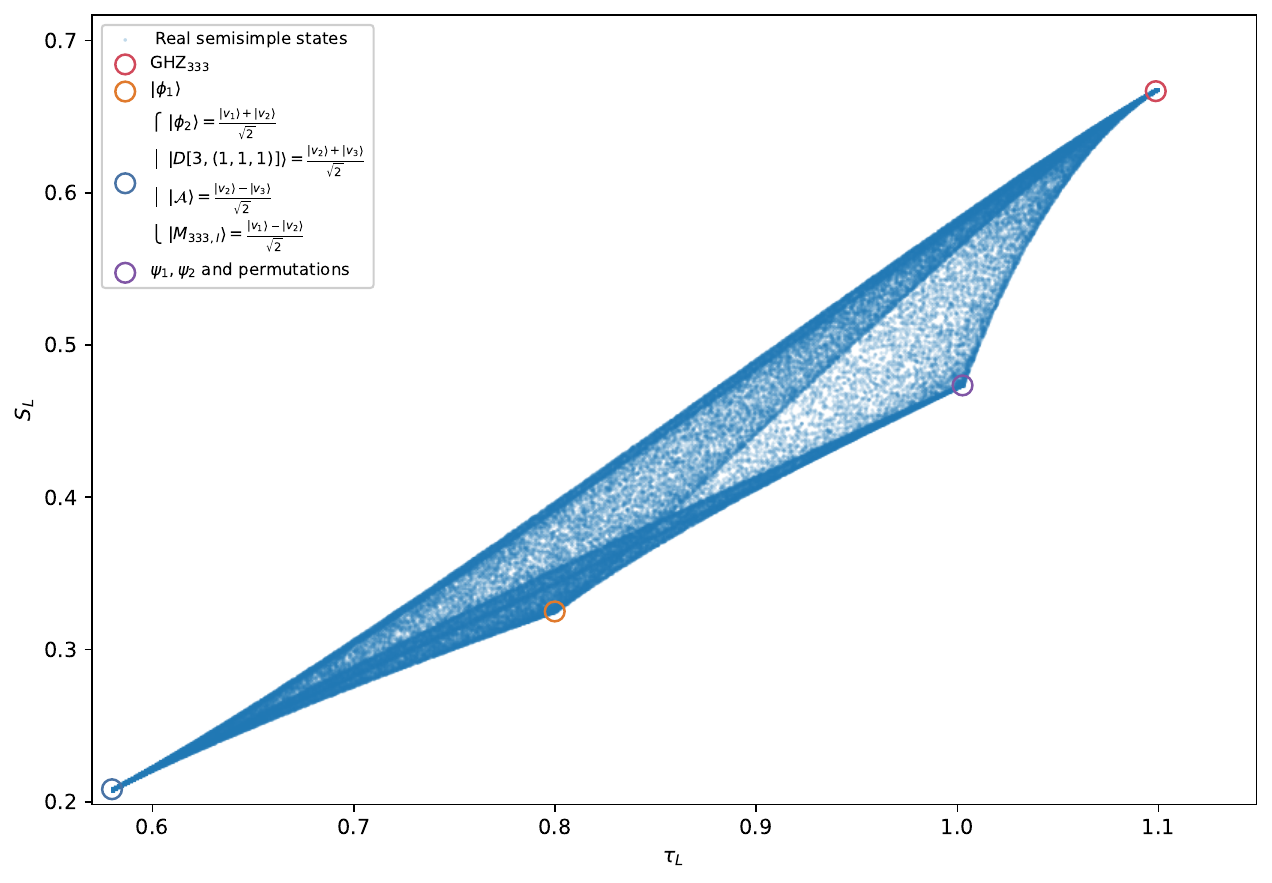}
    \vspace{-5mm}
    \caption{\footnotesize
    Correlation between $\tau_{L}$
    and $S_{L}$ for normalized real
    states in the semisimple family of Eq.~\eqref{eq:qutrit_semisimple_family}. The same distinguished
    states as in Figure~\ref{fig:qutrit_tau_hyperdet} are highlighted.
    }
    \label{fig:qutrit_tau_linear}
\end{figure}

\smallskip
Now we would like to check how much of the information obtained from the correlation map, including the hyperdeterminant, is preserved by a similar map using only the ladder signals. Figure~\ref{fig:qutrit_tau_linear}
shows their joint values for the same sampled semisimple family. This second map tests how much information is retained or added
when the ladder spectrum is accessed by two signals rather than by $\tau_{L}$ alone. As one can see from the figure, the main qualitative features of the map are preserved: it is a two-dimensional region with four cusp points. Moreover, the states that appear at the cusps in 
Figure~\ref{fig:qutrit_tau_hyperdet} also appear at the corresponding cusps in Figure~\ref{fig:qutrit_tau_linear}. Ladder signals are both maximized by the GHZ state and minimized by $|\phi_2\rangle$. Note that the minimal value is not zero, since zero is reserved to biseparable qutrit states.

\smallskip
Let us now demonstrate that $|{\rm GHZ}_{33}\rangle$ and $|\phi_2\rangle$ belong to two distinct SLOCC classes. Consider a normalized positive operator $\rho_L(\psi)$ (\ref{eq:ladder-rho}) acting on the real semisimple family (\ref{eq:qutrit_semisimple_family}). The \emph{unnormalized eigenvalues} of $\Tilde{\rho}_L(\psi)$ take the following forms:
\be
\begin{aligned}
\lambda_1 &=\lambda_2= (q^2)^3,\qquad \qquad \quad
\lambda_3 = (a^2 + b^2 + c^2)^6=1,\;\;\\
\lambda_4&=\lambda_5 =\lambda_6=\lambda_7= D^3, \quad \;
\lambda_8=\lambda_9 = (1 - 3 D-3 pr)^3, \quad
\end{aligned}
\ee
where $p = a+b+c$, \, $q = ab+bc+ca$, \, $r = abc$,~~ $D=q^2 - 3pr$.
Thus, ladder von Neumann signal \eqref{vNmeasure}
\be
\tau_{L}=-\sum_i \frac{\lambda_i}{\Lambda} \ln{\frac{\lambda_i}{\Lambda}}, ~~\text{where}~\Lambda=1+2\lambda_1+4\lambda_4+2\lambda_8,
\ee
and ladder linear-entropy signal \eqref{impurity}
\be S_L(\psi)=1-\frac{\sum_i \lambda^2_i}{\Lambda^2}.\ee

\smallskip
For $|{\rm GHZ}_{33}\rangle$ and $|\phi_2\rangle$, the von Neumann and linear entropies take the values
\begin{eqnarray*}
\Bigl(\tau_{L}\big(\ket{\mathrm{GHZ}_{333}}), S_L(\ket{\mathrm{GHZ}_{333}}\!\big)\Bigr)&=&
\big(\log 3,\tfrac{2}{3}\big),\\
\Bigl(\tau_{L}\big(\ket{\phi_2}\big), S_L\big(\ket{\phi_2}\!\big)\Bigr)
&=& \big(2\ln 3-\tfrac{7}{3}\ln 2,\tfrac{5}{24}\big).
\end{eqnarray*}
Both states have maximally
mixed one-qutrit marginals, $\rho_A=\rho_B=\rho_C=\mathbb{I}_3/3$.
For either state, tracing out two qutrits eliminates the cross
terms in the computational basis expansion and leaves equal
weights on the three levels of the remaining qutrit. Both states
are therefore critical. By the Kempf--Ness theorem, SLOCC
equivalence between critical states implies equivalence under
local unitaries (see Corollary~1 of Ref.~\cite{BurchardtRaissi2020}).
Since $\tau_L$ is invariant under local unitaries and takes
different values on these two states, they belong to distinct
SLOCC classes.

\smallskip
Taken together, the two maps compare the ladder signal with an algebraic SLOCC invariant and compare two different summaries of the
ladder spectrum. They show that the chosen quantifiers can distinguish some states that coincide under a single coordinate and resolve different SLOCC classes,
while also leaving degeneracies in the projected plots. These results characterize the sampled real semisimple family but no
claim of a complete classification of three-qutrit states is made here.

\smallskip
So far we tested the ladder signals on the family of semisimple states. However, the proposed signals are expected to give nontrivial results for many other quantum states, that is, for the nilpotent states, whose hyperdeterminant vanishes. Therefore, we expect the map in Figure~\ref{fig:qutrit_tau_linear} to be extended along the boundary corresponding to zero $|\Delta_{333}|$. 

\begin{figure}[htb]
    \centering
    \IfFileExists{qutrit_real_ladder_map.pdf}{%
        \includegraphics[width=0.74\linewidth]{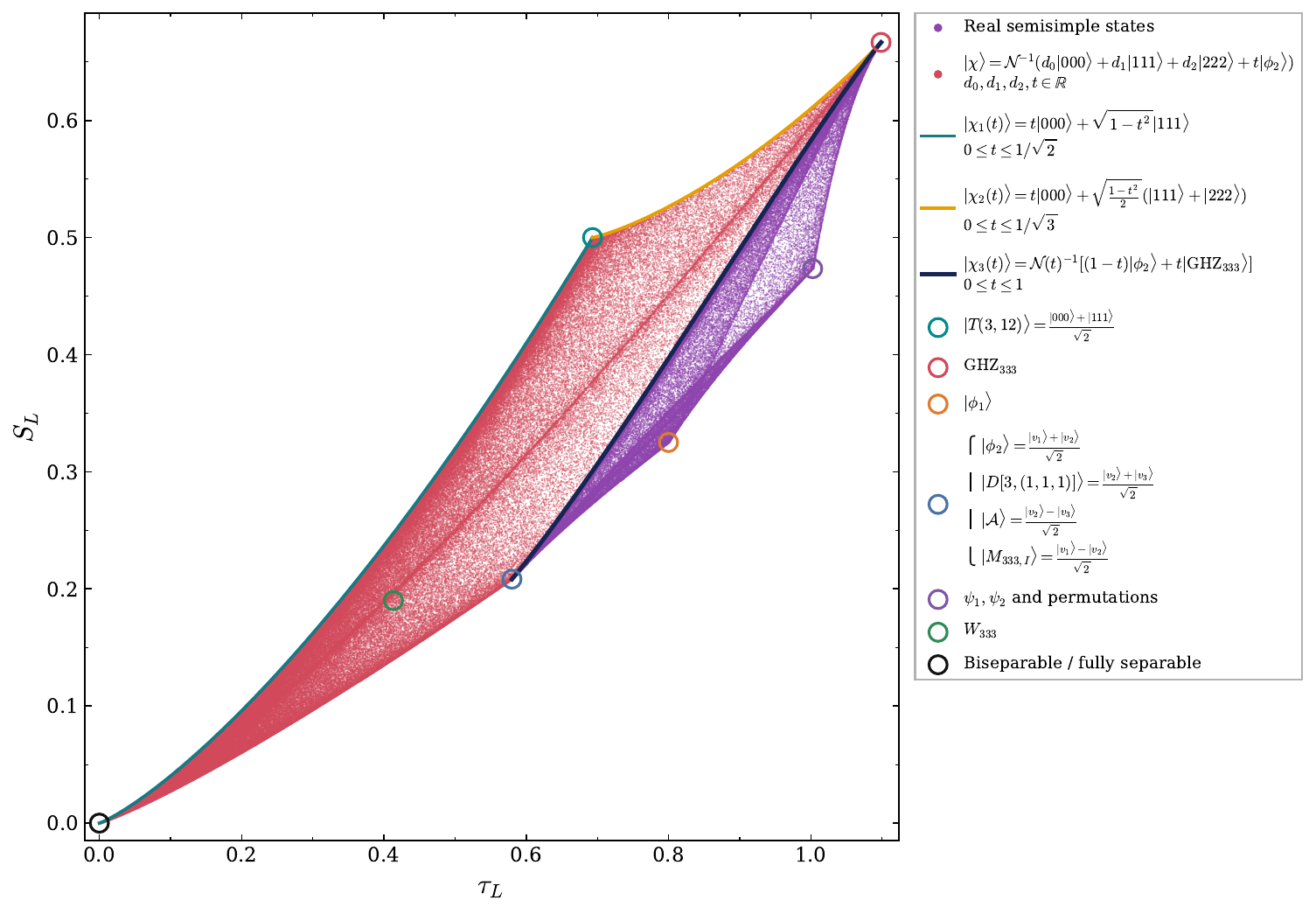}%
    }{%
        \fbox{\parbox[c][0.32\linewidth][c]{0.70\linewidth}{\centering
            Real three-qutrit states in the $(\tau_L,S_L)$ plane}}%
    }
    \vspace{-3mm}
    \caption{\footnotesize
    Joint values of $\tau_L$ and $S_L$ for the real semisimple family
of Eq.~\eqref{eq:qutrit_semisimple_family} (purple points) and
the family of Eq.~\eqref{eq:qutrit_diagonal_phi2_family} (red points).
Solid curves show the one-parameter families
$\ket{\chi_1(t)}
=t\ket{000}+\sqrt{1-t^2}\ket{111}$,
with $0\leq t\leq 1/\sqrt{2}$ (teal);
$\ket{\chi_2(t)}
=t\ket{000}
+\sqrt{(1-t^2)/2}\,(\ket{111}+\ket{222})$,
with $0\leq t\leq 1/\sqrt{3}$ (gold);
and
$\ket{\chi_3(t)}
=\mathcal{N}(t)^{-1}
[(1-t)\ket{\phi_2}+t\ket{\mathrm{GHZ}_{333}}]$,
with $0\leq t\leq 1$ (dark blue), where
$\mathcal{N}(t)
=\sqrt{(1-t)^2+t^2+\sqrt{2}\,t(1-t)}$.
Open circles mark
$\ket{\mathrm{GHZ}_{333}}$ (red),
$\ket{\phi_1}$ (orange),
the coincident group containing
$\ket{\phi_2}$, the Dicke state $\ket{D[3,(1,1,1)]}$,
the Aharonov state $\ket{\mathcal{A}}$, and
$\ket{M_{333,I}}$ (blue);
$\ket{\psi_1}$ and $\ket{\psi_2}$ together with their
permutations (purple);
$\ket{W_{333}}$ (green);
and the representative
$\ket{T(3,12)}
=(\ket{000}+\ket{111})/\sqrt{2}$ (teal).
Representatives of biseparable and fully separable pure states
(black) coincide at $(\tau_L,S_L)=(0,0)$.
    }
    \label{fig:qutrit_real_envelope}
\end{figure}

\smallskip
An arbitrary three-qutrit state is defined by 52 real parameters and a phase. This implies that mapping random states is computationally demanding. Instead, we choose to map the following family with real coefficients
\begin{align}
    \ket{\chi}
    &=
    \frac{1}{\mathcal N}
    \Bigg(\,
        \sum_{j=0}^{2} d_j\ket{jjj}
        + t\ket{\phi_2}
   \! \Bigg),
    \qquad d_0,d_1,d_2,t\in\mathbb R,
    \label{eq:qutrit_diagonal_phi2_family}
\end{align}
where $\mathcal N$ is the norm of the state in parentheses. Setting $t=0$
recovers the real generalized GHZ family of qutrits, while setting $d_0=d_1=d_2=0$ recovers $\ket{\phi_2}$, up to an overall sign. Basing on numerical evidence, we assume without a proof that this hull generated by $|\phi_2\rangle$ and the generalized GHZ state is dense in the class of all nilpotent states. Figure~\ref{fig:qutrit_real_envelope} show the 
$(\tau_L,S_L)$ values for this family jointly with those of the real semisimple states.

\smallskip
The extension of the semisimple region shown by red dots in Figure~\ref{fig:qutrit_real_envelope} adds two additional singular points: one corresponding to biseparable, including fully separable, states and another -- to rank-two density matrices, as in the example of a pair qutrit states in Figure~\ref{fig:Renyi-entropies-1}. In particular, state 
$$\frac{1}{\sqrt{2}}(|000\rangle + |111\rangle)$$
is mapped to the latter cusp point. One can also check that the three-qubit map in Figure~\ref{fig:linear_tau_correlation_qubits} is embedded as a subregion of the map in Figure~\ref{fig:qutrit_real_envelope}, which contains this cusp point, and the separable cusp point. Moreover, the position of the third cusp of the qubit map coincides with the position of the state W$_{333}$ shown in Figure~\ref{fig:qutrit_real_envelope}. As in the case of bipartite systems, the multi-quantifier maps of tripartite system exhibit hierarchical structure.

\smallskip
We have also partially characterized the boundaries of the map. In particular, Figure~\ref{fig:qutrit_real_envelope} shows one-parameter curves for special families labeled $\ket{\chi_1(t)}$ and $\ket{\chi_2(t)}$, which trace the upper envelope of the extended region, connecting the separable point to the rank-two GHZ point and then to $\ket{\mathrm{GHZ}_{333}}$ state. Another family labeled $\ket{\chi_3(t)}$ connects $\ket{\phi_2}$ to $\ket{\mathrm{GHZ}_{333}}$ and traces the left boundary of the real semisimple region. The states generating this boundary are themselves semisimple, since $\ket{\chi_3(t)}$ has the form $a(t)\ket{v_1}+b(t)\ket{v_2}$, with $c=0$.

\smallskip
In general, we find that the multi-quantifier maps of the ladder signals provide a more detailed information about the underlying structure of multipartite entanglement. As stated before, this does not imply a complete classification, but hopefully, a useful step in this direction.

%%%%%%%%%%%%%%%%%%%%%%%%%%%%%%%%%%%%%%%%%
\section{Chern–Simons theory and topological entanglement}
\label{sec:topentanglement}
%%%%%%%%%%%%%%%%%%%%%%%%%%%%%%%%%%%%%%%%%%%%%%

%%%%%%%%%%%%%%%%%%%%%%%%%%%%%%%%%%%%%%%%%%%%%%%%%%%%%%%%%%%%%%
\subsection
{TQFTs and emergence of space from entanglement}
\label{sec:spaceemergence}
%%%%%%%%%%%%%%%%%%%%%%%%%%%%%%%%%%%%%%%%%%%%%%%%%%%%%%%%%%%%%%%%%

\begin{figure}[htb]
    \centering
    \includegraphics[width=0.76\linewidth]{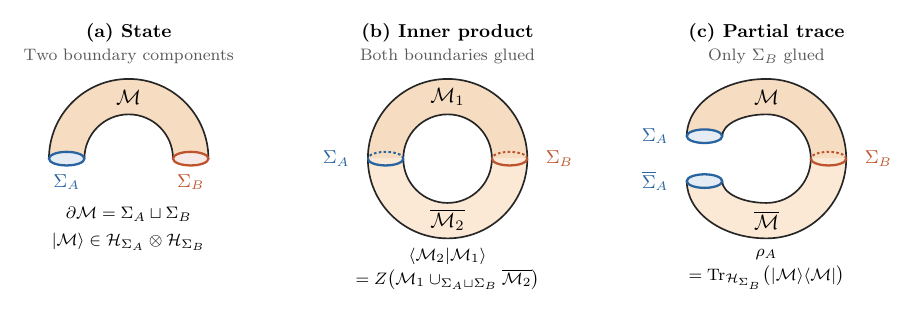}
    \vspace{-5mm} 
    \caption{\footnotesize
    Schematic illustration of TQFT states and operations. Hilbert space factors are represented by the boundaries of curved cylinders, while cylinders themselves are states of operators in the corresponding Hilbert spaces. (a) A state in a tensor product of two Hilbert spaces with two boundary components.
    (b) Gluing two spaces along a common boundary yields the inner product of states.
    (c) Gluing only part of boundary components implements the partial trace.
    }
    \label{fig:tqft-gluing}
\end{figure}

\smallskip
Axiomatic definition of a Topological Quantum Field Theory (TQFT)~\cite{Atiyah:1989vu} in $d$ dimensions associates $d$-dimensional manifolds ${\cal M}_i$, with the 
same $(d-1)$-dimensional boundary $\partial{\cal M}_i=\Sigma$, to states $\psi_i$ in some Hilbert space ${\cal H}_\Sigma$. In other words, for a given $\Sigma$, TQFT 
states are encoded by different topologies that can end on $\Sigma$ (cobordisms). Note that $\Sigma$ can have disconnected components, $\Sigma=\bigsqcup_i\Sigma_i$: 
in this case states with disconnected boundaries belong to the tensor product of Hilbert space factors $\bigotimes_i{\cal H}_{\Sigma_i}$, one for each connected component.
 Inner products or partial traces then correspond to gluing ${\cal M}_i$ along the same set of components $\Sigma_i$. TQFT axioms 
 reproduce the properties of the path integral definition of states in TQFT, in particular,
\be
\label{TQFT}
\psi \ = \ \int D\Phi_\Sigma \ e^{iS_{\rm TQFT}[\Phi;{\cal M}]},
\ee
with the TQFT action defined on ${\cal M}_i$ and the integral evaluated on fields with some boundary conditions on $\Sigma$. Figure~\ref{fig:tqft-gluing} illustrates basic axioms of a TQFT.

\smallskip
One common example of a TQFT is ${\rm SU}(N)_k$ Chern-Simons theory. Gauge invariant observables of this theory -- the expectation values of Wilson loop operators -- are computed 
by path integrals over closed 3-manifolds with inserted Wilson loops. In the axiomatic approach these path integrals are encoded by closed manifolds containing knotted lines (defects). 
By construction, they compute topological invariants of the manifolds~\cite{Witten:1988hf}. For Chern-Simons theories these are Jones (for $N=2$)~\cite{Jones:1987dy} or HOMFLY-PT ($N>2$) 
polynomials~\cite{Freyd:1985dx,Przytycki:2016inv}. 

\smallskip
The precise way how topology encodes properties of quantum states, such as entanglement, is not yet completely understood. It is a subject of active current research (see \cite{Jr:2002xud,balasubramanian2017multi,SaltonSwingleWalter2017,Balasubramanian2018Jones,Chun:2017hja,DSDRZJ2017,Melnikov:2018zfn,Dwivedi:2019bzh,Bao:2021gzu,Melnikov:2022qyt,Melnikov:2025tui,Bhattacharyya:2026gwy,Quinta:2026qtk} for an incomplete set of references).
 In the most general form, the correspondence can be understood as one of the manifestations of the paradigm of \emph{space emerging from entanglement}~\cite{VanRaamsdonk:2010pw,Maldacena:2013xja}. 
 For example, for a Hilbert space ${\cal H}_{\Sigma_1}\otimes {\cal H}_{\Sigma_2}$, based on two connected components $\Sigma_1$ and $\Sigma_2$, one can imagine two generic situations: 
 first, when the space $\Mc$ consists of two disconnected pieces $\Mc_1$ and $\Mc_2$, such that $\Sigma_i=\partial\Mc_i$, $i=1,2$; and second, when $\Mc$ is connected, interpolating between
  $\Sigma_1$ and $\Sigma_2$. The first type of $\Mc$ describes a separable state, while the second -- a configuration with bipartite entanglement~\cite{Melnikov:2018zfn}. From the point of view
   of the paradigm, entanglement requires that a space exists that connects the two parties $\Sigma_1$ and $\Sigma_2$. 

\smallskip
The above example gives a very coarse-grained classification of entanglement. The TQFT framework can provide more insight without directly translating topologies to amplitudes via~(\ref{TQFT}). 
The existence of a space between two parties points to the existence of entanglement, while disconnected spaces tell of its absence. Consequently, the amount of entanglement, when it exists, 
should be characterized by the connectedness of the spatial link between the boundaries-parties. Simply-connected spaces should correspond to maximal possible entanglement, while ``holes'', 
or more general topological defects, which make the space not-simply-connected, should describe the situation of non-maximal entanglement. This is indeed the way the entanglement seems 
to work in the known examples, although precise details depend on the specific choice of a TQFT~\cite{Melnikov:2025tui}.

\smallskip
We can illustrate the mentioned points by a specific example of the family of ${\rm SU}(2)$ Chern-Simons theories. Let us assume three-dimensional spaces $\Mc$ whose boundaries are disjoint 2-spheres
 $S^2$. Chern-Simons theories can be extended by introducing Wilson lines, either closed, in the bulk of $\Mc$, or open, ending at the boundaries. For simplicity we will assume that all Wilson 
 lines are in the fundamental representation. In the bipartite case, an example of a state is given by
\be
\label{2qubitstate}
\begin{array}{c}
     \includegraphics[height=0.1\linewidth]{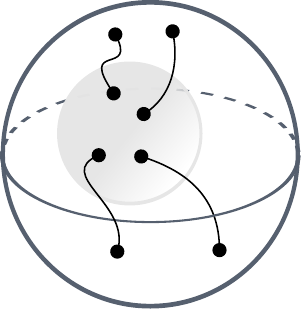} 
\end{array} 
\quad \to \quad
\begin{array}{c}
     \begin{tikzpicture}
     \newcommand{\y}{1.8}
        \draw[draw=white,double=black,line width=1,rounded corners=2] (-0.45,0) -- (-0.45,-0.7) -- (0.45+\y,-0.7) -- (0.45+\y,0);
        \draw[draw=white,double=black,line width=1,rounded corners=2] (-0.15,0) -- (-0.15,-0.6) -- (0.15+\y,-0.6) -- (0.15+\y,0);
        \draw[draw=white,double=black,line width=1,rounded corners=2] (0.15,0) -- (0.15,-0.5) -- (-0.15+\y,-0.5) -- (-0.15+\y,0);
         \draw[draw=white,double=black,line width=1,rounded corners=2] (0.45,0) -- (0.45,-0.4) -- (-0.45+\y,-0.4) -- (-0.45+\y,0);
         \draw[gray,opacity=0.8,line width=2] (-0.75,0) -- (0.75,0);
         \foreach \x in {-0.45,-0.15,...,0.75}
           \fill[black] (\x,0) circle (0.075);
          \draw[gray,opacity=0.8,line width=2] (-0.75+\y,0) -- (0.75+\y,0); 
          \foreach \x in {-0.45,-0.15,...,0.75}
           \fill[black] (\x+\y,0) circle (0.075);
     \end{tikzpicture} 
\end{array}\,.
\ee

\smallskip
The diagram on the left of~(\ref{2qubitstate}) depicts $\Mc$ as the space between two concentric spheres. Each of the four Wilson lines connects a point on one sphere with a point on the other.
 In the right diagram we projected the 3D image onto a plane. This projection is ambiguous, but different choices can be related by a local unitary transformation, that is a local choice of basis.

\smallskip
The state shown in~(\ref{2qubitstate}) should give an example of ``maximal entanglement''. First, space $\Mc$ is ``simply connected'' in the sense that there are no noncontractible closed paths in $\Mc$ if one ignores the Wilson lines. It turns out that this \emph{topological} connectedness is not sufficient to conclude that the entanglement is maximal, or even whether it exists at all. If there were no Wilson lines at all, the Hilbert spaces $\Hc_{\Sigma_1}$ and $\Hc_{\Sigma_2}$ would be one-dimensional, and hence no entanglement would be possible in principle.
 This is an example of a fine detail for a specific TQFT, here Chern-Simons with $S^2$ boundaries~\cite{Witten:1988hf}. On the other hand, the presence of the Wilson lines ending on the 
 2-spheres allows for Hilbert spaces of nontrivial dimension. In particular, four endpoints for the fundamental lines of ${\rm SU}(2)$ yield $\dim \Hc_{S^2}=2$, for values of Chern-Simons level $k\neq 1$.

\smallskip
Note that, for any reasonable diagrammatic technique, state~(\ref{2qubitstate}) should be equivalent to the identity operator acting on either the left of the right ``qubit''. This can be illustrated 
by the following diagram:
\be
\begin{array}{c}
     \begin{tikzpicture}
     \newcommand{\y}{1.8}
     \newcommand{\z}{0.7}
        
        \foreach \x in {0,0.3,...,1.2}
            \draw[draw=white,double=black,line width=1,rounded corners=2] (-0.45+\x,0.2) -- (-0.45+\x,0.2+\z);
        
        \draw[gray,opacity=0.8,line width=2] (-0.75,0.2) -- (0.75,0.2); 
          \foreach \x in {-0.45,-0.15,...,0.75}
           \fill[black] (\x,0.2) circle (0.075);

        \draw[gray,opacity=0.8,line width=2] (-0.75,0.2+\z) -- (0.75,0.2+\z); 
          \foreach \x in {-0.45,-0.15,...,0.75}
           \fill[black] (\x,0.2+\z) circle (0.075);
        \draw[draw=white,double=black,line width=1,rounded corners=2] (-0.45,0) -- (-0.45,-0.7) -- (0.45+\y,-0.7) -- (0.45+\y,0);
        \draw[draw=white,double=black,line width=1,rounded corners=2] (-0.15,0) -- (-0.15,-0.6) -- (0.15+\y,-0.6) -- (0.15+\y,0);
        \draw[draw=white,double=black,line width=1,rounded corners=2] (0.15,0) -- (0.15,-0.5) -- (-0.15+\y,-0.5) -- (-0.15+\y,0);
         \draw[draw=white,double=black,line width=1,rounded corners=2] (0.45,0) -- (0.45,-0.4) -- (-0.45+\y,-0.4) -- (-0.45+\y,0);
         \draw[gray,opacity=0.8,line width=2] (-0.75,0) -- (0.75,0);
         \foreach \x in {-0.45,-0.15,...,0.75}
           \fill[black] (\x,0) circle (0.075);
          \draw[gray,opacity=0.8,line width=2] (-0.75+\y,0) -- (0.75+\y,0); 
          \foreach \x in {-0.45,-0.15,...,0.75}
           \fill[black] (\x+\y,0) circle (0.075);
     \end{tikzpicture} 
\end{array} \qquad \sim \qquad \begin{array}{c}
     \begin{tikzpicture}
     \newcommand{\y}{1.8}
        \draw[draw=white,double=black,line width=1,rounded corners=2] (-0.45,0) -- (-0.45,-0.7) -- (0.45+\y,-0.7) -- (0.45+\y,0);
        \draw[draw=white,double=black,line width=1,rounded corners=2] (-0.15,0) -- (-0.15,-0.6) -- (0.15+\y,-0.6) -- (0.15+\y,0);
        \draw[draw=white,double=black,line width=1,rounded corners=2] (0.15,0) -- (0.15,-0.5) -- (-0.15+\y,-0.5) -- (-0.15+\y,0);
         \draw[draw=white,double=black,line width=1,rounded corners=2] (0.45,0) -- (0.45,-0.4) -- (-0.45+\y,-0.4) -- (-0.45+\y,0);
         \draw[gray,opacity=0.8,line width=2] (-0.75,0) -- (0.75,0);
         \foreach \x in {-0.45,-0.15,...,0.75}
           \fill[black] (\x,0) circle (0.075);
          \draw[gray,opacity=0.8,line width=2] (-0.75+\y,0) -- (0.75+\y,0); 
          \foreach \x in {-0.45,-0.15,...,0.75}
           \fill[black] (\x+\y,0) circle (0.075);
     \end{tikzpicture} 
\end{array}\,.
\ee
Application of the operator on the left corresponds to gluing a new space to one of the boundaries. In this specific case the space representing the operator is the same as the state itself, 
and the result of the gluing produces the same diagram. Consequently, the operator acts as the identity, so the corresponding state is the maximally entangled Bell state $|\Phi_+\rangle$. 
One comes to the same conclusion explicitly computing the coefficients of state~(\ref{2qubitstate}) in an appropriate basis, for example, using a realization of~(\ref{TQFT}) reviewed in~\cite{Melnikov:2025tui}.

\smallskip
One obvious way to obtain states with less entanglement is to break the Wilson line connections between the two boundaries. Consider the following states, for example:
\be
\label{separable}
\begin{array}{c}
     \begin{tikzpicture}
     \newcommand{\y}{1.8}
        \draw[draw=white,double=black,line width=1,rounded corners=2] (-0.45,0) -- (-0.45,-0.7) -- (0.45+\y,-0.7) -- (0.45+\y,0);
        \draw[draw=white,double=black,line width=1,rounded corners=2] (-0.15,0) -- (-0.15,-0.6) -- (0.15+\y,-0.6) -- (0.15+\y,0);
        \draw[draw=white,double=black,line width=1,rounded corners=2] (-0.45+\y,0) -- (-0.45+\y,-0.4) -- (-0.15+\y,-0.4) -- (-0.15+\y,0);
         \draw[draw=white,double=black,line width=1,rounded corners=2] (0.45,0) -- (0.45,-0.4) -- (0.15,-0.4) -- (0.15,0);
         \draw[gray,opacity=0.8,line width=2] (-0.75,0) -- (0.75,0);
         \foreach \x in {-0.45,-0.15,...,0.75}
           \fill[black] (\x,0) circle (0.075);
          \draw[gray,opacity=0.8,line width=2] (-0.75+\y,0) -- (0.75+\y,0); 
          \foreach \x in {-0.45,-0.15,...,0.75}
           \fill[black] (\x+\y,0) circle (0.075);
     \end{tikzpicture} 
\end{array}
\qquad
\text{and}
\qquad
\begin{array}{c}
     \begin{tikzpicture}
     \newcommand{\y}{1.8}
        \draw[draw=white,double=black,line width=1,rounded corners=2] (-0.45,0) -- (-0.45,-0.7) -- (-0.15,-0.7) -- (-0.15,0);
        \draw[draw=white,double=black,line width=1,rounded corners=2] (0.45+\y,0) -- (0.45+\y,-0.7) -- (0.15+\y,-0.7) -- (0.15+\y,0);
        \draw[draw=white,double=black,line width=1,rounded corners=2] (-0.45+\y,0) -- (-0.45+\y,-0.4) -- (-0.15+\y,-0.4) -- (-0.15+\y,0);
         \draw[draw=white,double=black,line width=1,rounded corners=2] (0.45,0) -- (0.45,-0.4) -- (0.15,-0.4) -- (0.15,0);
         
         \draw[gray,opacity=0.8,line width=2] (-0.75,0) -- (0.75,0);
         \foreach \x in {-0.45,-0.15,...,0.75}
           \fill[black] (\x,0) circle (0.075);
          \draw[gray,opacity=0.8,line width=2] (-0.75+\y,0) -- (0.75+\y,0); 
          \foreach \x in {-0.45,-0.15,...,0.75}
           \fill[black] (\x+\y,0) circle (0.075);
     \end{tikzpicture} 
\end{array}
\ee
As in the previous example, in a suitable diagrammatic technique such states should correspond to one-qubit operators, and such operators must be projectors: these projectors obviously
 act by eliminating connections between the parties. In two-dimensional Hilbert spaces there is only one option -- a rank-one projector. It can be shown indeed, that both states above are 
 projectors on the same state, using the techniques described in~\cite{Melnikov:2025tui}.

\smallskip
One may also be interested in states with nonmaximal entanglement and how such states can be encoded by topology. In terms of local operations such states can be constructed using 
nonunitary but invertible operators acting on maximally entangled states, such as~(\ref{2qubitstate}). Let us start with one very natural class of operators, the local braiding:
\be
\label{unitaryop}
\begin{array}{c}
\scalebox{1}{\begin{tikzpicture}[thick]
\draw[gray,opacity=0.8,line width=2] (0,-0.25) -- (0,1.15);
\draw[gray,opacity=0.8,line width=2] (1.2,-0.25) -- (1.2,1.15);
\draw[rounded corners=2] (0,0) -- (1.2,0);
\draw[rounded corners=2] (0,0.6) -- (0.24,0.6) -- (0.32,0.7);
\draw[rounded corners=2] (0.4,0.8) -- (0.48,0.9) -- (1.2,0.9);
\draw[rounded corners=2] (0,0.3) -- (0.72,0.3) -- (0.96,0.6) -- (1.2,0.6);
\draw[rounded corners=2] (0,0.9) -- (0.24,0.9) -- (0.48,0.6) -- (0.72,0.6) -- (0.8,0.5);
\draw[rounded corners=2] (0.88,0.4) -- (0.96,0.3) -- (1.2,0.3);
\fill[black] (0,0.0) circle (0.05cm);
\fill[black] (0,0.3) circle (0.05cm);
\fill[black] (0,0.6) circle (0.05cm);
\fill[black] (0,0.9) circle (0.05cm);
\fill[black] (1.2,0.0) circle (0.05cm);
\fill[black] (1.2,0.3) circle (0.05cm);
\fill[black] (1.2,0.6) circle (0.05cm);
\fill[black] (1.2,0.9) circle (0.05cm);
\end{tikzpicture} }
\end{array}\,.
\ee
Here, local braiding means permutation of the positions of Wilson line endpoints at one of the boundaries, observing the direction of the permutation. As before, the above diagram can be 
thought as of either a bipartite state, or as of an operator, which, when glued to state~(\ref{2qubitstate}), produces this two-partite state. 

\smallskip
It turns out that local braiding operators are unitary. TQFT axioms ensure that complex conjugation inverts the local evolution, as demonstrated by the following:
\be
\label{unitarity}
\left(\begin{array}{c}
\scalebox{1}{\begin{tikzpicture}[thick]
\draw[gray,opacity=0.8,line width=2] (0,-0.25) -- (0,1.15);
\draw[gray,opacity=0.8,line width=2] (1.2,-0.25) -- (1.2,1.15);
\draw[rounded corners=2] (0,0) -- (1.2,0);
\draw[rounded corners=2] (0,0.6) -- (0.24,0.6) -- (0.32,0.7);
\draw[rounded corners=2] (0.4,0.8) -- (0.48,0.9) -- (1.2,0.9);
\draw[rounded corners=2] (0,0.3) -- (0.72,0.3) -- (0.96,0.6) -- (1.2,0.6);
\draw[rounded corners=2] (0,0.9) -- (0.24,0.9) -- (0.48,0.6) -- (0.72,0.6) -- (0.8,0.5);
\draw[rounded corners=2] (0.88,0.4) -- (0.96,0.3) -- (1.2,0.3);
\fill[black] (0,0.0) circle (0.05cm);
\fill[black] (0,0.3) circle (0.05cm);
\fill[black] (0,0.6) circle (0.05cm);
\fill[black] (0,0.9) circle (0.05cm);
\fill[black] (1.2,0.0) circle (0.05cm);
\fill[black] (1.2,0.3) circle (0.05cm);
\fill[black] (1.2,0.6) circle (0.05cm);
\fill[black] (1.2,0.9) circle (0.05cm);
\end{tikzpicture} }
\end{array}\right)^\dagger \ = \ \begin{array}{c}
\scalebox{1}{\begin{tikzpicture}[thick]
\draw[gray,opacity=0.8,line width=2] (0,-0.25) -- (0,1.15);
\draw[gray,opacity=0.8,line width=2] (-1.2,-0.25) -- (-1.2,1.15);
\draw[rounded corners=2] (0,0) -- (-1.2,0);
\draw[rounded corners=2] (0,0.6) -- (-0.24,0.6) -- (-0.32,0.7);
\draw[rounded corners=2] (-0.4,0.8) -- (-0.48,0.9) -- (-1.2,0.9);
\draw[rounded corners=2] (0,0.3) -- (-0.72,0.3) -- (-0.96,0.6) -- (-1.2,0.6);
\draw[rounded corners=2] (0,0.9) -- (-0.24,0.9) -- (-0.48,0.6) -- (-0.72,0.6) -- (-0.8,0.5);
\draw[rounded corners=2] (-0.88,0.4) -- (-0.96,0.3) -- (-1.2,0.3);
\fill[black] (0,0.0) circle (0.05cm);
\fill[black] (0,0.3) circle (0.05cm);
\fill[black] (0,0.6) circle (0.05cm);
\fill[black] (0,0.9) circle (0.05cm);
\fill[black] (-1.2,0.0) circle (0.05cm);
\fill[black] (-1.2,0.3) circle (0.05cm);
\fill[black] (-1.2,0.6) circle (0.05cm);
\fill[black] (-1.2,0.9) circle (0.05cm);
\end{tikzpicture} }
\end{array}\qquad \Longrightarrow \qquad 
\begin{array}{c}
\scalebox{1}{\begin{tikzpicture}[thick]
\draw[gray,opacity=0.3,line width=2] (0,-0.25) -- (0,1.15);
\draw[gray,opacity=0.8,line width=2] (1.2,-0.25) -- (1.2,1.15);
\draw[rounded corners=2] (0,0) -- (1.2,0);
\draw[rounded corners=2] (0,0.6) -- (0.24,0.6) -- (0.32,0.7);
\draw[rounded corners=2] (0.4,0.8) -- (0.48,0.9) -- (1.2,0.9);
\draw[rounded corners=2] (0,0.3) -- (0.72,0.3) -- (0.96,0.6) -- (1.2,0.6);
\draw[rounded corners=2] (0,0.9) -- (0.24,0.9) -- (0.48,0.6) -- (0.72,0.6) -- (0.8,0.5);
\draw[rounded corners=2] (0.88,0.4) -- (0.96,0.3) -- (1.2,0.3);
\fill[black] (0,0.0) circle (0.05cm);
\fill[black] (0,0.3) circle (0.05cm);
\fill[black] (0,0.6) circle (0.05cm);
\fill[black] (0,0.9) circle (0.05cm);
\fill[black] (1.2,0.0) circle (0.05cm);
\fill[black] (1.2,0.3) circle (0.05cm);
\fill[black] (1.2,0.6) circle (0.05cm);
\fill[black] (1.2,0.9) circle (0.05cm);
\draw[gray,opacity=0.8,line width=2] (-1.2,-0.25) -- (-1.2,1.15);
\draw[rounded corners=2] (0,0) -- (-1.2,0);
\draw[rounded corners=2] (0,0.6) -- (-0.24,0.6) -- (-0.32,0.7);
\draw[rounded corners=2] (-0.4,0.8) -- (-0.48,0.9) -- (-1.2,0.9);
\draw[rounded corners=2] (0,0.3) -- (-0.72,0.3) -- (-0.96,0.6) -- (-1.2,0.6);
\draw[rounded corners=2] (0,0.9) -- (-0.24,0.9) -- (-0.48,0.6) -- (-0.72,0.6) -- (-0.8,0.5);
\draw[rounded corners=2] (-0.88,0.4) -- (-0.96,0.3) -- (-1.2,0.3);
\fill[black] (0,0.0) circle (0.05cm);
\fill[black] (0,0.3) circle (0.05cm);
\fill[black] (0,0.6) circle (0.05cm);
\fill[black] (0,0.9) circle (0.05cm);
\fill[black] (-1.2,0.0) circle (0.05cm);
\fill[black] (-1.2,0.3) circle (0.05cm);
\fill[black] (-1.2,0.6) circle (0.05cm);
\fill[black] (-1.2,0.9) circle (0.05cm);
\end{tikzpicture} }
\end{array} \ = \ \begin{array}{c}
\scalebox{1}{\begin{tikzpicture}[thick]
\draw[gray,opacity=0.8,line width=2] (0,-0.25) -- (0,1.15);
\draw[gray,opacity=0.8,line width=2] (1.2,-0.25) -- (1.2,1.15);
\fill[black] (0,0.0) circle (0.05cm);
\fill[black] (0,0.3) circle (0.05cm);
\fill[black] (0,0.6) circle (0.05cm);
\fill[black] (0,0.9) circle (0.05cm);
\draw (0,0) -- (1.2,0);
\draw (0,0.6) -- (1.2,0.6);
\fill[black] (1.2,0.0) circle (0.05cm);
\fill[black] (1.2,0.3) circle (0.05cm);
\fill[black] (1.2,0.6) circle (0.05cm);
\fill[black] (1.2,0.9) circle (0.05cm);
\draw (1.2,0.3) -- (0,0.3);
\draw (1.2,0.9) -- (0,0.9);
\end{tikzpicture} }
\end{array}.
\ee
Therefore, local braiding does not affect entanglement. State~(\ref{unitaryop}) is also maximally entangled.

\smallskip
A nonunitary operation can be obtained by a nonlocal permutation, that is, exchanging endpoints between different boundaries:
\be
\label{chainedstate}
\begin{array}{c}
\scalebox{1}{\begin{tikzpicture}[thick]
\newcommand{\x}{0}
\draw[gray,opacity=0.8,line width=2] (0,-0.25) -- (0,1.15);
\draw[gray,opacity=0.8,line width=2] (1.2,-0.25) -- (1.2,1.15);
\draw (0,0.9) -- (0.5,0.9) arc (90:-30:0.15cm);
\draw (0.0,0.6) -- (0.5,0.6) arc (-90:-60:0.15cm);
\draw (1.2+\x,0.9) -- (0.7+\x,0.9) arc (90:120:0.15cm);
\draw (1.2+\x,0.6) -- (0.7+\x,0.6) arc (-90:-210:0.15cm);
\draw (0,0.3) -- (0.5,0.3) arc (90:-30:0.15cm);
\draw (0.0,0.) -- (0.5,0.) arc (-90:-60:0.15cm);
\draw (1.2+\x,0.3) -- (0.7+\x,0.3) arc (90:120:0.15cm);
\draw (1.2+\x,0.) -- (0.7+\x,0.) arc (-90:-210:0.15cm);
\fill[black] (1.2+\x,0.0) circle (0.05cm);
\fill[black] (1.2+\x,0.3) circle (0.05cm);
\fill[black] (1.2+\x,0.6) circle (0.05cm);
\fill[black] (1.2+\x,0.9) circle (0.05cm);
\fill[black] (0,0.0) circle (0.05cm);
\fill[black] (0,0.3) circle (0.05cm);
\fill[black] (0,0.6) circle (0.05cm);
\fill[black] (0,0.9) circle (0.05cm);
\end{tikzpicture}} 
\end{array}
\ee
It is not unitary in the sense of~(\ref{unitarity}), which can be expressed by
\be
\label{invertop}
\left(\begin{array}{c}
\scalebox{1}{\begin{tikzpicture}[thick]
\newcommand{\x}{0}
\draw[gray,opacity=0.8,line width=2] (0,-0.25) -- (0,1.15);
\draw[gray,opacity=0.8,line width=2] (1.2,-0.25) -- (1.2,1.15);
\draw (0,0.9) -- (0.5,0.9) arc (90:-30:0.15cm);
\draw (0.0,0.6) -- (0.5,0.6) arc (-90:-60:0.15cm);
\draw (1.2+\x,0.9) -- (0.7+\x,0.9) arc (90:120:0.15cm);
\draw (1.2+\x,0.6) -- (0.7+\x,0.6) arc (-90:-210:0.15cm);
\draw (0,0.3) -- (0.5,0.3) arc (90:-30:0.15cm);
\draw (0.0,0.) -- (0.5,0.) arc (-90:-60:0.15cm);
\draw (1.2+\x,0.3) -- (0.7+\x,0.3) arc (90:120:0.15cm);
\draw (1.2+\x,0.) -- (0.7+\x,0.) arc (-90:-210:0.15cm);
\fill[black] (1.2+\x,0.0) circle (0.05cm);
\fill[black] (1.2+\x,0.3) circle (0.05cm);
\fill[black] (1.2+\x,0.6) circle (0.05cm);
\fill[black] (1.2+\x,0.9) circle (0.05cm);
\fill[black] (0,0.0) circle (0.05cm);
\fill[black] (0,0.3) circle (0.05cm);
\fill[black] (0,0.6) circle (0.05cm);
\fill[black] (0,0.9) circle (0.05cm);
\end{tikzpicture}} 
\end{array}\right)^\dagger 
\ = \ 
\begin{array}{c}
\scalebox{1}{\begin{tikzpicture}[thick]
\newcommand{\x}{0}
\draw[gray,opacity=0.8,line width=2] (0,-0.25) -- (0,1.15);
\draw[gray,opacity=0.8,line width=2] (-1.2,-0.25) -- (-1.2,1.15);
\draw (0,0.9) -- (-0.5,0.9) arc (90:210:0.15cm);
\draw (0.0,0.6) -- (-0.5,0.6) arc (-90:-120:0.15cm);
\draw (-1.2-\x,0.9) -- (-0.7-\x,0.9) arc (90:60:0.15cm);
\draw (-1.2-\x,0.6) -- (-0.7-\x,0.6) arc (-90:30:0.15cm);
\draw (0,0.3) -- (-0.5,0.3) arc (90:210:0.15cm);
\draw (0.0,0.) -- (-0.5,0.) arc (-90:-120:0.15cm);
\draw (-1.2-\x,0.3) -- (-0.7-\x,0.3) arc (90:60:0.15cm);
\draw (-1.2-\x,0.) -- (-0.7-\x,0.) arc (-90:30:0.15cm);
\fill[black] (-1.2-\x,0.0) circle (0.05cm);
\fill[black] (-1.2-\x,0.3) circle (0.05cm);
\fill[black] (-1.2-\x,0.6) circle (0.05cm);
\fill[black] (-1.2-\x,0.9) circle (0.05cm);
\fill[black] (0,0.0) circle (0.05cm);
\fill[black] (0,0.3) circle (0.05cm);
\fill[black] (0,0.6) circle (0.05cm);
\fill[black] (0,0.9) circle (0.05cm);
\end{tikzpicture}} 
\end{array}, \qquad \text{so that} \qquad \begin{array}{c}
\scalebox{1}{\begin{tikzpicture}[thick]
\newcommand{\x}{0}
\draw[gray,opacity=0.3,line width=2] (0,-0.25) -- (0,1.15);
\draw[gray,opacity=0.8,line width=2] (1.2,-0.25) -- (1.2,1.15);
\draw (0,0.9) -- (0.5,0.9) arc (90:-30:0.15cm);
\draw (0.0,0.6) -- (0.5,0.6) arc (-90:-60:0.15cm);
\draw (1.2+\x,0.9) -- (0.7+\x,0.9) arc (90:120:0.15cm);
\draw (1.2+\x,0.6) -- (0.7+\x,0.6) arc (-90:-210:0.15cm);
\draw (0,0.3) -- (0.5,0.3) arc (90:-30:0.15cm);
\draw (0.0,0.) -- (0.5,0.) arc (-90:-60:0.15cm);
\draw (1.2+\x,0.3) -- (0.7+\x,0.3) arc (90:120:0.15cm);
\draw (1.2+\x,0.) -- (0.7+\x,0.) arc (-90:-210:0.15cm);
\fill[black] (1.2+\x,0.0) circle (0.05cm);
\fill[black] (1.2+\x,0.3) circle (0.05cm);
\fill[black] (1.2+\x,0.6) circle (0.05cm);
\fill[black] (1.2+\x,0.9) circle (0.05cm);
\fill[black] (0,0.0) circle (0.05cm);
\fill[black] (0,0.3) circle (0.05cm);
\fill[black] (0,0.6) circle (0.05cm);
\fill[black] (0,0.9) circle (0.05cm);
\draw[gray,opacity=0.8,line width=2] (-1.2,-0.25) -- (-1.2,1.15);
\draw (0,0.9) -- (-0.5,0.9) arc (90:210:0.15cm);
\draw (0.0,0.6) -- (-0.5,0.6) arc (-90:-120:0.15cm);
\draw (-1.2-\x,0.9) -- (-0.7-\x,0.9) arc (90:60:0.15cm);
\draw (-1.2-\x,0.6) -- (-0.7-\x,0.6) arc (-90:30:0.15cm);
\draw (0,0.3) -- (-0.5,0.3) arc (90:210:0.15cm);
\draw (0.0,0.) -- (-0.5,0.) arc (-90:-120:0.15cm);
\draw (-1.2-\x,0.3) -- (-0.7-\x,0.3) arc (90:60:0.15cm);
\draw (-1.2-\x,0.) -- (-0.7-\x,0.) arc (-90:30:0.15cm);
\fill[black] (-1.2-\x,0.0) circle (0.05cm);
\fill[black] (-1.2-\x,0.3) circle (0.05cm);
\fill[black] (-1.2-\x,0.6) circle (0.05cm);
\fill[black] (-1.2-\x,0.9) circle (0.05cm);
\fill[black] (0,0.0) circle (0.05cm);
\fill[black] (0,0.3) circle (0.05cm);
\fill[black] (0,0.6) circle (0.05cm);
\fill[black] (0,0.9) circle (0.05cm);
\end{tikzpicture}} 
\end{array}\ \neq \ \begin{array}{c}
\scalebox{1}{\begin{tikzpicture}[thick]
\draw[gray,opacity=0.8,line width=2] (0,-0.25) -- (0,1.15);
\draw[gray,opacity=0.8,line width=2] (1.2,-0.25) -- (1.2,1.15);
\fill[black] (0,0.0) circle (0.05cm);
\fill[black] (0,0.3) circle (0.05cm);
\fill[black] (0,0.6) circle (0.05cm);
\fill[black] (0,0.9) circle (0.05cm);
\draw (0,0) -- (1.2,0);
\draw (0,0.6) -- (1.2,0.6);
\fill[black] (1.2,0.0) circle (0.05cm);
\fill[black] (1.2,0.3) circle (0.05cm);
\fill[black] (1.2,0.6) circle (0.05cm);
\fill[black] (1.2,0.9) circle (0.05cm);
\draw (1.2,0.3) -- (0,0.3);
\draw (1.2,0.9) -- (0,0.9);
\end{tikzpicture} }
\end{array}.
\ee
Remarkably, there is no natural local topological operation, like braiding, that can undo the action of such an operator. At the same time, this operator does not look like a projector, 
because it does not eliminate connections between the parties, as the operators corresponding to~(\ref{separable}) would do. Therefore, such operator must have a nonunitary, 
yet invertible action. The inverse operator apparently does not have a (simple) topological presentation.

\smallskip
It is also interesting to discuss how 3D topological defects affect the entanglement. It was already mentioned that they reduce the space's connectedness and should thus reduce the 
entanglement. From the heuristic arguments that were used above one can also conclude that adding a defect, for example,
\be
\label{holedstate}
\begin{array}{c}
    \begin{tikzpicture}[thick,xscale=cos(70)]
    \draw[double distance=1.4mm,opacity=0.5] (0:1) arc (-90:-270:0.3);
    \draw[rounded corners = 2] (-2,0.15) -- (-1.1,0.15) -- (-1.1,0.35) -- (3.1,0.35) -- (3.1,0.15) -- (4,0.15);
    \draw (-2,0.45) -- (4,0.45);
    \foreach \y in {0,0.1,...,0.2}
           \draw (0,0.15+\y) -- (2,0.15+\y);
    \draw[double distance=1.4mm,opacity=0.7] (0:1) arc (-90:90:0.3);
    \draw[rounded corners = 2] (2,0.15) -- (2.5,0.15) -- (2.5,-0.15) -- (-0.5,-0.15) -- (-0.5,0.15) -- (0,0.15);
    \draw[rounded corners = 2] (2,0.25) -- (2.8,0.25) -- (2.8,-0.25) -- (-0.8,-0.25) -- (-0.8,0.25) -- (0,0.25);
    \draw[rounded corners = 2] (-2,-0.15) -- (-1.1,-0.15) -- (-1.1,-0.35) -- (3.1,-0.35) -- (3.1,-0.15) -- (4,-0.15);
    \draw (-2,-0.45) -- (4,-0.45);
    \foreach \y in {0,0.3,...,1.2}
           \fill[black] (-2,-0.45+\y) ellipse (0.15cm and 0.05cm);
    \foreach \y in {0,0.3,...,1.2}
           \fill[black] (4,-0.45+\y) ellipse (0.15cm and 0.05cm);
  \end{tikzpicture}
\end{array} \,,
\ee
is neither a unitary operation, nor a projector. In the above diagram the solid torus indicates a presence of a noncontractible cycle (the space has global topology of $S^2\times S^1$).
 Then it is a nonunitary invertible operator and should consistently reduce entanglement when acting locally upon a bipartite state~\cite{Melnikov:2023wwc}. Another heuristic way of coming to this conclusion 
 is as follows: Holes weaken the fabric of space. When the number of holes is infinite, the space must break into two separate pieces.

\smallskip
The conclusions about the properties of the above operators can be verified in the explicit algebraic representation~\cite{Melnikov:2025tui}. The topological logic behind them is valid in 
general, but may not hold for some specific cases. In Chern-Simons theory this is related with the nontrivial dependence of the theory on the parameter $k$, the level. For some finite 
values of $k$ degeneracies may occur, so that states become less entangled than the space suggests, making entanglement a nonmonotonous function of $k$~\cite{Melnikov:2023wwc}.
 As an example, for $k=1$, state~(\ref{2qubitstate}) is actually separable, because the Hilbert space trivializes (it has dimension one only for this specific positive integer value). 
 Such complications can be avoided if $k$ is considered to be large, for example, sufficiently larger than the number of punctures of the spheres.

\smallskip
The basic ingredients of the topological structure of spaces in the described TQFT framework can be used to encode entanglement properties of quantum states. One guiding principle that follows from the TQFT intuition is that entanglement, in general, is stronger for simply-connected spaces and that it decreases when defects are introduced. Furthermore, defects that do not correspond to topological operations with natural inverses, such as 
Examples~(\ref{chainedstate}) or~(\ref{holedstate}), are associated with invertible but nonunitary operations from the SLOCC class that cannot increase entanglement.

\smallskip
These observations explain the motivation behind the structure of the proposed entanglement signals based on ladders. We have a tripartite system and we would like to test whether all of the three parties are entangled with the rest of the system in some way. Additionally we might be interested in detecting whether a layer-wise biseparibility is present in the state in the sense of example~(\ref{eq:layerwise-example}). In other words we would like to know if the state is genuinely three-way entangled. 

\smallskip
The connectedness-of-space principle tells us to organize the signal as a chain made of spaces representing each of the three subsystems, or more precisely, parts of the common space the connects the subsystems to the rest. If any of the subsystems is not entangled with the rest, the chain will break, reflecting the product structure of the constructed tensor. This product structure can then be detected via the von Neumann formula, or a similar construction.

\smallskip
For a rank-three tensor, the chain can be organized as a double ladder, according to Figure~\ref{l6_fig}. TQFT presentation can tell us that that particular construction is not Hermitian and is not completely symmetric under the exchange of the subsystems. Naively, it also suggests that we can expect the ladder to give a monotone, at least with respect to the topological operations described above. Action of SLOCC operations like~(\ref{chainedstate}) or~(\ref{holedstate}), which amounts to their insertion in the corresponding chain segments, should reduce the connectedness of the space, reducing the value of the signal. On the other hand, this means that topological operations cannot represent local action that increases entanglement, so it is not straightforward to conclude about the monotonicity properties of the constructed signal. And, as the analysis of Section~(\ref{sec:monotonicity}) shows, our signal is not an entanglement monotone.

%%%%%%%%%%%%%%%%%%%%%%%%%%%%%%%%%%%%%%%%%%%%%%
\subsection{Link complement states}
%%%%%%%%%%%%%%%%%%%%%%%%%%%%%%%%%%%%%%%%%%%%%%

\smallskip
In this and the remaining parts of Section~\ref{sec:topentanglement} we will focus on a slightly different setup. We will again consider Hilbert spaces corresponding to a disjoint set of boundaries 
\be
\partial M=\Sigma_1\sqcup \Sigma_2\sqcup \cdots \sqcup \Sigma_n\,,
\ee
but this time, we will choose the boundaries to be two-dimensional tori $\Sigma_i\simeq T^2$. This construction is known due to works~\cite{balasubramanian2017multi} (see also~\cite{SaltonSwingleWalter2017} for an earlier related proposal).

\smallskip
Choosing different topology of the boundary manifolds brings a different intuition about the way the topology encodes properties of quantum states. On the technical level, there are also considerable differences. For example, the dimension of the Hilbert spaces associated with $T^2$ depends explicitly on the level $k$, in the case of Chern-Simons theory. In the $S^2$ case the dimension is $k$-independent if the latter is roughly larger than the number of punctures on the involved spheres. This makes it easier to analytically continue the model to non-integer values of $k$. The mentioned differences make the classification of entanglement more challenging in the $T^2$ case. Some partial results can be found in~\cite{DSDRZJ2017,balasubramanian2017multi}.

\smallskip
It would be interesting to find a more systematic classification, even in the case of the two-partite entanglement, and an analog of the classification of SLOCC operations given in the previous section. In this work we will aim at a more modest task of putting the previous results of~\cite{balasubramanian2017multi,Balasubramanian2018Jones} on our multi-quantifier maps, attempting to better understand their entanglement structure. We begin with a few more details about Chern--Simons theory and introduce the link complement state construction

Chern--Simons theory in \((2+1)\) dimensions is specified by a compact gauge group \(G\) and an integer level \(k\). The corresponding action is
\begin{equation}
S(A)=\frac{k}{4\pi}\int_M
\mathrm{Tr}\big(
A\wedge dA+\tfrac{2}{3}A\wedge A\wedge A
\big),
\end{equation}
where \(A=A_\mu dx^\mu\) is a gauge connection valued in the Lie algebra \(\mathfrak g=\mathrm{Lie}(G)\). The trace denotes an invariant bilinear form on \(\mathfrak g\). 
For an Abelian gauge group, the cubic term vanishes. A basic class of observables in this theory is given by Wilson loop operators. If \(\mathcal{K}\subset M\) is a closed loop and \(R\) is 
a representation of the gauge group,  the Wilson loop is defined by \begin{equation}
W_R(\mathcal{K})
=\mathrm{Tr}_R\,\mathcal{P}\exp\!\left(i\oint_{\mathcal{K}} A\right),
\end{equation}
where \(\mathcal{P}\) denotes path ordering.
For a closed three-manifold \(M\), the Chern--Simons partition function computing the expectation value of the Wilson loop operator is formally written as
\begin{equation}
Z(M,{\mathcal K};G,k;R)=\int \mathcal{D}A\,W_R(\mathcal{K})\,e^{iS(A)},
\end{equation}
where the integral is taken over gauge-equivalence classes of connections. Since Chern--Simons theory is topological, this quantity depends only on the topology of \(M\) and $\mathcal{K}$ (topological invariant), together with the choice of gauge group, level and representation of the Wilson line. When \(M\) has a nonempty boundary, the same path integral defines a quantum state in the Hilbert space associated with the boundary, as explained in Section~\ref{sec:spaceemergence}. 

\smallskip
For Chern--Simons theory with gauge group \(G\) at level \(k\), the Hilbert space of the two-torus \(\mathcal{H}_{T^2}\) has a natural basis labeled by the integrable highest-weight representations of the 
affine algebra associated with \(G\) at level \(k\). We denote this affine symmetry by \(G_k\), or equivalently by \(\widehat{\mathfrak g}_k\). Each element \(\lambda\in\mathcal{I}_{G,k}\) labels an integrable representation of \(G_k\), and we write the corresponding torus basis vector as \(\ket{\lambda}\in\mathcal{H}_{T^2}\). Three-party states arise when the boundary has three connected components, for example
\[
\partial M=T^2\sqcup T^2\sqcup T^2 .\]
Such states can be constructed by surgery from Wilson-link configurations in \(S^3\).

\begin{figure}[ht]
    \centering
    \includegraphics[width=0.6\textwidth]{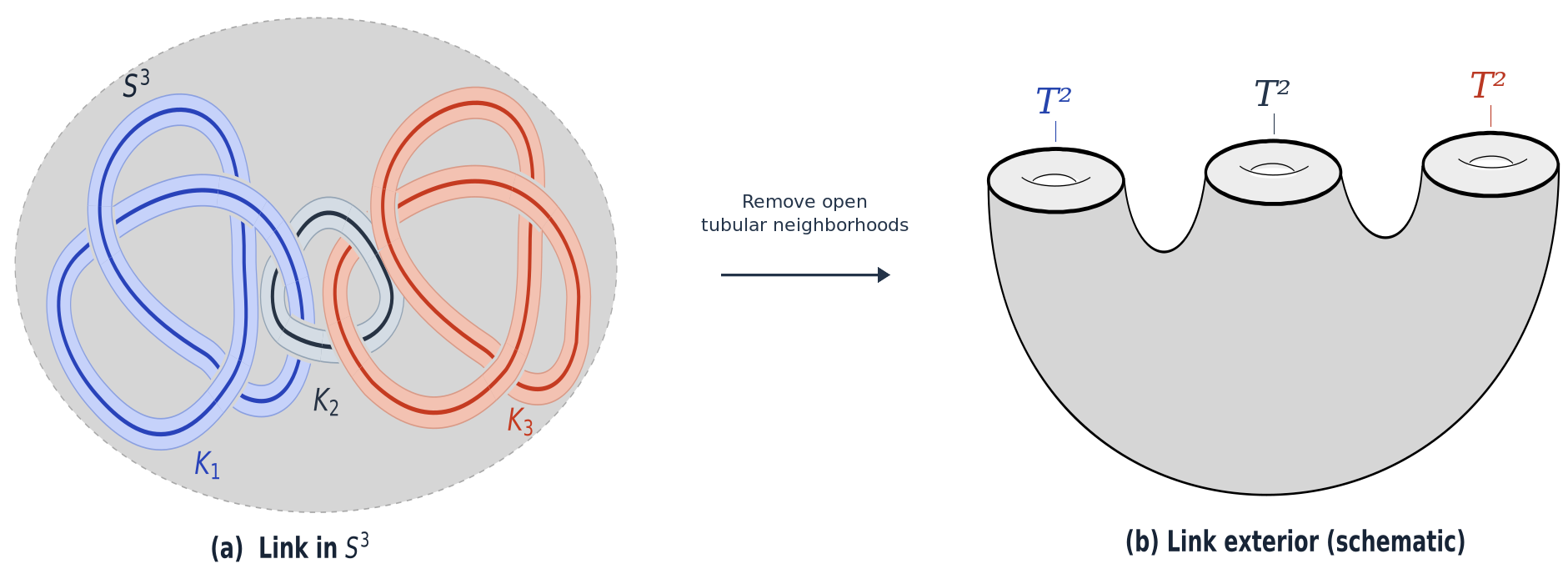}
    \vspace{-2mm} 
    \caption{\footnotesize Exterior of a three-component link in \(S^3\).
(a) The link \(L = K_1 \cup K_2 \cup K_3\) with tubular neighborhoods of each component shown as thickening of the solid curves.
(b) Schematic depiction of the link exterior obtained by removing an open tubular neighborhood of each component. Each component \(K_i\) gives rise to a boundary torus.}
    \label{fig:linkstate}
\end{figure}

\smallskip
In this construction, the Chern--Simons path integral assigns a state to the link complement, and this state lies in the tensor product of the three torus Hilbert spaces:
\[\ket{\psi}\in\mathcal{H}_{T^2}\otimes\mathcal{H}_{T^2}\otimes\mathcal{H}_{T^2}.
\]
Using the integrable-representation basis, the state can be expanded as
\begin{equation}
\ket{\psi}=\sum_{\lambda_1,\lambda_2,\lambda_3\in \mathcal{I}_{G,k}}c_{\lambda_1\lambda_2\lambda_3}\,
\ket{\lambda_1,\lambda_2,\lambda_3},
\end{equation}
where
\[
\ket{\lambda_1,\lambda_2,\lambda_3}
=\ket{\lambda_1}\otimes\ket{\lambda_2}\otimes\ket{\lambda_3}.
\]
The coefficients
\(c_{\lambda_1\lambda_2\lambda_3}\in\mathbb{C}\) are determined by the Chern--Simons path integral with the corresponding Wilson loops colored by the integrable representations 
\(\lambda_1,\lambda_2,\lambda_3\in\mathcal{I}_{G,k}.\)
Thus, the path integral naturally produces a rank-three tensor whose indices are labeled by integrable representations of the affine theory \(G_k\) and the components are topological invariants of the corresponding colored links. In the following subsections, we specialize this general construction to the two cases most relevant for our analysis: the Abelian theory \(U(1)_k\) and the non-Abelian theory \(SU(2)_k\).

%%%%%%%%%%%%%%%%%%%%%%%%%%%%%%%%%%%%%%%%%%%%%%
\subsection{Abelian Chern-Simons theory}
%%%%%%%%%%%%%%%%%%%%%%%%%%%%%%%%%

Consider the pure tripartite quantum state obtained from the complement \(S^{3}\setminus\mathcal{L}_{3}\) of a three-component link
\(\mathcal{L}_{3}\). Each component of the link defines a boundary subsystem and is therefore associated with one qudit. Consequently, the corresponding
link state belongs to a tripartite Hilbert space. The basis states are labeled by the integrable representations of the chosen Chern--Simons theory. In the
Abelian \(U(1)_{k}\) theory, these labels correspond to the charge sectors \(q\in\mathbb{Z}_{k}\). The normalized three-qudit state\footnote{Throughout, we suppress the framing choice for the link $\mathcal{L}_n$. A change in the framing of the $i$-th component, $\mathcal{L}_i$, by $t$ units induces a $t$-fold Dehn twist on the Hilbert space associated with that component~\cite{Witten:1988hf}. Since this operation acts as a local unitary transformation, it leaves the entanglement signal($\tau_{L}$) invariant  (see Proposition~\ref{prop:ladder-lu}). Consequently, the signals are independent of the framing choice.} determined
by the pairwise linking numbers can be written as
\begin{equation}
\label{threes}
\big|\Psi^{(k)}_{u,v,w}\big\rangle
=
\frac{1}{k^{3/2}}
\sum_{q_{1},q_{2},q_{3}=0}^{k-1}
\exp\big[
\tfrac{2\pi i}{k}
\left(
q_{1}q_{2} u
+
q_{2}q_{3} v
+
q_{3}q_{1} w
\right)
\big]
\left|q_{1}\right\rangle
\otimes
\left|q_{2}\right\rangle
\otimes
\left|q_{3}\right\rangle .
\end{equation}
Here, \(q_{i}\) labels the charge sector associated with the \(i\)-th link component, where $\{u,v,w\}\in\mathbb{Z}_k$ records the three pairwise linking numbers, each taken modulo $k$. Therefore, the phase factors in the above superposition encode the topological
correlations arising from the pairwise linking of the three components.

\smallskip
For clarity, we specialize the analysis to the case $k=2$, for which the corresponding results are summarized in Table~\ref{k2}. In this case, the family of states 
introduced in Eq.~\eqref{threes} can be written explicitly as

\begin{align}
\big|\Psi^{(k=2)}_{u,v,w}\big\rangle
= \tfrac{1}{2\sqrt{2}} &\Big(
|0,0,0\rangle + |0,0,1\rangle + |0,1,0\rangle 
+ (-1)^{v} |0,1,1\rangle + |1,0,0\rangle \nonumber\\
&\;\;
+ (-1)^{w} |1,0,1\rangle 
+ (-1)^{u} |1,1,0\rangle
+ (-1)^{u+v+w} |1,1,1\rangle
\Big).
\end{align}
\smallskip
The three parameters $\{u, v, \text{and}~w \in \mathbb{Z}_2\}$ generate eight distinct linking configurations. 
Applying the definition given in Eq.~\eqref{l6}, we obtain the following results:\\
\begin{table}[ht]
\centering
\begin{tabular}{cccc}
\hline
\rowcolor{lightgray}
\textbf{States} 
& \textbf{Three--Tangle} $\tau_3$ 
&  $\tau_{L}(\Psi^{k=2}_{u,v,w})$ &  $S_{1|2,3}$\\ 
\hline
$|\Psi_{0,0,0}\rangle$ & 0 & 0&0 \\ 
\rowcolor{lightgray} $|\Psi_{0,0,1}\rangle$ & 0 &0&$\log(2)$  \\ 
$|\Psi_{0,1,0}\rangle$ & 0 & 0&0 \\ 
\rowcolor{lightgray} $|\Psi_{1,0,0}\rangle$ &0  &0&$\log(2)$ \\ 
$|\Psi_{0,1,1}\rangle$ & 1 & $\log(2)$ &$\log(2)$\\ 
\rowcolor{lightgray} $|\Psi_{1,0,1}\rangle$ & 1 & $\log(2)$& $\log(2)$\\ 
$|\Psi_{1,1,0}\rangle$ & 1 &  $\log(2)$&$\log(2)$ \\ 
\rowcolor{lightgray} $|\Psi_{1,1,1}\rangle$ & 1 & $\log(2)$ & $\log(2)$\\ \hline
\end{tabular}
\caption{Comparison of entanglement measures for tripartite quantum
states: three-tangle, $\tau_{L}$, and von Neumann entropy.}{\label{k2}}
\end{table}

\begin{prop}[Spectrum of the Abelian ladder]
\label{prop:abelian-ladder-spectrum}
Let $k\geq 2$ and $u,v,w\in\mathbb Z_k$.  Consider the Abelian
Chern--Simons link state $|\Psi^{(k)}_{u,v,w}\rangle$ of
Eq.~\eqref{threes}, and form its \emph{complex} ladder $L_6$ using
Eq.~\eqref{l6}.  Put
\begin{equation}
\begin{gathered}
 g_0=\gcd(k,u,v,w),\\
 g_{uv}=\gcd(k,u,v),\quad
 g_{vw}=\gcd(k,v,w),\quad
 g_{uw}=\gcd(k,u,w),
\end{gathered}
\label{eq:abelian-gcds}
\end{equation}
and let
\begin{equation}
 D_k=\gcd\bigl(k,\operatorname{lcm}(u,v),
       \operatorname{lcm}(v,w),\operatorname{lcm}(w,u)\bigr).
 \label{eq:abelian-D}
\end{equation}
\begin{itemize}
    \item[\bf (i)] 
Then $L_6$ has rank
\begin{equation}
 r=\frac{k g_0^2}{g_{uv}g_{vw}g_{uw}}=\frac{k}{D_k},
 \label{eq:abelian-rank}
\end{equation}
and each of its $r$ nonzero singular values equals
\begin{equation}
 \sigma=\frac{g_{uv}g_{vw}g_{uw}}{k^3}.
 \label{eq:abelian-singular-value}
\end{equation}
\item[\bf (ii)]  Thus $\rho_L=L_6^\dagger L_6/\operatorname{Tr}(L_6^\dagger L_6)$
has precisely $r$ nonzero eigenvalues, each equal to $1/r$, and
\begin{equation}
 \tau_L\bigl(\Psi^{(k)}_{u,v,w}\bigr)
   =\log\!\left(\frac{k}{D_k}\right).
 \label{eq:abelian-entropy}
\end{equation}
\item[\bf (iii)]  More generally, the ladder R\'enyi entropies equal $\log(k/D_k)$,
while the ladder linear entropy equals $1-D_k/k$.
\end{itemize}
\end{prop}
The proof of this proposition~\ref{prop:abelian-ladder-spectrum} is presented in the Appendix.

\medskip
\noindent\textbf{Comparison with genuine multi-entropy.}
Ref. \cite{YuanLiZhou2026} considered the genuine
R\'enyi tri-entropy $\mathrm{GM}^{(3)}_n$, defined by replica-permutation
contractions with lower-partite contributions subtracted.  For the
three-component $U(1)_k$ link states, their proposed general-index
expression, written in our notation, is
\begin{equation}
{\mathrm{GM}^{(3)}_n
 =\left(\frac1n-\frac12\right)
 \log\!\left(\frac{k g_0^2}{g_{uv}g_{vw}g_{uw}}\right)
 =\left(\frac1n-\frac12\right)\log\!\left(\frac{k}{D_k}\right).}
\label{eq:genuine-multientropy-comparison}
\end{equation}
The second equality follows from the exact integer identity $D_k=g_{uv}g_{vw}g_{uw}/g_0^2$, proved in
Eq.~\eqref{eq:abelian-gcd-identity} by prime-adic valuations.
It is valid for arbitrary linking numbers and composite $k$; the appearance of least common multiples 
in our formula is therefore only a different arithmetic presentation of the same factor.
The arithmetic factor appearing in Ref.~\cite{YuanLiZhou2026} is equivalent to our
gcd--lcm expression. Indeed, for arbitrary linking numbers $u,v,w$ and level $k$,
\begin{equation}
\begin{aligned}
D_k
&= \gcd\!\big(
k,\operatorname{lcm}(u,v),
\operatorname{lcm}(v,w),
\operatorname{lcm}(w,u)
\big)\\
&= \frac{
\gcd(k,u,v)\,
\gcd(k,v,w)\,
\gcd(k,w,u)
}{
\gcd(k,u,v,w)^2
}.
\end{aligned}
\label{eq:gcd-lcm-identity}
\end{equation}
Thus, the two expressions agree for all linking triples, not just in special limits.

\medskip 
The
\emph{general-$n$ formula} of Ref.~\cite{YuanLiZhou2026} for generic linking triples is conjectural; 
its $n=2$ case and the families with one vanishing linking number follow from exact replica calculations.
Our Proposition~\ref{prop:abelian-ladder-spectrum}, by contrast, proves the flat spectrum of the 
\emph{ladder} operator without assuming the conjectured replica formula.  The stabilizer-state
argument below then supplies a separate derivation of the latter for Abelian link states.

\smallskip
 The correspondence at $n=1$ has a separate structural explanation through tripartite stabilizer states. 
 Here and below, $n$ denotes the replica index of $\mathrm{GM}^{(3)}_n$; the ladder R\'enyi index is
denoted by $\alpha$.

\medskip 
Indeed, the Abelian link state in Eq.~\eqref{threes} is obtained from $|+\rangle^{\otimes3}$ by 
the generalized controlled-phase gates $\mathrm{CZ}_{12}^{u}\mathrm{CZ}_{23}^{v}\mathrm{CZ}_{31}^{w}$,
which preserve the qudit stabilizer class for any $k$.  Therefore, Proposition~\ref{prop:stabilizer-ladder-gm}, together with our exact ladder-spectrum theorem, proves the proposed formula
Eq.~\eqref{eq:genuine-multientropy-comparison} for these Abelian link states for all integer 
replica indices (and its $n\to1$ limit).
This is an independent stabilizer-theoretic derivation of the previously conjectured generic-link 
replica expression. It does \emph{not} identify the two definitions: for example,
$\mathrm{GM}^{(3)}_2=0$ on these states while $R_{L,2}=\log(k/D_k)$ need not vanish.  Nor is the $n=1$
relation universal.  For the normalized nonuniform GHZ state $|\phi\rangle=\sqrt{3/4}|000\rangle+\sqrt{1/4}|111\rangle$,
our ladder yields $\tau_L(\phi)=H(729/730,1/730)$, whereas $2\mathrm{GM}^{(3)}_1(\phi)=H(3/4,1/4)$, with
$H(x,1-x)=-x\log x-(1-x)\log(1-x)$. The general distinction is therefore between the auxiliary ladder
spectrum and the replica-based multi-entropy, even though both count
the GHZ contribution on stabilizer states.

\smallskip

%%%%%%%%%%%%%%%%%%%%%%%%%%%%%%%%%%%%%%%%%%%%%%
\subsection{Non-Abelian Chern--Simons Theory}
%%%%%%%%%%%%%%%%%%%%%%%%%%%%%%%%%
Unlike Abelian theories, where link observables are governed primarily by pairwise linking data, the non-Abelian
theory retains richer topological information through representation labels, fusion rules, and modular transformations. The state associated with a link
complement can therefore exhibit genuinely multipartite correlations that reflect more than the pairwise linking of its components.

\smallskip

\smallskip
We focus on the torus link family \(\mathcal{L}_{p,q}\subset S^3\), where \(p\) and \(q\) positive integers. This family corresponds to a link with 
\[
d=\gcd(p,q).
\]
components. When \(d=1\), \(\mathcal{L}_{p,q}\) is a torus knot, that is a knot that can be drawn on the surface of a torus without self-intersections. For \(d>1\), each component is a copy of the torus knot \(\mathcal{K}_{p/d,q/d}\), and the linking number 
between any two distinct components is
\[
\ell=\frac{pq}{d^2}.
\]

\smallskip
The general construction of \(d\)-component torus-link states and the corresponding colored link invariants is reviewed in
Refs.\cite{balasubramanian2017multi,Balasubramanian2018Jones}. Our main interest is the tripartite case,
\[
d=\gcd(p,q)=3.
\]
The link then consists of three copies of \(\mathcal{K}_{p/3,q/3}\), with pairwise linking number
$
\ell=\frac{pq}{9}
$.
The analytic discussion below is restricted to these three-component torus links. A few three-component non-torus links will also be considered
numerically to compare their entanglement structures.

\smallskip
In \(SU(2)\) Chern--Simons theory at level \(k\), Hilbert space \(\mathcal{H}_{T^2}\) has the basis
\[
\left\{\,\ket{\psi_j}\,:\,j=0,1,\ldots,k\right\},
\]
labelled by the integrable representations of \(SU(2)_k\). The state prepared by the complement of \(\mathcal{L}_{p,q}\) can therefore be expanded as
\begin{equation}
\ket{\mathcal{L}_{p,q}}
=
\sum_{j_1,j_2,j_3=0}^{k}
C_{j_1j_2j_3}\,
\ket{\psi_{j_1}}\otimes
\ket{\psi_{j_2}}\otimes
\ket{\psi_{j_3}},
\end{equation}
where \(C_{j_1j_2j_3}\) is the colored invariant obtained by assigning the representations \(j_1,j_2,j_3\) to the three link components.

\smallskip
For torus links, these coefficients are determined by the modular \(\mathcal{S}\) and \(\mathcal{T}\) matrices, together with the Adams
coefficients \(X_{\beta\gamma}(n)\). In the integrable representation basis, the modular matrices are
\begin{align}
\mathcal{S}_{ab}
&=
\sqrt{\frac{2}{k+2}}\,
\sin\left(
\frac{(a+1)(b+1)\pi}{k+2}
\right),
\nonumber\\
\mathcal{T}_{ab}
&=
\exp\left(
\frac{\pi i\,a(a+2)}{2k+4}
\right)
\exp\left(
\frac{\pi i k}{4k+8}
\right)
\delta_{ab},
\end{align}
where \(a,b=0,1,\ldots,k\). The matrix \(\mathcal{S}\) exchanges the two fundamental cycles of the torus, while \(\mathcal{T}\) represents a Dehn
twist.

\smallskip
A modular \(\mathcal{S}\)-rotation on each of the three boundary Hilbert spaces greatly simplifies the state. Since this is a local unitary change of
basis, it does not change the entanglement. Denoting the rotated basis again by \(\{\ket{\psi_r}\}\), the normalized state takes the form
\begin{equation}
\label{three_torus_state}
\ket{\mathcal{L}_{p,q}}
=
\frac{1}{\sqrt{\mathcal{N}}}
\sum_{r=0}^{k}
\mathcal{A}_r\,
\ket{\psi_r}\otimes
\ket{\psi_r}\otimes
\ket{\psi_r},
\end{equation}
where
\begin{equation}
\label{three_torus_amplitude}
\mathcal{A}_r
=
\sum_{\beta,\gamma=0}^{k}
\frac{
\mathcal{S}_{r\beta}^{*}\mathcal{S}_{0\gamma}
}{
(\mathcal{S}_{0r})^2
}
\left(\mathcal{T}_{\gamma\gamma}\right)^{q/p}
X_{\beta\gamma}(p/3),
\end{equation}
and
\begin{equation}
\mathcal{N}
=
\sum_{r=0}^{k}
\left|\mathcal{A}_r\right|^2
\end{equation}
is the normalization factor. Equivalently, the amplitudes may be written in the compact form
\begin{equation}
\mathcal{A}_r
=
\frac{
\left(
\mathcal{S}^{*}X(p/3)\mathcal{T}^{q/p}\mathcal{S}
\right)_{r0}
}{
(\mathcal{S}_{0r})^2
}.
\end{equation}

\smallskip
Equation~\eqref{three_torus_state} makes the tripartite structure transparent: in every term, all three subsystems carry the same representation label \(r\). 

\begin{figure}
%[H]
    \centering
    \includegraphics[width=0.74\linewidth]{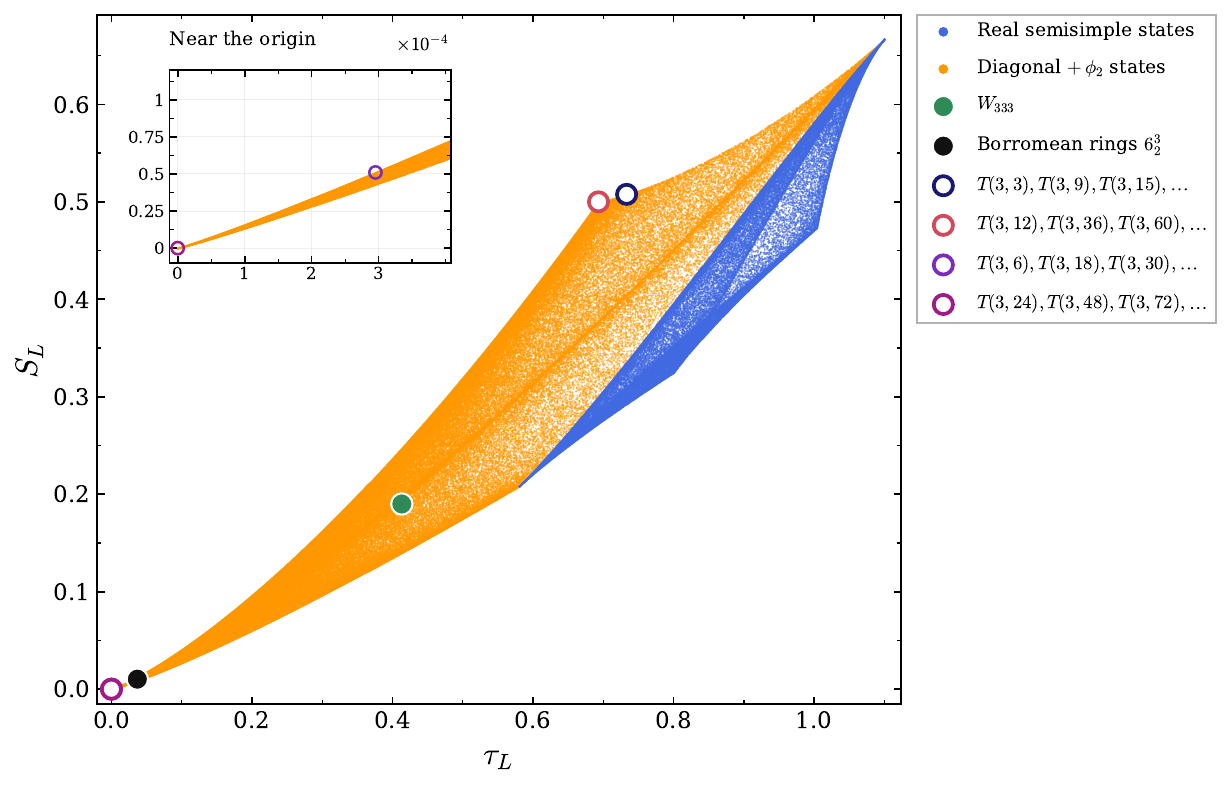}
    \vspace{-4mm} 
    \caption{\footnotesize  Correlation map of ladder signals $\tau_L$ and $S_L$ for samples from the real semisimple qutrit family of Eq.~(\ref{eq:qutrit_semisimple_family}) and the family of Eq.~(\ref{eq:qutrit_diagonal_phi2_family}). The main panel also shows the reference state $\lvert W_{333}\rangle$ and the ${\rm SU}(2)_2$ states associated with three-component torus links and the Borromean rings $6^3_2$. Torus-link states with the same pair $(\tau_L,S_L)$ are grouped in the legend. The inset zooms into two groups of torus-link states closest to the origin.}
    \label{diagon_plus_phi2}
\end{figure}

\smallskip 
Figure~\ref{diagon_plus_phi2} shows the torus link states on the correlation map of ladder signals $\tau_L$ and $S_L$ discussed in Section~\ref{sec:qutrits}, cf. Figure~\ref{fig:qutrit_real_envelope}. In the figure, we plot the reference state $\ket{W_{333}}$, the ${\rm SU}(2)_2$ states associated with three-component torus links and the Borromean ring state.

\smallskip
All of the mapped link states correspond to the nilpotent states. The torus-link states that exist for $k=2$ fall into four groups with distinct $(\tau_L,S_L)$ values. Balasubramanian et al.~\cite{balasubramanian2017multi} showed that such states are of the GHZ type. Here we see that not only they appear as generalized GHZ states, but they occupy distinguished positions at the boundary of the region. The Borromean link state and $\ket{W_{333}}$ appear at other, well-separated positions in the bulk of the map. 

\smallskip

\smallskip

%%%%%%%%%%%%%%%%%%%%%%%%%%%%%%%%%%%%%%%%%%%%%%
\section{Conclusions and open problems}
%%%%%%%%%%%%%%%%%%%%%%%%%%%%%%%%%%%%%%%%%%%%%%%%%

\smallskip
 We have introduced topology-inspired multipartite entanglement signals obtained from a six-tensor ladder contraction of a pure-state amplitude tensor. The normalized positive operator associated with the ladder provides von Neumann, linear-entropy, and R\'enyi signals that probe spectral information beyond individual reduced-state entropies and polynomial invariants. We established local-unitary invariance and vanishing on all layerwise-separable pure states, including biseparable states. These are structural diagnostics rather than general entanglement monotones: selective local operations can increase the unsymmetrized ladder entropy on average.

For pure three qubits, the ladder signals are faithful detectors of genuine tripartite entanglement; combined with the three-tangle, they
separate the GHZ and W classes from the biseparable locus exactly.

\smallskip
For three qubits, multi-quantifier maps resolve distinctions invisible to the three-tangle, notably assigning a nonzero ladder signal to the canonical W state despite its vanishing three-tangle. The GHZ and W representatives appear as distinguished points in the numerical correlation maps, both maximizing the signals within their respective SLOCC classes. For three qutrits, comparisons with the degree-$36$ hyperdeterminant reveal complementary information and identify special configurations in the normalized semisimple family and in the sampled state space. These numerical observations do not constitute a complete classification of multipartite entanglement or establish global extremality beyond the families examined.

\smallskip
The Chern--Simons applications yield a particularly concrete connection between topology and the ladder spectrum. For three-component Abelian $U(1)_k$ link states, we proved that the normalized ladder operator has a flat nonzero spectrum of rank $k/D_k$, with $D_k$ determined by the pairwise linking numbers. Consequently, its von Neumann and R\'enyi ladder 
signals equal $\log(k/D_k)$. The same arithmetic logarithm occurs, up to normalization at index $n=1$, in the genuine multi-entropy expression proposed in Ref.~\cite{YuanLiZhou2026}; the underlying replica and ladder constructions remain distinct. For non-Abelian ${\rm SU}(2)_k$ link states, our results are numerical and illustrate how the signals respond to topological information not reducible to Abelian pairwise linking data. We find that torus link states appear at the boundary of the correlation maps, compatible with the GHZ entanglement structure, as observed earlier in~\cite{Balasubramanian:2018por}.

\smallskip
Several problems remain open. First, while a nonzero ladder signal excludes layerwise separability, the converse is not known: it would be valuable to characterize the ladder's rank-one locus and its relation to entanglement classes. Second, the failure of general LOCC monotonicity motivates a search for modified spectral functionals, symmetrizations, 
or restricted classes of operations with useful operational properties.  The exact reflection symmetry of the ladder and its full symmetry on the semisimple three-qutrit family also suggest studying quantitative bounds on permutation asymmetry for generic states. Third, an analytic description of non-Abelian link-state ladder spectra in terms of modular, fusion, and link-invariant data could clarify which topological features these signals detect. Extensions to more parties, higher local dimensions, and many-body or topological phases provide further tests of the construction's scope. 

\smallskip
 Finally, it would be interesting to explore physical applications of the proposed entanglement diagnostics. One promising direction is the study of multipartite quantum correlations in elementary particle decays. Sakurai and Spannowsky developed a framework for investigating three-body particle decays using bipartite concurrences and entanglement monogamy \cite{SakuraiSpannowsky2024}. More recently, Banacki et al. analyzed the qubit--qubit--qutrit correlations arising in Higgs decays. Their analysis revealed interesting connections between the kinematics of the decay and several aspects of quantum correlations, including the SLOCC classification, Bell nonlocality, and non-local magic \cite{BanackiEtAl2026}. We expect that our approach could provide complementary diagnostics in these and related applications.

\section*{Acknowledgement}

 The work of D.M. was supported in part by the Simons Foundation grant 1023171-RC, by grants of the Brazilian National Council for Scientific and Technological Development 309603/2026-9 and 404274/2023-4, as well as by the grant of the Financiadora de Estudos e Projetos 1699/24 IIF-FINEP. D.M. also thanks the hospitality of the Balseiro Institute at the Bariloche Atomic Center, where a part of this work was done. The work of J.O. was supported by the Brazilian Federal Agency for Support and Evaluation of Graduate Education (CAPES). The work of H.S. and V.K.S. is supported by Tamkeen UAE under the NYU Abu Dhabi Research Institute grant {\tt CG008}. We acknowledge the use of ChatGPT (OpenAI) for assistance with the literature review, improving figures, and checking calculations. The authors wrote the manuscript in its entirety.

\appendix
\section{Supplementary Derivations and Proofs}
\subsection{Mathematical properties of ladder signals}{\label{MPLS}}
\begin{prop}[Local-unitary invariance]
\label{prop:ladder-lu}
Let $|\psi'\rangle=(U_A\otimes U_B\otimes U_C)|\psi\rangle$, where $U_A,U_B,U_C$ are unitary.  Put
$K_A=U_A\otimes\overline{U_A}$ on $\mathcal H_A\otimes\overline{\mathcal H}_A$.
Then the complex ladder of Eq.~\eqref{l6} obeys
 \begin{equation}
 L_6(\psi')=K_A L_6(\psi)K_A^{\mathsf T}\,.  
 \label{eq:ladder-covariance}
\end{equation}
Consequently, the spectrum of $\rho_L$, and therefore $\tau_L$, $S_L$, and $R_{L,\alpha}$, is invariant under local
unitary transformations wherever these signals are defined.
\end{prop}

\begin{proof}
Each summed $B$ or $C$ index appears once in an unbarred coefficient and once in a barred one, so the corresponding local
unitaries cancel by unitarity.  The summed index $f$ of subsystem $A$ cancels in the same way.  The four open $A$ indices transform
by $U_A,\overline{U_A},U_A,\overline{U_A}$, respectively, which is Eq.~\eqref{eq:ladder-covariance}. Because $K_A$ and $K_A^{\mathsf T}$ 
are unitary, this is a unitary congruence and preserves the singular values of $L_6$. More explicitly,
\begin{equation}
 L_6(\psi')^\dagger L_6(\psi')
 =\overline{K_A}\,[L_6(\psi)^\dagger L_6(\psi)]\,K_A^{\mathsf T},
 \label{eq:ladder-rho-covariance}
\end{equation}
which is a unitary similarity transformation.  Its trace and spectrum are unchanged, proving the claim.
\end{proof}
\begin{prop}[Vanishing on biseparable pure states]
\label{prop:ladder-biseparable}
For every normalized pure state separable across at least one of $A|BC$, $B|AC$, or $C|AB$, the matrix $L_6(\psi)$ of
Eq.~\eqref{l6} has rank one.  Consequently, 
\begin{equation}
 \tau_L(\psi)=S_L(\psi)=R_{L,\alpha}(\psi)=0
 \qquad(\alpha>0,\ \alpha\neq1).
 \label{eq:ladder-biseparable-vanishing-2}
\end{equation}
The corresponding symmetrized signals also vanish.
\end{prop}

\begin{proof}
We consider the three bipartitions separately.  All product factors below are normalized.

\smallskip
If $|\psi\rangle=|u\rangle_A\otimes|v\rangle_{BC}$, let $\sigma_C=\operatorname{Tr}_B|v\rangle\langle v|$ and
$x_{(a,d)}=u_a\overline{u_d}$.  Direct substitution into Eq.~\eqref{l6} gives
\begin{equation}
 (L_6)_{(a,d),(i,k)}
 =\operatorname{Tr}(\sigma_C^3)\,x_{(a,d)}x_{(i,k)}.
 \label{eq:ladder-A-product}
\end{equation}
Since $\operatorname{Tr}(\sigma_C^3)>0$ and $x\neq0$, this is a nonzero rank-one matrix.

\smallskip
If $|\psi\rangle=|u\rangle_B\otimes|v\rangle_{AC}$, set $R_A=\operatorname{Tr}_C|v\rangle\langle v|$.
Contraction of the normalized $B$ factors yields 
\begin{equation}
 (L_6)_{(a,d),(i,k)}
 =(R_A)_{ad}(R_A^2)_{ik},
 \label{eq:ladder-B-product}
\end{equation}
again an outer product of two nonzero vectorizations and thus a rank-one matrix.

\smallskip
Finally, if $|\psi\rangle=|u\rangle_C\otimes|v\rangle_{AB}$ and $R_A=\operatorname{Tr}_B|v\rangle\langle v|$, then
\begin{equation}
 (L_6)_{(a,d),(i,k)}
 =(R_A^2)_{ad}(R_A)_{ik},
 \label{eq:ladder-C-product}
\end{equation}
which is again rank one.  In every case $\rho_L$ is a rank-one projector and all the stated entropies vanish.
\end{proof}

\begin{prop}[Layerwise-separability vanishing]
\label{prop:ladder-layerwise}
For every normalized layerwise-separable pure state in the sense of
Eq.~\eqref{eq:layerwise-factorization}, the complex ladder
$L_6(\psi)$ of Eq.~\eqref{l6} is nonzero and has rank one.
In particular, this holds for every pure state separable across
$A|BC$, $B|AC$, or $C|AB$.  Consequently,
\begin{equation}
 \tau_L(\psi)=S_L(\psi)=R_{L,\alpha}(\psi)=0
 \qquad(\alpha>0,\ \alpha\neq1).
 \label{eq:ladder-biseparable-vanishing-3}
\end{equation}
The corresponding symmetrized signals also vanish.
\end{prop}

\begin{proof}
We consider the three bipartitions separately.  All product factors
below are normalized.

\smallskip
If $|\psi\rangle=|u\rangle_A\otimes|v\rangle_{BC}$, let
$\sigma_C=\operatorname{Tr}_B|v\rangle\langle v|$ and
$x_{(a,d)}=u_a\overline{u_d}$.  Direct substitution into
Eq.~\eqref{l6} gives
\begin{equation}
 (L_6)_{(a,d),(i,k)}
 =\operatorname{Tr}(\sigma_C^3)\,x_{(a,d)}x_{(i,k)}.
 \label{eq:ladder-A-product-2}
\end{equation}
Since $\operatorname{Tr}(\sigma_C^3)>0$ and $x\neq0$, this is a nonzero rank-one matrix.

\smallskip
If $|\psi\rangle=|u\rangle_B\otimes|v\rangle_{AC}$, set $R_A=\operatorname{Tr}_C|v\rangle\langle v|$.
Contraction of the normalized $B$ factors yields
\begin{equation}
 (L_6)_{(a,d),(i,k)}
 =(R_A)_{ad}(R_A^2)_{ik},
 \label{eq:ladder-B-product-2}
\end{equation}
again an outer product of two nonzero vectorizations and thus a
rank-one matrix.

\smallskip
Finally, if $|\psi\rangle=|u\rangle_C\otimes|v\rangle_{AB}$ and
$R_A=\operatorname{Tr}_B|v\rangle\langle v|$, then
\begin{equation}
 (L_6)_{(a,d),(i,k)}
 =(R_A^2)_{ad}(R_A)_{ik},
 \label{eq:ladder-C-product-2}
\end{equation}
which is again rank one.  Thus the statement holds for each biseparable pure state.

\smallskip
For independent tripartite pure states $|\phi\rangle$ and
$|\chi\rangle$ on local tensor factors, their coefficients factor
as follows: \newline $c_{(a_1,a_2)(b_1,b_2)(c_1,c_2)}=
\phi_{a_1b_1c_1}\chi_{a_2b_2c_2}$.  Every internal
sum in Eq.~\eqref{l6} therefore factorizes, giving
\begin{equation}
 L_6(\phi\otimes\chi)
 =P\bigl(L_6(\phi)\otimes L_6(\chi)\bigr)P^{\mathsf T},
 \label{eq:ladder-tensor-multiplicativity}
\end{equation}
where the permutation matrix $P$ regroups the paired open indices by tensor-product layer, both in the rows and in the columns.
Iterating Eq.~\eqref{eq:ladder-tensor-multiplicativity} over the
layers of Eq.~\eqref{eq:layerwise-factorization} yields a tensor
product of nonzero rank-one ladders.  Their tensor product is again
nonzero and rank one.  Finally, the result is independent of the
chosen local tensor-product bases by local-unitary invariance
(Proposition~\ref{prop:ladder-lu}).  Hence $\rho_L$ is a rank-one
projector, and all the stated entropies vanish.
\end{proof}

\begin{prop}[Comparison on tripartite stabilizer states]
\label{prop:stabilizer-ladder-gm}
Let $|\psi\rangle_{ABC}$ be locally unitarily equivalent to a tensor product of maximally 
entangled $\mathrm{GHZ}_{p}$ factors, bipartite $\mathrm{EPR}_{p}$ factors, and one-party 
pure factors (allowing possibly different primes $p$).  Then the normalized ladder operator 
has a flat nonzero spectrum,
$R_{L,\alpha}(\psi)=\tau_L(\psi)$ for every $\alpha>0$, and
\begin{equation}
 \tau_L(\psi)=2\,\mathrm{GM}^{(3)}_1(\psi),
 \qquad
 \mathrm{GM}^{(3)}_n(\psi)
   =\left(\frac1n-\frac12\right)\tau_L(\psi)
 \label{eq:stabilizer-ladder-gm}
\end{equation}
for integer replica indices $n\ge 2$, together with the $n\to1$ continuation.  In particular, 
this applies to tripartite qudit stabilizer states admitting the local-unitary normal form established
in Ref.~\cite{WongJiang2025} and used in Ref.~\cite{YuanLiZhou2026}.
\end{prop}

\begin{proof}
The ladder factorizes over independent tensor-product layers by Eq.~\eqref{eq:ladder-tensor-multiplicativity}, and its entropy is invariant under local unitaries.  Every bipartite EPR factor or one-party pure factor has 
rank-one ladder by Proposition~\ref{prop:ladder-biseparable}, and hence contributes zero.
For a maximally entangled $\mathrm{GHZ}_p$ factor, the ladder has $p$ equal nonzero squared singular values, 
giving $\tau_L=\log p$. For $\mathrm{GHZ}_p$, the $n^2$-replica contraction has
$Z_{n^2}=p^{1-n^2}$, so the replica tri-entropy is $S_n^{(3)}=(1+1/n)\log p$; subtracting half the sum of
the three bipartite R\'enyi entropies gives $\mathrm{GM}^{(3)}_n=(1/n-1/2)\log p$.  The genuine
tri-entropy vanishes on EPR and one-party product factors by its defining subtraction~\cite{YuanLiZhou2026}. 
Both quantities are additive under independent layers. Summing their contributions proves
the formulas.
\end{proof}

\begingroup
\begin{prop}[Faithfulness for pure three-qubit states]
\label{prop:ladder-qubit-faithful}
Let $|\psi\rangle\in(\mathbb C^2)^{\otimes3}$ be a normalized pure state. Its complex six-tensor ladder $L_6(\psi)$ of
Eq.~\eqref{l6} is nonzero, and \begin{equation}\label{eq:ladder-qubit-faithful}
 \operatorname{rank}L_6(\psi)=1 \quad\Longleftrightarrow\quad  |\psi\rangle\text{ is biseparable}.
\end{equation}
Consequently, $\tau_L(\psi)>0$, $S_L(\psi)>0$, and $R_{L,\alpha}(\psi)>0$ ($\alpha>0$, $\alpha\ne1$) if and only if
$|\psi\rangle$ is genuinely tripartite entangled.
\end{prop}
\begin{proof}
Biseparable pure states give nonzero rank-one ladders by Proposition~\ref{prop:ladder-biseparable}. For the converse,
rank is unchanged by local unitaries, so we may use the Ac\'in canonical form \cite{AACJLT}
\begin{equation}\label{eq:acin-l6}
 |\psi\rangle=a|000\rangle+b|100\rangle+c|101\rangle
                      +d|110\rangle+e|111\rangle,
 \qquad a,c,d,e\ge0,\ b\in\mathbb C.
\end{equation}
Order paired ladder indices as $00,01,10,11$, and denote $2\times2$ minors by $\Delta_{I,J}=\det(L_6)_{I,J}$.
Direct substitution into Eq.~\eqref{l6} gives \begin{equation}\label{eq:qubit-minor-one}
 \Delta_{(00,01),(00,10)}=a^8c^2d^2.
\end{equation}
If $a=0$ then $A$ is unentangled with $BC$. If $a>0$, the rank-one hypothesis forces $cd=0$.

Suppose $c=0$. A second minor is \begin{align}\label{eq:qubit-minor-two}
 \Delta_{(00,11),(00,11)}
 &=a^4e^2(a^2+|b|^2)
   \bigl[(d^2+e^2)(2d^2+e^2)+2|b|^2d^2\bigr].
\end{align}
This expression is strictly positive if $a>0$ and $e>0$; therefore rank one forces $e=0$. The remaining state is
separable across $C|AB$. If instead $d=0$, the exchange $B\leftrightarrow C$ gives the same minor with $c$ in place
of $d$; rank one again forces $e=0$, leaving a state separable across $B|AC$. These cases exhaust the possibilities. 
Since rank one is equivalent to zero entropy for the normalized positive ladder, the claimed faithfulness follows.
\end{proof}
\endgroup

\subsection{Proof of Spectrum of Abelian ladder}

\begin{proof}
    We now proceed to prove the stated in the Proposition~\ref{prop:abelian-ladder-spectrum}. First, all congruences and sums below are in $G=\mathbb Z_k$, and
$\omega=\exp(2\pi i/k)$.  The state coefficients are
$$
c_{abc}=k^{-3/2}\omega^{uab+vbc+wca}\,.
$$  
To distinguish the Chern--Simons level $k$ from an open tensor index, write the fourth open index as $t$.
Substitution into the complex ladder contraction and summation over the three internal indices $c,g,h$ using
$\sum_{q\in G}\omega^{\lambda q}=k\,\mathbf1_{\lambda=0}$ give
\begin{align}
 (L_6)_{(a,d),(i,t)}
 &=\frac{1}{k^6}\sum_{b,e,f,j\in G}
 \omega^{u(ab-de-fb+fe+ij-tj)}\nonumber\\[-2pt]
 &\quad\times
 \mathbf1_{v(b-e)+w(a-d)=0}\,
 \mathbf1_{v(j-b)+w(i-f)=0}\,
 \mathbf1_{v(e-j)+w(f-t)=0}.
 \label{eq:abelian-orthogonality}
\end{align}

\smallskip
Set $\alpha=a-d$, $\beta=i-t$, $s=d-t$, and make the invertible substitutions $x=b-e$, $y=j-b$, $p=i-f$.
The three constraints imply $w(\alpha+\beta)=0$, while the sum over $b$ imposes $u(\alpha+\beta)=0$.  
Consequently,
\begin{align}
 (L_6)_{(d+\alpha,d),(t+\beta,t)}
 &=\frac{\mathbf1_{u(\alpha+\beta)=0}
         \mathbf1_{w(\alpha+\beta)=0}}{k^5}
   \sum_{\substack{x\in G\\vx=-w\alpha}}
     \omega^{u(s-\beta)x}
   \sum_{\substack{p,y\in G\\wp+vy=0}}
     \omega^{u(px+\beta y)}.
 \label{eq:abelian-ladder-reduced}
\end{align}

\smallskip
Let $g_{vw}=\gcd(k,v,w)$.  The kernel of the homomorphism $(p,y)\mapsto wp+vy$ has $kg_{vw}$ elements, 
and its annihilator under the standard character pairing on $G^2$ is the image of $z\mapsto(wz,vz)$. 
 Character orthogonality therefore gives
\begin{equation}
 \sum_{wp+vy=0}\omega^{u(px+\beta y)}
  =kg_{vw}\,
   \mathbf1_{\exists z:\,wz=ux,\;vz=u\beta}.
 \label{eq:abelian-kernel-orthogonality}
\end{equation}

\smallskip
The matrix in Eq.~\eqref{eq:abelian-ladder-reduced} depends on $d,t$ only through $s=d-t$.  
After the unitary discrete Fourier transform in those two indices, it therefore decomposes into
blocks $L^{(m)}$, indexed by $m\in G$. Fourier orthogonality imposes $ux=m$.  Each nonempty system
$ux=m$, $vx=-w\alpha$ has precisely $g_{uv}$ solutions.
Define the subgroup
\begin{equation}
 \mathcal H=\{h\in G:uh=wh=0\},
 \qquad |\mathcal H|=g_{uw},
 \label{eq:abelian-H}
\end{equation}
and the subgroup $\mathcal A\subseteq G^2$ by
\begin{equation}
 \mathcal A=\bigl\{(m,\alpha):\ \exists x,z\in G,
 \;ux=wz=m,\;vx=-w\alpha,\;vz=-u\alpha\bigr\}.
 \label{eq:abelian-A}
\end{equation}
Since $\alpha+\beta\in\mathcal H$ implies $u\beta=-u\alpha$, the Fourier blocks take the simple form
\begin{equation}
 (L^{(m)})_{\alpha\beta}
   =\frac{g_{uv}g_{vw}}{k^3}\,
    \omega^{-m\beta}\,
    \mathbf1_{(m,\alpha)\in\mathcal A}\,
    \mathbf1_{\alpha+\beta\in\mathcal H}.
 \label{eq:abelian-Fourier-blocks}
\end{equation}

\smallskip
For each $m$, the fiber $\mathcal A_m=\{\alpha:(m,\alpha)\in\mathcal A\}$ is either empty or a coset 
of $\mathcal A_0$. Moreover $\mathcal H\subseteq\mathcal A_0$, as seen by taking
$x=z=0$ in Eq.~\eqref{eq:abelian-A}. Thus every nonempty $\mathcal A_m$ is a union of
$\mathcal H$-cosets.  For any such coset of row indices $\alpha$, the permitted column indices form the 
opposite coset $-\alpha+\mathcal H$.  Up to unit-modulus phases on columns, Eq.~\eqref{eq:abelian-Fourier-blocks} 
is therefore a disjoint union of constant $g_{uw}\times g_{uw}$ all-ones matrices.
Every component has rank one and singular value $g_{uv}g_{vw}g_{uw}/k^3$.  Counting the components over all
$m\in G$ gives
\begin{equation}
 \operatorname{rank}L_6=\frac{|\mathcal A|}{g_{uw}}.
 \label{eq:abelian-rank-count}
\end{equation}

\smallskip
It remains to evaluate $|\mathcal A|$.  Consider the subgroup
\begin{equation}
 \mathcal S=\ker\!\begin{pmatrix}
             v&0&w\\0&v&u\\u&-w&0
             \end{pmatrix}
 \subseteq G^3,
 \label{eq:abelian-kernel-matrix}
\end{equation}
where the variables are $(x,z,\alpha)$. The homomorphism $\mathcal S\to\mathcal A$, $(x,z,\alpha)\mapsto(ux,\alpha)$,
is surjective by definition.  Its kernel consists of $x\in\ker(u,v)$ and $z\in\ker(w,v)$, so its cardinality is
$g_{uv}g_{vw}$.

\smallskip
Let $g=\gcd(u,v,w)$ as an integer, with $g=0$ when all three linking parameters vanish.  The matrix in
Eq.~\eqref{eq:abelian-kernel-matrix} has determinant zero; the gcd of its entries is $g$, and the gcd of 
its $2\times2$ minors is $g^2$.  Its Smith normal form over $\mathbb Z$ is therefore $\operatorname{diag}(g,g,0)$ (also valid when $g=0$). Consequently,
\begin{equation}
 |\mathcal S|=k\gcd(k,g)^2=kg_0^2,
 \qquad |\mathcal A|=\frac{kg_0^2}{g_{uv}g_{vw}}.
 \label{eq:abelian-S-count}
\end{equation}
Combining this with Eq.~\eqref{eq:abelian-rank-count} yields $r=kg_0^2/(g_{uv}g_{vw}g_{uw})$.

\smallskip
Finally, the identity (cf. \eqref{eq:gcd-lcm-identity})
\begin{equation}
 \gcd\bigl(k,\operatorname{lcm}(u,v),
 \operatorname{lcm}(v,w),\operatorname{lcm}(w,u)\bigr)
 =\frac{g_{uv}g_{vw}g_{uw}}{g_0^2}
 \label{eq:abelian-gcd-identity}
\end{equation}
follows by taking prime-adic valuations: for each prime divisor of $k$, both sides have valuation equal to the median of the three valuations of $u,v,w$, truncated at the exponent in $k$. Hence $r=k/D_k$.  Because all nonzero singular values of $L_6$ are equal, the nonzero eigenvalues of $\rho_L$ are all $1/r$.
The entropy formulas now follow directly. 
\end{proof}

\bibliographystyle{ieeetr}
\bibliography{refs}

\end{document}